\documentclass[letterpaper,11pt]{article}
\usepackage[margin=1in]{geometry}
\usepackage[T1]{fontenc}
\usepackage{amsmath,amssymb,amsthm,microtype}
\usepackage{booktabs,enumitem,graphicx,xcolor}
\definecolor{pine}{HTML}{005F59}
\definecolor{umber}{HTML}{913C19}
\usepackage{hyperref}
\hypersetup{linkcolor=pine,citecolor=pine,urlcolor=pine}
\usepackage[nameinlink,noabbrev,capitalise]{cleveref}
\newtheorem{theorem}{Theorem}
\newtheorem{lemma}[theorem]{Lemma}

\newtheorem{proposition}[theorem]{Proposition}

\theoremstyle{definition}

\theoremstyle{plain}
\AddToHook{env/lemma/begin}{\crefalias{theorem}{lemma}}
\AddToHook{env/corollary/begin}{\crefalias{theorem}{corollary}}
\AddToHook{env/proposition/begin}{\crefalias{theorem}{proposition}}
\AddToHook{env/remark/begin}{\crefalias{theorem}{remark}}
\AddToHook{env/definition/begin}{\crefalias{theorem}{definition}}
\newcommand{\R}{\mathbb R}
\newcommand{\Z}{\mathbb Z}

\newcommand{\ip}[2]{\langle#1,#2\rangle}

\newcommand{\E}{\mathbb E}
\newcommand{\Id}{\mathrm{id}}
\newcommand{\tr}{\operatorname{tr}}

\newcommand{\ket}[1]{\lvert#1\rangle}
\newcommand{\bra}[1]{\langle#1\rvert}

\setlist[itemize]{leftmargin=1.5em,itemsep=2pt,topsep=4pt}
\usepackage{tikz}
\usetikzlibrary{arrows.meta,shapes.geometric}
\definecolor{slate}{HTML}{273C50}
\tikzset{
 proof diagram/.style={font=\small\sffamily,draw=slate,text=slate,
   every label/.style={font=\small,inner sep=2.2pt}},
 plot point/.style={circle,fill=slate,inner sep=0pt,minimum size=5.3pt},
 mean point/.style={diamond,aspect=1,fill=umber,draw=white,line width=.65pt,
   inner sep=0pt,minimum size=9.5pt}
}

\hypersetup{colorlinks=true,pdftitle={How many circuits does randomized quantum synthesis need?},
pdfauthor={
Harvey Dam, 
}}
\begin{document}
\title{How many circuits does randomized quantum synthesis need?}
\author{Harvey Dam
\\[.45em]
  \normalsize Kahlert School of Computing, University of Utah\\
  \normalsize Salt Lake City, Utah, USA}
\date{}
\maketitle

\begin{abstract}
A quantum compiler draws a circuit privately from a fixed library on
each use. How many distinct circuits must it retain to approximate a
target operation? We allow arbitrary probabilities and measure the
error of the average channel in half-diamond distance, the largest
absolute change in acceptance probability of a binary test that may use an entangled reference.

Consider preserving \(n\) qubits, with or without appending a flag
qubit in state \(\ket0\). If the best achievable error is \(1/n\),
either task can require exponentially many circuits at the optimum.
Allowing \(50\%\) more error reduces the worst-case minimum to
\(\Theta(n^2)\) circuits for identity and \(\Theta(n^3/\log n)\)
with the flag. For each task, one library attains both extremes.
A separate construction realizes both relaxed rates by keeping
or discarding the flag on the same circuits. The uniform distribution
is optimal either way. In general, independent draws from an optimal
distribution, weighted equally, achieve the relaxed bounds with
high probability.

What must the flag reveal when it forces the longer list?
Draw a circuit from any mixture within \(25\%\) of the best error.
A tester learns a uniformly random Pauli string and prepares an
input. A fair coin decides whether to apply the string before
running the circuit. The tester guesses the coin from the circuit
label and one \(X\) measurement of the flag. If the label arrives
after measurement, low error alone forces the advantage over
chance to vanish as \(n\) grows. We prove that whenever the larger order is necessary,
learning the label before preparation gives a constant advantage.
This advantage can also occur with just \(2n\) circuits, so it
cannot certify a long list.

If each circuit has a partner differing only by a final phase
flip on the flag,
\(O(n^2)\) circuits suffice at error \(3/(2n)\).
\end{abstract}
\vfill
\begingroup
\footnotesize
\noindent\rule{.24\linewidth}{.4pt}\par
\noindent This material is based upon work supported by the National Science
Foundation under Award No.~2446084.
\par
\endgroup
\clearpage

\newcommand{\C}{\mathbb C}
\newcommand{\ad}{\operatorname{Ad}}
\newcommand{\supp}{\operatorname{supp}}
\newcommand{\Trout}{\operatorname{Tr}_{\rm out}}
\newcommand{\eps}{\varepsilon}
\newcommand{\suc}{\succeq}
\newcommand{\pre}{\preceq}
\newcommand{\HS}{\mathrm{F}}
\newcommand{\cost}{\mathsf{s}}
\newcommand{\Proj}[1]{|#1\rangle\langle #1|}
\newcommand{\diam}[1]{\tfrac12\|#1\|_\diamond}

\section{Introduction}

A compiler can reduce error by choosing randomly among imperfect
circuits. If each distinct circuit needs validation, how many must it
keep? Suppose the target is to preserve \(n\) qubits. Requiring one
more output qubit in a fixed state can increase the number by a
factor of order \(n/\log n\).

The table gives the worst-case minimum at two accuracies for large
\(n\). A single library per row attains both bounds, even when the
compiler optimizes the probabilities separately at each accuracy
(\cref{thm:budget,thm:paired}).

\begin{center}
\small
\begin{tabular*}{\linewidth}{@{\extracolsep{\fill}}lcc@{}}
\toprule
Ideal operation & Best error \(1/n\) & \(50\%\) more error \(3/(2n)\)\\
\midrule
Preserve \(n\) qubits & \(2\cdot4^n-1\) & \(\Theta(n^2)\)\\
Preserve them and append a flag \(\ket0\) & \(4\cdot4^n-1\) & \(\Theta(n^3/\log n)\)\\
\bottomrule
\end{tabular*}
\end{center}

The last column admits a direct comparison. We construct one library
for which the minimum list length falls from \(\Theta(n^3/\log n)\)
to \(\Theta(n^2)\) when we discard the flag. The uniform distribution
attains the optimum \(1/n\) either way (\cref{thm:discard}).

For the analogous tasks on \(n\) classical bits, total variation error on each
input is the chance of a wrong output, flag included. Draw \(s\)
circuits independently from a law of worst-case error \(1/n\).
By Chernoff and a union bound, their uniform mixture has error above
\(3/(2n)\) on some input with probability at most \(2^n e^{-s/(10n)}\).
Thus \(O(n^2)\) draws suffice.

A quantum circuit can transfer amplitude coherently into the flag.
If each circuit is available with and without a final phase flip \(Z\)
on the flag, mixing each pair equally cancels this coherence. Then
\(O(n^2)\) circuits suffice at \(3/(2n)\), counting both versions
(\cref{sec:sample}). Once the flag has mixed with a second output,
separate rotations on the two outputs can fail to undo the extra
cost (\hyperlink{split-outputs}{Appendix~\ref*{app:extra}}).

\begin{figure}[htbp]
\centering
\begin{tikzpicture}[proof diagram,
  vertex/.style={circle,fill=slate,inner sep=0pt,minimum size=5.4pt},
  optimum/.style={diamond,aspect=1,fill=pine,draw=white,line width=.6pt,
                  inner sep=0pt,minimum size=9pt},
  empirical/.style={rectangle,fill=umber,draw=white,line width=.55pt,
                     inner sep=0pt,minimum size=7pt}]
\draw[slate!22] (4.65,-1.51) -- (4.65,1.65);
\begin{scope}
  \path[fill=pine!8,draw=slate!65,line width=.65pt]
    (0,0) -- (3.6,0) -- (3.88,-.86) -- (2,-1.45) -- (.38,-1.13) -- cycle;
  \draw[slate,line width=1pt] (0,0) -- (3.6,0);
  \foreach \x/\y in {0/0,3.6/0,3.88/-.86,2/-1.45,.38/-1.13}
    \node[vertex] at (\x,\y) {};
  \node at (1.89,-1.04) {All mixtures};
  \node[anchor=south] at (0,.07) {\(A\)};
  \node[anchor=south] at (3.6,.07) {\(B\)};
  \draw[pine,line width=.9pt] (1.2,1.35) -- node[right] {\(t_*\)} (1.2,0);
  \draw[pine,line width=.8pt] (-.15,1.35) arc (180:360:1.35);
  \draw[umber,dashed,line width=1pt] (-.825,1.35) arc (180:360:2.025);
  \node[text=umber,anchor=west] at (3.225,1.35) {\(b\)};
  \node[optimum] at (1.2,0) {};
  \node[empirical] at (2.4,0) {};
  \node[draw=slate,circle,inner sep=0pt,minimum size=6pt,line width=1pt] at (1.2,1.35) {};
  \node[anchor=south] at (1.2,1.44) {Target \(V\)};
\end{scope}
\begin{scope}[shift={(5.74,0)}]
  \node at (3,1.64) {Three draws \(A,B,B\)};
  \draw[slate,line width=1pt] (0,0) -- (6,0);
  \node[vertex,label=left:\(A\)] at (0,0) {};
  \node[vertex,label=right:\(B\)] at (6,0) {};
  \draw[pine] (2,0)--(2,.32);
  \draw[umber] (4,0)--(4,-.32);
  \node[optimum] at (2,0) {};
  \node[empirical] at (4,0) {};
  \node[anchor=south,text=pine,align=center] at (2,.31)
       {Optimal weights\\ \((2A+B)/3\)};
  \node[anchor=north,text=umber,align=center] at (4,-.31)
       {\((A+2B)/3\)\\ Empirical weights};
\end{scope}
\end{tikzpicture}
\caption{How many circuits does a mixture need? The dots on the
left represent circuits. Their convex hull is the set of all
mixtures. The diamond marks the closest mixture to \(V\). It
requires both \(A\) and \(B\). At \(b=1.5t_*\) (dashed arc), \(A\)
alone suffices. The right panel enlarges the same edge. Giving
each draw equal weight produces the square. Reweighting the two
distinct circuits recovers the optimum. The sketch uses Euclidean
distance to illustrate the paper's half-diamond error budgets.}
\label{fig:mixtures}
\end{figure}
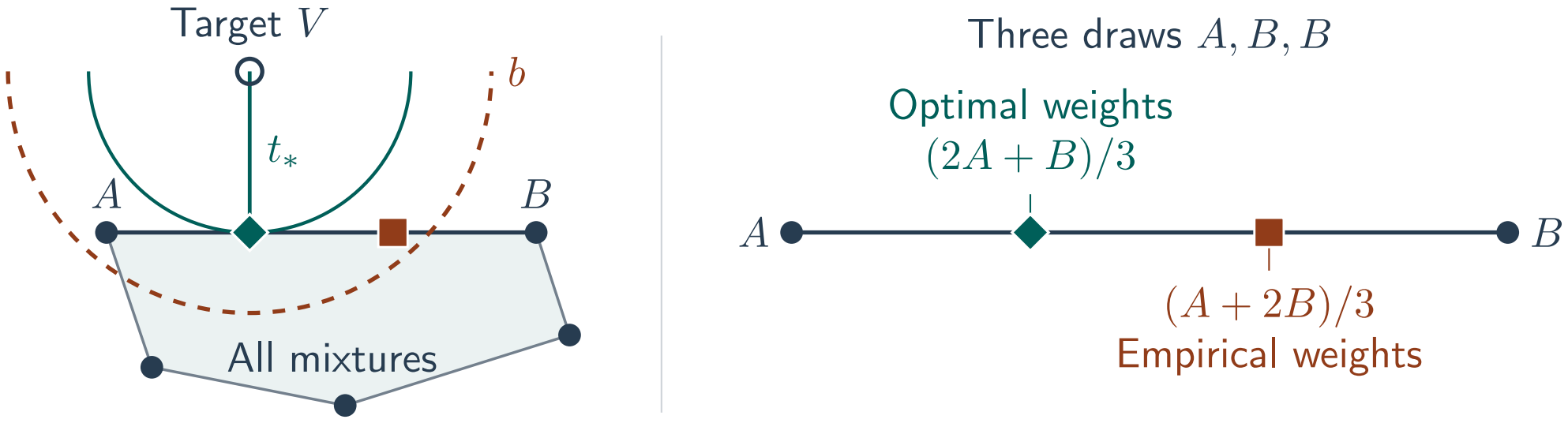

\paragraph{The cost of a mixture.}
Write \(d=2^n\) for the input dimension. Fix a finite nonempty library of channels \(\Phi_i\) on the same input
and output spaces as the target \(V\). A label can specify a unitary
circuit, an isometry, or a noisy implementation. The compiler privately draws
one label from a distribution (or law) \(p\), implementing
\(\Phi_p=\sum_i p_i\Phi_i\). Write its error, the optimum and
the minimum list length at budget \(b\) as
\[
 \delta_V(p)=\diam{V-\Phi_p},\qquad
 t_*=\min_p\delta_V(p),\qquad
 \cost_V(b)=\min_{\delta_V(p)\le b}|\supp p|.
\]
The error \(\delta_V(p)\) is the largest absolute change in acceptance
probability of any binary test when we replace the target by the
mixture. The test can use an input entangled with a reference.
We count only labels with positive probability (\cref{fig:mixtures}).

\paragraph{A hidden bit on one output.}
For \(Vx=\ket0\otimes x\), what could a tester learn if we
disclosed the label \(i\) drawn from \(p\)? The compiler itself
still samples privately.

Protect a set \(S\) of input sites. The tester learns a uniformly
random Pauli string \(W\) on the remaining sites, with identity on
\(S\), and prepares an input \(\rho\). A hidden fair bit \(B\)
determines whether to apply the string. Circuit \(i\) receives
\(W^B\rho(W^B)^*\). The label, string and bit are mutually independent.

\begin{figure}[ht]
\centering
\begin{tikzpicture}[x=.0095\linewidth,y=1mm,font=\sffamily\small,
  >={Stealth[length=1.5mm]},line width=.65pt]
\foreach \y/\tone/\mode in {10/umber/Late,0/pine/Early}{
  \node[anchor=west,text=\tone,font=\sffamily\bfseries\small] at (-1,\y){\mode};
  \draw[->,slate] (10,\y)--(100,\y);
  \node[fill=white,inner xsep=2pt] at (36,\y) {Prepare};
  \node[fill=white,inner xsep=2pt] at (56,\y) {Run and measure \(X\)};
  \node[fill=white,inner xsep=2pt] at (93,\y) {Guess};
}
\node[fill=umber!9,text=umber,font=\sffamily\bfseries\small,inner sep=3pt] at (79,10) {Reveal label};
\node[fill=pine!9,text=pine,font=\sffamily\bfseries\small,inner sep=3pt] at (19,0) {Reveal label};
\end{tikzpicture}
\caption{Both testers know the circuit label when they guess.
Only the early tester can tailor the input to the circuit.
The hidden intervention occurs just after preparation.}
\label{fig:timing}
\end{figure}
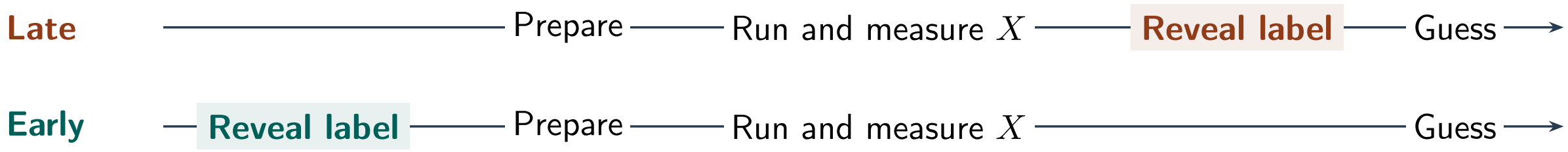

Both testers measure \(X\) on the flag and guess the bit from the
outcome, label and string. They discard the memory and have no
reference. Each maximizes the probability of a correct guess.
The early tester may choose the input using both \(W\) and \(i\).
The late tester knows only \(W\) until after measurement
(\cref{fig:timing}).

\begin{theorem}[What a large minimum list reveals]\label{thm:timing}
Let \(V\) append a clean qubit. Fix \(\kappa>0\). Suppose \(t_*=1/n\) and
\(\cost_V(3/(2n))\ge\kappa n^3/\log n\).
There are constants \(\eta,b>0\) depending only on \(\kappa\)
such that for all sufficiently large \(n\), every law \(p\)
with \(\delta_V(p)\le5/(4n)\) and every \(S\) of size at most
\(\eta n\) satisfy
\[
 \Pr[\text{early success}]\ge\tfrac12+b,\qquad
 \Pr[\text{late success}]\le\tfrac12+\sqrt{5/(4n)}.
\]
\end{theorem}

The error bound on \(p\) alone limits late success. The lower
bound on list length forces the early advantage, even when we
protect a constant fraction of the input sites.
The same conclusion holds for any one fixed equatorial observable
\(\cos\phi\,X+\sin\phi\,Y\). A common phase rotation of the flag
converts this measurement to \(X\) and preserves the ideal channel
and all distances to it.

If tailoring the input to the circuit helps too little, we can
construct a shorter list
(\cref{sec:response}). Yet early disclosure can help even with just \(2n\) isometries.

\paragraph{Counts at other errors and ranks.}
For a baseline error \(t\), write the extra allowance as \(a=\eps t\).

\begin{theorem}[Support at a prescribed error]\label{thm:budget}
Take \(n\) input qubits, \(0<t\le1/64\), \(0<\eps\le1\) and
\(2^n\ge(\eps t)^{-16}\). For sufficiently large \(n\),
\cref{tab:rates} gives the worst value of \(\cost_V((1+\eps)t)\)
over libraries with \(t_*=t\) and targets in each class.
The lower bounds hold even with entries of the indicated type.
\end{theorem}
\begin{table}[ht]
\centering\small
\caption{Number of distinct circuits at the same optimum \(t\) and
relative allowance \(\eps\). All upper bounds allow noisy entries. Only the last row depends on
the fixed Choi rank \(r\). \Cref{app:sample} gives explicit factors.}\label{tab:rates}
\begin{tabular}{@{}lll@{}}
\toprule
Target & Entries in the lower bound & Worst support \\
\midrule
Unitary & Commuting unitaries\(\,{}^\ast\) &
 \(\Theta(n/(\eps^2t))\)\\[2pt]
Append a clean qubit & Isometries &
 \(\Theta(n/(\eps^2t^2\log(1/t)))\)\\[2pt]
Reset one qubit & Reset followed by a unitary &
 \(\Theta(n/(\eps^2t^2\log(1/t)))\)\\[2pt]
Square, rank \(r\ge2\) & Channels of rank \(r\) &
 \(\Theta_r(n/(\eps^2t^2\log(1/t)))\)\\
\bottomrule
\end{tabular}
\par\smallskip
\(\,{}^\ast\)For identity, the commuting gates attain \(t_*=t\). Postcomposition by a unitary preserves errors.
\end{table}

For the unitary row, we can recover the lower bound by encoding
binary matrix games in diagonal gates (\cref{app:sign}). At small
relative allowances we use the lower bound of Klein and
Young~\cite{klein}. A random game may require a large table
for each gate. Our explicit family achieves the same order with
efficient circuits. The upper bound allows noisy entries and uses
the actual channel error.

Even a single clean output can cost an extra factor of
\(1/(t\log(1/t))\). The next two statements explain how to attain
the bounds and why optimizing the probabilities cannot improve
their worst-case order.
\begin{enumerate}
\item \emph{Sampling suffices.} Start with a sampler whose law has certified
error at most \(t\). Draw the labels independently with
replacement and compile each distinct circuit once. On each use, draw
a fresh uniform list position, so repeats have their empirical
weights. With probability at least \(3/4\) over the list of the
indicated length, the resulting channel has error at most \(t+\eps t\).
The sampler need not report the weights. For a guarantee relative
to the optimum, sample an optimal law and set \(t=t_*\).
\item \emph{Arbitrary weights have a matching lower bound.}
For each row we construct a library with optimum \(t\).
Every law on that library with error at most \(t+\eps t\)
needs at least the stated order of support.
In the unitary example each circuit uses two rotations and
polynomially many reversible gates.
For appending zero, even a library of just \(\Theta(n^3/\log n)\)
circuits can force the compiler to keep more than \(1/32\) of them
at error \(3/(2n)\) when the optimum is \(1/n\)
(\hyperlink{one-allowance}{Appendix~\ref*{app:extra}}).
\end{enumerate}

\paragraph{One library at both error budgets.}
Reaching the largest count at the optimum requires a larger
library. We construct one for each target that remains hard
across the full range of allowances.

\begin{theorem}[Sharpness on a fixed library]\label{thm:paired}
Let \(d=2^n\) for sufficiently large \(n\) and fix
\(d^{-1/16}\le t\le 1/64\). Take the target to be identity or the
operation of appending a clean qubit. For either target there is
a library of isometries with \(t_*=t\)
that requires the order in \cref{tab:rates} for \emph{every}
\(d^{-1/16}\le\eps t\le t\). At the optimum it requires exactly
\(2d\,d_{\rm out}-1\) entries, the maximum even over noisy
libraries, where \(d_{\rm out}\) is the output dimension.
\end{theorem}

In two other explicit libraries, only the uniform law attains
the optimum. Raising the budget from \(1/n\) to \(3/(2n)\)
reduces the minimum expected number of fresh fair bits per use
from linear to logarithmic in \(n\) (\cref{sec:fixed}).

For a unitary target and a unitary library the upper bound
\(2d^2-1\) already follows from the variational formula of
Akibue, Kato and Tani~\cite[Sec.~4]{akt} and Helly's theorem.
We show that conjugates of a single unitary can force equality
for every prescribed optimum in \((0,1)\) when \(d\ge3\).

When the optimum may be arbitrarily small, even a fixed relative
allowance can require a long list. For each Choi rank, \cref{thm:rank} gives the sharp count at
the optimum. With slack we determine how much the count can exceed
the dimension of the fixed-rank manifold. Our upper bound preserves the tangent constraints exactly
and sparsifies a smaller positive semidefinite matrix. For unitaries the
worst count at each fixed \(0<\eps\le1\) is asymptotic to \(d^2\).

\Cref{sec:compile} gives two examples. In a model of a 16-qubit
idle, allowing \(0.074\%\) more error reduces the minimum from
\(32\,768\) sign patterns to sixteen. In a memory with nine modes,
we compute the chance that reweighting a sampled list suffices.

\paragraph{One sample for many tests.}
For a pure ideal output, a test of rank at most one suffices.
We can therefore estimate a single matrix (\cref{sec:sample}).
At the opening budgets, matrix Bernstein gives \(O(n^3)\) draws
for either task. Near identity the variance is small in every
direction, so \(O(n^2)\) draws suffice even to preserve distances
to all unitaries at once. With a flag, one term can have large
variance on the output side. Tracking the two sides separately
saves a factor of \(\log n\). \Cref{sec:response} connects this
term to the guessing experiment.

\phantomsection\label{par:earlier}
\paragraph{Earlier work.}
Averaging nearby gates can cancel coherent error
\cite{hast,campbell}. Kiss, Grossi and Roggero~\cite[Thm.~2]{kiss}
analyze a uniform sample of complete qDRIFT circuits. Suppose the
importance weights are bounded, the evolution time is \(T\), the
coefficient sum is \(\lambda\) and the circuit has \(N\) steps.
At fixed confidence their bound gives a sample size of order
\(nB/a^2\) for operator deviation \(0<a\le2T\lambda\), where
\(B=(T\lambda)^2/N\). With the corrected mixing factor of
Chen et al.~\cite[App.~C, Lemma~3.4]{chen}, this recovers the
unitary rate for product formulas when the analytic bias estimate
sets the error budget.
Ouyang, White and Campbell~\cite{ouyang} optimize a different
resource, the expected gate count along a sampled path.

Even the best choice of phases can leave an operator estimate
above the actual channel error, as the \hyperref[sec:mean-test]{commuting example} illustrates. Fukuda~\cite[Thm.~3.2]{fukuda}
applies matrix Bernstein to the matrices that represent random
channels on vectorized inputs. We arrange the
same channel coefficients in the partially transposed Choi
matrix. Its operator norm controls tests against low-rank
targets even with an entangled input (\cref{lem:tests}).

Sparse strategies in matrix games approximate payoffs against all
pure replies~\cite{althofer,lipton}. For bounded payoffs and fixed
additive tolerance, Lipton and Young bound the number of draws by
a logarithm of the number of replies. To transfer the game bound of
Klein and Young~\cite[Sec.~5]{klein}, we use two commuting gates
per column and test the input's return probability (\cref{app:sign}).
For the explicit family in \cref{sec:signs} we also bound the mass
that any accurate law can place on a short list.
Related sign constructions underlie
approximate Carathéodory bounds~\cite{mirrokni} and small-support
equilibria~\cite[Thm.~3.3]{soleymani}.

Earlier work on fixed libraries covers Pauli
operations~\cite{sacchi}, general unitary libraries~\cite{akt}
and sparse decompositions that also allow signed
coefficients~\cite{koczor}. Akibue, Kato and Tani
\cite[App.~D, Fig.~6]{akt} sample subsets of nearby gates and
optimize their weights numerically. We draw from a law of known accuracy
and use the sample frequencies directly.

For a mixed-unitary channel, the mixed-unitary rank is the minimum
number of unitaries needed to represent it as a mixture~\cite{girard}.
Approximations by channels of low Kraus rank also allow new
operators~\cite{lancien}. In our setting, compression may change
the average channel but must use entries from the original library.

\paragraph{Timing of side information.}
Carmeli, Heinosaari and Toigo~\cite[Secs.~4--5]{carmeli}
compare information available at measurement with information
available only for the guess. Ragini and Sazim~\cite[Eqs.~(10)--(13)]{ragini}
allow the tester to use a label either to select a quantum test
or only to decode its outcome. Vyas~\cite[Eqs.~(3)--(5)]{vyas} compares the
Fisher information with and without the randomized-compiling
label. Our testers both know the label when guessing
(\cref{fig:timing}). A large minimum list forces a gap between them
even with the measurement fixed. The Pauli average connects this test
to influence. Bao and Yao~\cite[Def.~9]{bao} measure Fourier weight for a channel.
We optimize the input for a single output measurement,
allowing the rest of the channel to depend on every site.

\section{One sample for many targets}\label{sec:sample}
Let \(J(\Phi)\) be the unnormalized Choi matrix in output--input
order. For a Kraus list \(K\) of \(\Phi\),
\[
  J(\Phi)=\sum_j\Proj{K_j},\qquad
  \ket{A}=\sum_b Ae_b\otimes e_b,\qquad
  \Trout J(\Phi)=I .
\]
Write \(\Gamma\) for transpose on the input factor, \(J_i=J(\Phi_i)\),
\(J_p=J(\Phi_p)\), and \(Y_i=J_i^\Gamma\). We use operator norm
\(\|\cdot\|\), Frobenius norm \(\|\cdot\|_{\HS}\) and trace norm
\(\|\cdot\|_*\). The superscript \(*\) denotes the adjoint and \(\pre\) the positive semidefinite
order. All unmarked logarithms are natural.

\begin{lemma}[Tests against a low-rank target]\label{lem:tests}
For every pair of laws and every target \(V\) of Choi rank \(k\),
\[
  |\delta_V(p)-\delta_V(q)|\le k\|(J_p-J_q)^\Gamma\|.
\]
Each \(Y_i\) is a Hermitian contraction. If \(\delta_V(p)\le t\),
then \(\|(J_p-J(V))^\Gamma\|\le2t\).
\end{lemma}

To see the factor \(k\), take a pure input including a reference.
The ideal output has rank at most \(k\), so the test projecting onto
the positive part of the ideal output minus the mixture needs at
most \(k\) dimensions. Each rank-one term pairs with the partially
transposed Choi matrix through a matrix of trace norm at most one.
\Cref{app:sample} gives the proof.

In the dimensions of \cref{tab:rates}, we can apply matrix
Bernstein and \cref{lem:tests} using just \(\|Y_i\|\le1\).
At fixed confidence this gives a list of length
\(O(k^2 n/a^2)\). We save a factor of order \(1/t\)
near a unitary and \(\log(1/t)\) near a general channel of fixed rank.
One sample works for many targets at once. We call each target
whose distance we wish to preserve a \emph{query}.
Preserving distances to all unitaries can be exponentially
cheaper than approximating \(\Phi_p\) itself
(\hyperref[sec:pauli]{the four-Pauli example}).

\begin{theorem}[Uniform sample]\label{thm:sample}
Draw \(s\) independent labels from \(p\) and write \(q\) for their
empirical law. Let \(d\ge2\) be the input dimension,
\(0<a\le t\le1/64\), and \(0<\eta<1\).
If \(p\) has distance at most \(t\) to some unitary, then
\begin{equation}\label{eq:tail}
 \Pr\!\left\{\sup_{V\ \mathrm{unitary}}
 |\delta_V(q)-\delta_V(p)|>a\right\}
 \le 2d^2\exp\!\left(-\frac{s a^2}{8t(1-t)+4a/3}\right).
\end{equation}
For arbitrary output dimension \(d_{\rm out}\), put \(m=d\,d_{\rm out}\).
Suppose \(\Phi_p\) lies within \(t\) of a channel of Choi rank \(r\).
Then with probability at least \(1-\eta\) the distance changes by
at most \(a\) for all queries of Choi rank at most \(r\) on the same input
and output spaces, provided
\begin{equation}\label{eq:fixed}
 s\ge \frac{C_r}{a^2}
       \left(1+\frac{\log(2m)}{2\log(1/t)}+\log(1/\eta)\right).
\end{equation}
One may take \(C_r=784r^2(r+1)^4\).
\end{theorem}

\begin{proof}
Put \(Y=J_p^\Gamma\) and let \(\mathsf F\) swap the tensor factors. For the nearby unitary \(U\),
\(J(U)^\Gamma=(U\otimes U^*)\mathsf F\) is unitary.
By \cref{lem:tests}, the least singular value of \(Y\) is at least
\(1-2t\). Since \(Y_i\) are Hermitian contractions,
\[
  \E_p(Y_i-Y)^2\pre I-Y^2\pre4t(1-t)I,\qquad \|Y_i-Y\|\le2 .
\]
Matrix Bernstein~\cite[Thm.~1.4]{tropp} applied to both signs
of the empirical deviation proves \eqref{eq:tail}. On the event that the
empirical deviation has norm at most \(a\), the distance to each rank-\(k\) target on these spaces changes by
at most \(ka\), even if we choose the target after drawing the list.

For an isometry into a larger space, the partially transposed
Choi matrix is singular, so the variance argument breaks down.
In \cref{app:sample} we project each entry's Kraus operators
onto the span of the reference Kraus operators. The projected part
has only \(r^2\) coefficients to estimate. For the remaining terms
in the swap identity of \cref{app:sample}, we rescale so that the mean input Gram matrix
has norm at most \(t\). On the output side the bound is one.

Using the larger bound twice loses all dependence on \(t\).
In the Gaussian recursion for moment \(2p\) (\cref{lem:asymmetric})
we treat the leading term separately. When \(j\) of the \(p-1\)
powers fall on the input side, Hölder's inequality supplies a
factor \(t^{j/(p-1)}\). Summing these weights from \(j=1\) to
\(p-1\) costs at most \((p-1)/\log(1/t)\) by integration.
This gives the logarithmic saving in \eqref{eq:fixed}.

In the last three rows of \cref{tab:rates},
\(d^2\le m\le2d^2\) and \(d\ge t^{-16}\). Thus the logarithmic
term is at least \(16\) and of order \(n/\log(1/t)\). \Cref{app:sample}
gives explicit constants and a test for whether a shorter list
suffices.
\end{proof}

\paragraph{An optional final phase flip restores the unitary rate.}
For the clean qubit target fix \(Vx=\ket0\otimes x\) and write
\(P=VV^*, Q=I-P\). If every entry produces outputs that are block diagonal across
\(P,Q\), the unitary tail \eqref{eq:tail} holds for this target.
Indeed, for any joint pure input the difference between the
ideal and implemented outputs is nonpositive on the \(Q\) sector
and has no off-diagonal blocks. Its positive eigenspace therefore
lies in the \(P\) sector. In \cref{lem:tests} we need only compress
each \(Y_i\) to \(P\otimes I\). The resulting Hermitian contractions
have size \(d^2\), and their mean lies within \(2t\) of the swap
in that sector. We recover the small variance even when some
population leaks into \(Q\).

\begin{figure}[htbp]
\centering
\begin{tikzpicture}[proof diagram,
  cell/.style={minimum width=11mm,minimum height=7.7mm,inner sep=0pt},
  diag/.style={cell,fill=pine!12,text=pine},
  off/.style={cell,fill=umber!15,text=umber},
  empty block/.style={cell,fill=slate!4,text=slate!65}]
\draw[slate!22] (2.15,-1.44) -- (2.15,1.38);
\foreach \x/\name in {0/Untouched flag,4.52/Disturbed flag,10.31/After pairing}{
  \begin{scope}[shift={(\x,0)}]
    \node at (0,1.18) {\name};
    \foreach \i/\y in {0/.405,1/-.405}
      \node[anchor=east,inner sep=2pt] at (-1.23,\y) {\(\ket{\i}\)};
    \foreach \sgn in {-1,1}
      \draw[slate,line width=.7pt] (\sgn*1.06,.84) -- (\sgn*1.2,.84)
        -- (\sgn*1.2,-.84) -- (\sgn*1.06,-.84);
  \end{scope}
}
\begin{scope}
  \node[diag] at (-.57,.405) {\(\sigma\)};
  \node[empty block] at (.57,.405) {\(0\)};
  \node[empty block] at (-.57,-.405) {\(0\)};
  \node[empty block] at (.57,-.405) {\(0\)};
  \node at (0,-1.28) {\(\langle X\rangle=0\)};
\end{scope}
\foreach \x in {4.52,10.31}{
  \node[diag] at (\x-.57,.405) {\(A\)};
  \node[diag] at (\x+.57,-.405) {\(B\)};
}
\node[off] at (4.52+.57,.405) {\(K\)};
\node[off] at (4.52-.57,-.405) {\(K^*\)};
\node at (4.52,-1.28) {\(\langle X\rangle=2\,\mathrm{Re}\,\tr K\)};
\node[empty block] at (10.31+.57,.405) {\(0\)};
\node[empty block] at (10.31-.57,-.405) {\(0\)};
\node at (10.31,-1.28) {\(\langle X\rangle=0\)};
\draw[slate,-{Stealth[length=1.6mm]},line width=.75pt]
  (6.04,0) -- node[above] {\(I\) or \(Z\)} node[below] {equal weights} (8.36,0);
\end{tikzpicture}
\caption{How a random phase flip cancels coherence. Each matrix shows an
output state in the flag basis. The blocks act on the memory
and any reference, whose joint state is \(\sigma\) in the left
panel. Measuring \(X\) gives \(+1\) with probability
\((1+\langle X\rangle)/2\). A final \(Z\) changes \(K\) to
\(-K\). Mixing the two versions equally cancels the off-diagonal
blocks and leaves the probability \(\tr B\) of observing \(\ket1\)
in the flag basis unchanged.}
\label{fig:coherence}
\end{figure}
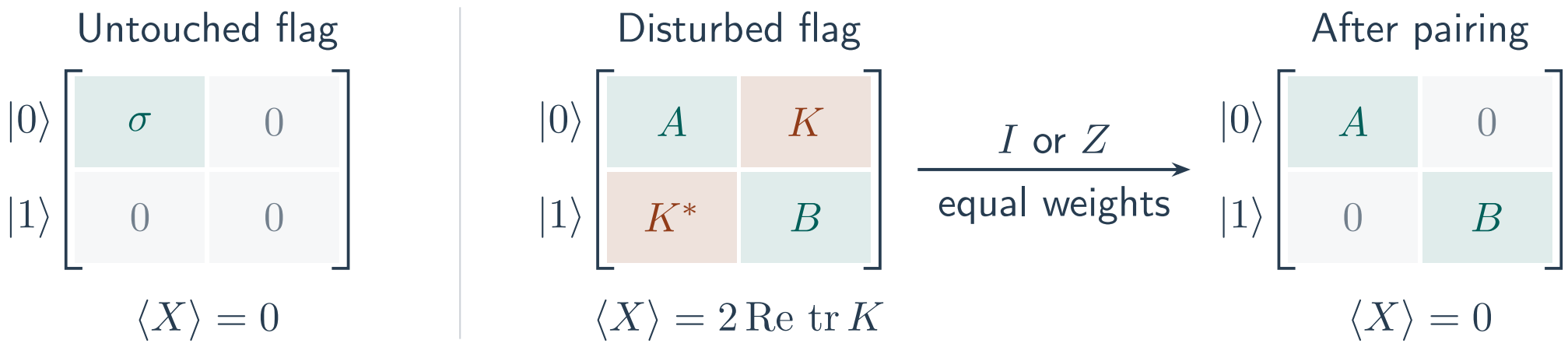

More generally, suppose each entry is also available with a final
phase flip \(P-Q\). Mixing the two versions equally dephases the
output across the sectors (\cref{fig:coherence}), as in subspace
twirling~\cite[Sec.~II.4]{marshall}. The mixture removes coherence
between the sectors while retaining population
leakage~\cite[Sec.~IV]{wood}. Dephasing fixes the target and
contracts distance. Since the library can realize every dephased
mixture, the optimum stays the same. Draw \(s\) labels as before
and include both versions of each. Equation \eqref{eq:tail}
controls the absolute change from the \emph{dephased} starting
law. Thus at most \(2s\) labels and one extra random bit per use
give error at most \(t+a\) if the original law had error at most
\(t\), with the stated failure bound. If each partner approximates the required
phase-flipped channel to half-diamond distance \(\kappa\),
convexity gives \(t+a+\kappa/2\) instead. The placement of the
phase flip matters. Once the flag has mixed with a second output,
even arbitrary separate rotations on both outputs may fail to
recover the shorter list
(\hyperlink{split-outputs}{end of Appendix~\ref*{app:extra}}).

\subsection{List length from one output}\label{sec:response}

Let \(f_i(\rho)\) be the probability of measuring \(+1\) on circuit
\(i\)'s flag in the \(X\) basis (\cref{fig:timing}). Fix \(W\) and write
\(\Delta_i(\rho)=|f_i(\rho)-f_i(W\rho W^*)|\).
Both testers know \(i\) when guessing, so distinguishing the two
equiprobable Bernoulli laws gives advantage \(\Delta_i(\rho)/2\).
\[
 \text{Early advantage}=\tfrac12\E_i\max_\rho\Delta_i(\rho),
 \qquad
 \text{Late advantage}=\tfrac12\max_\rho\E_i\Delta_i(\rho).
\]
A pure input attains \(D_{i,W}=\max_\rho\Delta_i(\rho)\).
With \(G_S(p)=\E_{i,W}D_{i,W}^2\), early success averaged over \(W\)
is \(\tfrac12+\tfrac12\E D\ge\tfrac12+\tfrac12 G_S(p)\).

For late disclosure, fix the input as well. If the
flag has population \(z\) in state one, positivity bounds the
squared modulus of its off-diagonal entry by \(z(1-z)\). Hence
\(|f_i-1/2|^2\le z\). If \(\delta_V(p)\le t\), testing for flag one
bounds its mean population by \(t\) for either value of the bit.
The squared difference in outcome probabilities thus averages
at most \(4t\) over labels. By Cauchy--Schwarz, late success is at
most \(1/2+\sqrt t\) even with a separate decoder for each label.

\begin{theorem}[List length from the flag response]\label{thm:response}
Let \(V\) append a clean qubit. Fix \(c\ge1\), take \(n\)
sufficiently large, \(1/n\le t\le1/64\), \(n^{-c}\le a\le t\)
and \(m=|S|\). Write
\[
 L=\log(1/t),\qquad F_t(g)=\frac{g}{1+\max\{0,\log(g/t)\}}
 \quad(0<g\le1),\qquad F_t(0)=0.
\]
If \(\delta_V(p)\le t\) and \(G_S(p)\le g\le1\), then
\begin{equation}\label{eq:response}
 \cost_V(t+a)\le
 \frac{C_c}{a^2}\left(nt+\frac{m}{L}+nF_t(g)\right).
\end{equation}
Drawing this many independent labels from \(p\), rounded up,
gives an empirical law of error at most \(t+a\) with probability
at least \(3/4\). For each \(S,g\) the bound is sharp up to
constants over libraries with \(t_*=t\) and some optimal law
satisfying the response bound.
\end{theorem}

The three terms account respectively for the memory, the flag's
response within \(S\) and its residual response outside \(S\).
Only the flag coherence \(C_i=\Phi_i^*(\ket0\bra1\otimes I)\)
can require more than \(O(nt/a^2)\) draws. Averaging \(W^*C_iW\)
retains only the part of the operator supported on the \(m\)
protected qubits. Denote the discarded part by \(R_i\).

Why does measuring \(X\) suffice? Write
\(R_i^*x=(R_i+R_i^*)x-R_ix\) for any unit vector \(x\).
The experiment bounds the mean squared length of the first term.
The error of the original law bounds that of the second. Together
these bounds control the variance \(\E R_iR_i^*\) that the error
alone leaves uncontrolled (\cref{app:flag}). We impose the response
constraint only on the original law.

\begin{proof}[Proof of \cref{thm:timing}]
More generally, let \(t=t_*\to0\) in the range of
\cref{thm:response} and suppose
\(\cost_V(t+a)\ge\kappa n/(a^2L)\). For any law of error at
most \(t'=t+a/2\), apply \eqref{eq:response} with \(t',a/2,c+1\)
and \(g=G_S(p)\). Eventually \(t'\le1/64\) and
\(\log(1/t')\sim L\), so
\[
 \kappa\le C'_c\big(t'L+m/n+L F_{t'}(g)\big).
\]
The first term vanishes. Take \(\eta=\kappa/(3C'_c)\).
For \(m\le\eta n\),
the second term contributes at most \(\kappa/3\) to the right-hand
side. For \(g\le\sqrt{t'}\) the last term in parentheses is at
most \(L\sqrt{t'}\), which vanishes. Above that threshold the term
is at most \(3g\) for large \(n\). Its contribution must reach
\(\kappa/3\), so \(g\) stays bounded away from zero. Since the early advantage is at least \(g/2\),
we can choose both the protected fraction and the guaranteed advantage
proportional to \(\kappa\). The constants are unoptimized.
For \(t=1/n,\ a=1/(2n)\) and \(c=2\), we have
\(n/(a^2L)=4n^3/\log n\). Apply the argument with
\(\kappa/4\) in place of \(\kappa\) and the late bound with
\(t'=5/(4n)\).
\end{proof}

\paragraph{Ruling out long lists from the wiring.}
Let \(S\) be a common set of input sites. Suppose the reduced
state on these sites determines the probability of \(+1\) in
the flag's \(X\) measurement for every label in the law.
Then \(G_S(p)=0\).
With \(t=1/n\) and \(a=1/(2n)\), \eqref{eq:response} gives
\(O(n^2(1+m/\log n))\) entries at error \(3/(2n)\). A common
set of \(O(\log n)\) inputs restores the unitary order even if
the memory outputs depend on all inputs.

Suppose all circuits use the same input placement and flag output
site on a square grid. Trace the flag measurement backwards through \(D\)
layers of disjoint one-site and nearest-neighbor two-site gates.
Its support can grow by at most one edge in each direction per
layer. Protecting the radius-\(D\) ball
therefore suffices for every label, assuming fixed auxiliary
states and no faster classical communication. The ball contains
\(O((D+1)^2)\) sites. Requiring order \(n^3/\log n\) entries
forces \(D=\Omega(\sqrt n)\). A large response alone is
possible even on a short list
(\cref{app:flag}).

\section{Long lists even with optimized weights}\label{sec:commuting}

In both examples the uniform law is optimal. One test attains
its error against \emph{every} label. To rule out a shorter list,
we change the input so that a measurement in the corresponding
two-dimensional subspace detects a coherent shift. The input may
depend on the proposed law but must be independent of the draw.

\subsection{Commuting gates}\label{sec:signs}

Take the identity target, \(z=\eps\sqrt t\) and \(s=\Theta(n/z^2)\).
We use a sign array \(X\) with one column per label and at most
\(2^{n-1}\) rows. Every row sums to zero and has its negative among the
rows. For every set \(A\) of \(s\) labels there is a distribution on
rows with column means
\begin{equation}\label{eq:signbias}
 \gamma_i=\begin{cases}
 3z & i\in A,\\
 -3z\nu & i\notin A,
 \end{cases}
 \qquad \nu=s/(M-s)\le1/15
\end{equation}
where \(M\) is the number of labels.
\Cref{app:sign} constructs one array for all allowed tolerances,
with \(s\) varying with \(z\).

Index the computational basis by a row \(x\) and an extra bit
\(\tau=\pm1\). Repeat rows in opposite pairs to fill the space.
Gate \(i\)
is diagonal with entries
\[
 e^{\mathrm i\tau(\alpha+\theta X_{xi})},\qquad
 u=\sin\theta=\sqrt{t/2},\quad c=\cos\theta,\quad c\sin\alpha=t/\sqrt2 ,
\]
with both angles in the first quadrant. All gates have the same spectrum.
Each uses two specified rotations and \(O(n^2)\) reversible
gates and returns the work qubits to zero.

Let \(Z=\operatorname{diag}(\tau)\) and \(R=e^{\mathrm i\alpha Z}\).
The mean gate under the uniform law is \(cR\). For any pure input
\(\psi\) with a reference, positivity of the covariance implies
that the mean output state dominates \(c^2\Proj{R\psi}\).
Subtracting the mean output from the ideal pure state leaves at
most one positive eigenvalue. The largest eigenvalue of
\(\Proj{\psi}-c^2\Proj{R\psi}\) bounds it from above and is at most
\[
 F(t/2,c\sin\alpha)=t,\qquad
 F(H,b)=\tfrac12(H+\sqrt{H^2+4b^2}).
\]
Indeed, the trace of this last difference is \(t/2\) and the
component of \(cR\psi\) perpendicular to \(\psi\) has length at most
\(c\sin\alpha\).

To prepare \(\psi\), split each row's probability equally between
the two values of \(\tau\) and take the square roots of the
resulting probabilities as amplitudes. Then
\(\psi,Z\psi\) are orthonormal. The output vector of label \(i\)
projects onto their span as
\(R(c\psi+\mathrm i u\gamma_i Z\psi)\), where \(\gamma_i\) is its
column mean. In this plane, subtract the output for that label
from the ideal state. The largest eigenvalue of the difference is
\[
 F\big((t/2)(1-\gamma_i^2),c\sin\alpha+u\gamma_i\cos\alpha\big).
\]
Giving opposite rows equal weight yields \(\gamma_i=0\) for all \(i\),
and a common eigenvector certifies \(t_*=t\).

For the means in \eqref{eq:signbias} fix the unit top eigenvector
\(v\) at \(\gamma_i=0\). Its payoff is a constant minus
\(\big|\langle v,R(c\psi+\mathrm i u\gamma_i Z\psi)\rangle\big|^2\).
The quadratic coefficient is \(-u^2|\langle v,RZ\psi\rangle|^2\).
At zero the top eigenvalue is simple, so its derivative gives
the linear coefficient of the payoff. The first argument of \(F\) has derivative zero,
and \(\partial_b F=2b/\sqrt{H^2+4b^2}\) equals \(2\sqrt2/3\)
at \((t/2,t/\sqrt2)\). Multiplying by \(u\cos\alpha\) gives the payoff
\[
 t+\tfrac23\cos\alpha\sqrt t\,\gamma_i-B\gamma_i^2,
 \qquad 0\le B\le t/2.
\]
Take any law \(q\). If \(w=q(A)\ge4/5\), the average increment divided by \(3z\sqrt t\)
is at least \(0.65(w-\nu(1-w))-3/128>1/3\). The error exceeds
\(t+\eps t\). Hence even the most probable \(s\) labels have mass
less than \(4/5\), proving the first lower bound of \cref{thm:budget}.

This mass bound also determines the worst-case expected cost
in fresh fair bits up to constants. Outside the most probable
\(s\) labels, each label has probability at most \(1/s\). Those
labels carry more than a fifth of the mass, so the entropy is at
least \((\log_2 s)/5\). A terminating binary decision tree has leaf entropy
equal to its expected depth, and mapping leaves to labels can only
decrease entropy~\cite[Sec.~2]{saad}. Conversely, round the sample count in
\eqref{eq:tail} up to a power of two. A uniform index costs
\(\log_2(n/(\eps^2t))+O(1)\) bits on every use.

\subsection{One extra output qubit}\label{sec:extra}

To see why the flag can make the list longer, put \(a=\eps t\)
and write \(\asymp\) for equality up to constant factors. The
memory encodes subsets of an \(N\)-element set. The two
levels consist of subsets of sizes \(k,k-1\), where
\[
 k\asymp \log d/\log(1/t),\qquad N\asymp k/t.
\]
The ideal isometry leaves memory unchanged and appends a flag
in state \(\ket0\). A label \((i,j)\) specifies an index
\(i\in[N]\) and a sign coordinate \(j\in[M]\), with
\(M\asymp t d^{1/8}\). On a \(k\)-set containing
\(i\) it deletes \(i\), switches the flag from zero to one and applies a
sign indexed by \(j\). On the other \(k\)-sets it leaves the set
intact. A common small flag rotation calibrates the optimum.

If a law concentrates on a few first indices, we detect it by
superposing sets drawn from those indices. If the law spreads over
many indices but uses few signs per index, our test uses
\emph{both} levels. The flag records whether a deletion occurred.
Measuring it in a superposition basis lets the amplitudes of the
two branches interfere. We project the memory onto the original
superposition, so each deletion contributes an overlap between
the levels.

\begin{figure}[htbp]
\centering
\begin{tikzpicture}[proof diagram,
  subset/.style={draw=slate!55,rounded corners=2pt,fill=slate!4,
    minimum height=6.5mm,inner xsep=5pt},
  edge two/.style={pine,line width=1.05pt,-{Stealth[length=5pt]}},
  edge one/.style={umber,line width=.95pt,dash pattern=on 3pt off 2pt,
    -{Stealth[length=5pt]}}]
\node[anchor=east,align=right] at (1.17,2.35) {\(k=3\)\\flag \(\ket0\)};
\node[anchor=east,align=right] at (1.17,0) {\(k-1=2\)\\flag \(\ket1\)};
\foreach \x/\r in {3.05/3,6.75/4}{
  \node[subset] (top\r) at (\x,2.35) {\(\{1,2,\r\}\)};
  \node[subset] (left\r) at (\x-.96,0) {\(\{1,\r\}\)};
  \node[subset] (right\r) at (\x+.96,0) {\(\{2,\r\}\)};
  \draw[edge two] (top\r) -- node[midway,left=1pt] {\(i=2\)} (left\r);
  \draw[edge one] (top\r) -- node[midway,right=1pt] {\(i=1\)} (right\r);
}
\draw[slate!30] (8.85,-.33) -- (8.85,2.68);
\node[anchor=west] at (9.2,2.38) {\(\{1,2,3\}\)};
\node[anchor=west] at (11.05,2.38) {\(\delta(\theta_1+\theta_3+\textcolor{pine}{\theta_2})\)};
\node[anchor=west] at (9.2,1.72) {\(\{1,3\}\)};
\node[anchor=west] at (11.05,1.72) {\(\delta(\theta_1+\theta_3)\)};
\draw[slate!50] (9.28,1.38) -- (14.35,1.38);
\node[anchor=west] at (9.2,1.02) {Difference};
\node[anchor=west,pine] at (11.05,1.02) {\(\delta\theta_2\)};
\node at (11.83,.1) {\(\displaystyle
 z_j e^{\mathrm i\delta\theta_2}
 \ \xrightarrow{\ \E_\delta\ }\ z_j\cos\theta_2\)};
\end{tikzpicture}
\caption{One test for many deletions. Before the common flag
rotation, each deletion flips the flag. The solid arrows show
the transitions for \(i=2\) and the dashed ones for \(i=1\).
For any fixed sign vector \(z\), both solid arrows have the same
phase difference \(\delta\theta_2(z)\). Averaging over
\(\delta=\pm1\) leaves \(z_j\cos\theta_2(z)\) on both transitions.
The right panel shows the cancellation for \(\{1,2,3\}\).}
\label{fig:deletions}
\end{figure}
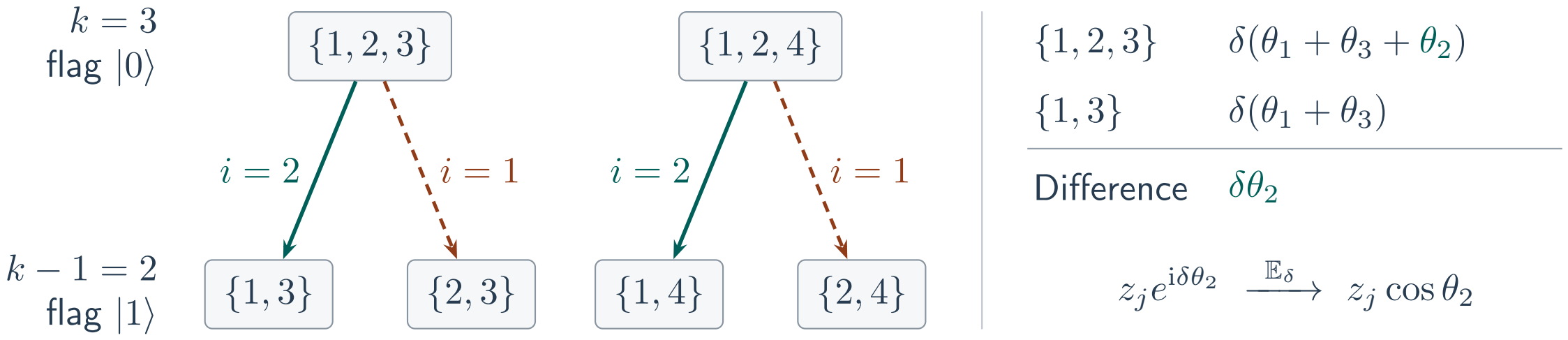

The address register holds a sign vector \(z\) and an independent
sign \(\delta\). At this address label \((i,j)\) applies sign
\(z_j\) to a deletion.
Assign to each set \(S\) the phase angle \(\delta\sum_{i\in S}\theta_i(z)\).
Across a deletion of \(i\), every angle except \(\theta_i(z)\)
cancels in the overlap (\cref{fig:deletions}). We can therefore
choose the angles for different \(i\) independently in the same test.
For example, deleting \(i\) from \(\{i,u\}\) leaves \(\{u\}\).
The phase on \(\{u\}\) cancels its copy on \(\{i,u\}\), so
averaging over the two signs of \(\delta\) leaves
\(z_j\cos\theta_i(z)\). The common register in \cref{app:extra}
lets us choose these correlations for all \(i\) at once.

With equal mass on the levels and uniform magnitudes within each,
the unsigned overlap for each \(i\) is of order \(\sqrt{k/N}\asymp\sqrt t\).
Take \(m_a\asymp t/a^2\) to be a power of two at least two
(\cref{app:extra}). For \(m_a\ge4\), bias the active signs
by order \(1/\sqrt{m_a}\) at every \(i\) with at most \(m_a/2\)
active labels. The test detects the law if those indices carry more
than half its mass. For \(m_a=2\) the test for concentration on
a few first indices suffices. Both cases force
\(\Omega(Nm_a)=\Omega(k/a^2)\) labels.

To obtain a square channel, first discard the flag qubit of the
input. The target now resets that qubit. Discarding it preserves
all the distances because the discard map has a channel as a
right inverse. Each candidate is a reset
followed by a unitary extending the isometry. The same construction
admits a rank-\(r\) preprocessing channel with a right inverse,
completing the remaining rows of \cref{tab:rates}.

\subsection{One library at all these accuracies}\label{sec:fixed}

In both examples above the uniform law is the \emph{only} optimal
law. An input maximally entangled with a reference forces the
mean matrix of any optimizer to equal that of the uniform law.
In the commuting example this means every row has mean sign zero.
In the flag example, compare the means before the common flag
rotation. The flag-zero component forces a uniform distribution
on the deletion indices. For each index, the flag-one component
requires the mean deletion sign to vanish at every address.
Only uniform weights on the sign coordinates achieve this
(\cref{app:paired}).

Both libraries have exponentially many labels, so the entropy
bound forces \(\Omega(n)\) fresh fair bits per use at the optimum.
For the commuting gates, draw
\(\lfloor n/7\rfloor\) bits. For the flag example, draw
\(\log_2 M\) bits for \(j\) and use rejection sampling on
\(\lceil\log_2 N\rceil\) bits for \(i\). This takes fewer than
two trials on average. At \(t=1/n\) and \(a=t/2\), a uniform index
into the sampled list takes just \(O(\log n)\) bits. This order
is necessary in both examples. In the second, even the \(N/16\)
most probable first indices carry less than half the mass
(\cref{app:extra}), giving entropy at least \(\tfrac12\log_2(N/16)\).

To force the largest exact count we must change the libraries.
For example, for commuting unitaries and the identity target,
at most \(2d-1\) labels suffice. To see this, restrict the
trace-one test in \eqref{eq:min} of \cref{app:rank} to diagonals.
We perturb both families inside a hyperplane that keeps the same
test optimal. Each neighborhood now spans that hyperplane, and
a simplex of the full dimension forces \(2d\,d_{\rm out}-1\)
labels. The tests used for the lower bounds have enough margin to survive the
perturbation at every stated allowance. \Cref{app:paired} proves
this part of \cref{thm:paired}. The argument proves the existence of the simplex and its weights.

\section{At the optimum and at arbitrarily small errors}\label{sec:rank}

How many labels does exact optimality require? How much can slack
help if the optimum can be arbitrarily small? Fix the common input
and output dimension \(d\ge2\) and target Choi rank \(r\). Let
\(S_r(\eps)\) be the supremum of \(\cost_V((1+\eps)t_*)\)
over all such targets and finite libraries. Thus \(t_*\) varies.
Put
\[
 D=d^2,\qquad b=D-r,\qquad m=\min(d,b),\qquad
 h=D^2-D,\qquad \ell=h-b^2 .
\]
Here \(h\) is the affine dimension of the channels and \(\ell\)
is the real dimension of the rank-\(r\) manifold
\cite[Lemma~19]{iten}.

\begin{theorem}[Support by Choi rank]\label{thm:rank}
For \(r<D\),
\begin{align}
 S_r(0)&=\ell+m^2=\min(2Dr-r^2,h),\label{eq:exact}\\
 S_r(\eps)&=\ell+\Theta\big(\min(m^2,m/\eps^2)\big),
                \qquad 0<\eps\le1 .\label{eq:excess}
\end{align}
The constants are absolute. As \(d\to\infty\) with
\(\eps\sqrt m\to0\), the excess above \(\ell\) is
\((1+o(1))m^2\). Positive optima suffice for all these lower bounds.
One can require all entries to have rank \(r\), except for unitary
targets on a qubit. There, unitary libraries have worst count four
at every finite factor, while noisy entries can require seven
at the optimum.

At \(r=D\) the count is \(h+1\) at every finite factor, or \(h\)
if \(t_*>0\) is required. At \(r<D\), instances with \(t_*=0\)
alone need at most \(r^2\) entries.
\end{theorem}

For a unitary target the leading constant depends on the allowance.
The count divided by \(d^2\) tends to two if
\(\eps\sqrt d\to0\), and tends to one if and only if
\(\eps\sqrt d\to\infty\). The upper bounds in \eqref{eq:exact} and
\eqref{eq:excess} compress any given law within its own support,
using its actual error in place of \(t_*\).

\subsection{Compressing a certificate}

Write \(J_*=J(V),\,J=J_p,\,T=\Trout\). Take \(Z,W\) in
\eqref{eq:cert} at \(t=\delta_V(p)\). Split the Choi space into
the range and kernel of \(J_*\), and set
\[
 W=\begin{pmatrix}A&B\\B^*&C\end{pmatrix},\qquad
 F=\begin{pmatrix}0&BC^\dagger\\0&I_b\end{pmatrix},\qquad
 L(Y)=FYF^* .
\]
The dagger denotes the Moore--Penrose inverse. Positivity forces
\(B\) to vanish on \(\ker C\). Testing \((x,-C^\dagger B^*x)\)
gives \(A\suc BC^\dagger B^*\), hence \(L(W)\pre W\).
Since \(FJ_*=0\) and \(W=Z+J-J_*\), it follows that
\(0\pre L(J)\pre W\). Thus, for \emph{any} new law \(q\), with
\(X=J_q-J\),
\begin{equation}\label{eq:lift}
 W'=W+L(X)=W-L(J)+L(J_q)\suc0 .
\end{equation}
The positive matrix absorbs the entire change in the kernel block.
We handle the other blocks by imposing linear constraints on \(q\).

\paragraph{Zero slack.}
Among laws on the original support, maximize \(\lambda\)
subject to \(X-L(X)=\lambda J_*\). The original law gives zero,
so the optimum is nonnegative. The equality lies in the space of
Hermitian matrices with zero kernel block, of dimension \(D^2-b^2\).
Include the normalization equation. At an extreme optimum the
columns corresponding to the positive weights and the free scalar
must be independent. Otherwise we could perturb the solution in
both directions. Thus at most \(D^2-b^2\) labels remain.
The original \(Z\) still works
in \eqref{eq:cert} because \(Z+J_q-J_*=W'+\lambda J_*\suc0\).

This argument also gives the upper endpoint in \cref{thm:paired}.
For a rank-one target with output dimension \(d_{\rm out}\), the
Choi space has dimension \(d\,d_{\rm out}\). The same lift and
extreme point count give \((d\,d_{\rm out})^2-(d\,d_{\rm out}-1)^2
=2d\,d_{\rm out}-1\).

For square channels, Carathéodory's theorem gives \(h+1\) labels.
If the target lies outside the hull, \(h\) suffice. Indeed, if
the hull has full dimension, a closest point lies on a proper face
since we could move any interior point toward the target.
At zero error, positivity forces each active Choi matrix to have
range inside the target range. Fixed trace then gives affine
dimension at most \(r^2-1\).
Combining the bounds gives the upper count in \eqref{eq:exact}.

\paragraph{Positive slack.}
For a Hermitian input matrix \(H\), put
\[
 R(H)=\big[(I\otimes H)J_*+J_*(I\otimes H)\big]/2 .
\]
This has zero kernel block and \(TR(H)=H\). The corresponding
map applies \(V\) to \((H^\top\rho+\rho H^\top)/2\).
Since a channel contracts the trace norm on Hermitian inputs,
the output on any joint state with a reference has trace norm
at most \(\|H\|\). Now impose just
\[
 (I-RT)(X-L(X))=0 .
\]
Since \(R\) is a right inverse of \(T\), this imposes at most
\(D^2-b^2-D=\ell\) real constraints. As \(TX=0\), the part left over is
\(X-L(X)=-R(TL(X))\).

By \cref{lem:selection} in \cref{app:selection}, we can preserve
these equations and normalization exactly while approximating
the mean of \(m\times m\) positive semidefinite matrices within
factors \(1\pm\eps\) in positive order. This takes at most
\(\ell+1+\lceil512m/\eps^2\rceil\) labels. To bound the excess in
\eqref{eq:excess}, we need the coefficient of \(\ell\) to be one.
Friedland~\cite[Thm.~3.1]{friedland} gives this order with
arbitrarily many equations. The earlier bound of Lau, Wang and
Zhou~\cite[Thm.~1.2]{lau} restricts their number.

If \(d\le b\), use the matrices \(TL(J_i)\). Otherwise use
\(L(J_i)\) restricted to the \(b\)-dimensional image of \(F\)
and then take partial trace. In either case
\[
 -\eps TL(J)\pre TL(X)\pre\eps TL(J),\qquad TL(J)\pre t I .
\]
Finally \(J_*-J_q=Z-W'+R(TL(X))\). By \eqref{eq:lift} the maps
with Choi matrices \(Z,W'\) are completely positive, with
output traces on states at most \(t\) and \((1+\eps)t\).
The trace norm of the contribution from \(R(TL(X))\) is at most
\(\eps t\). Half the sum of the three bounds is \((1+\eps)t\). Taking the smaller of this
support bound and \eqref{eq:exact} proves the upper bound in
\eqref{eq:excess}.

\subsection{A sharp endpoint at every unitary error}

\begin{proposition}\label{prop:orbit}
For \(d\ge3\) and each \(0<t<1\), a library of conjugates of
one unitary has \(t_*=t\) against identity and needs \(2d^2-1\)
entries at the optimum.
\end{proposition}
\begin{proof}
Put \(k=\lfloor(d-1)/2\rfloor,\ c=\sqrt{1-t}\). Take \(k\)
eigenvalues of each sign \(e^{\pm\mathrm i\theta}\) and \(d-2k\)
ones, where \(\cos\theta=1-d(1-c)/(2k)\). Since \(4k\ge d\),
\(0<\theta<\pi\). Every conjugate \(U_i\) has normalized trace
\(c\). Use the maximally entangled input \(\ket{I}/\sqrt d\).
In a basis starting with this vector, the ideal output minus
the implemented output has first diagonal entry \(t\).
The component of the first column orthogonal to the input is
\(-c\ket{\sum p_i U_i-cI}/\sqrt d\).
If this component is nonzero, the largest eigenvalue is strictly
larger than \(t\). Conversely, if \(\sum p_i U_i=cI\), the mean
output dominates \(c^2\) times the ideal output on every pure
input with reference. Hence attaining \(t\) is equivalent to
averaging the centered conjugates \(U_i-cI\) to zero.

The centered conjugates span the \(k'=2d^2-2\) real dimensions
of traceless complex matrices. The orbit contains adjoints, and
both the real and imaginary parts of the spectrum are nonconstant.
Differences with permutations give all traceless diagonal directions
of each kind. Conjugating them gives all traceless Hermitian and
skew-Hermitian matrices. Choose finitely many spanning points and
include every eigenvalue permutation in each chosen basis.
The uniform average in each basis is zero. Since the points span
the space, zero lies in the interior of their convex hull.

Perturb the conjugating unitaries independently so every \(k'\)
centered points are linearly independent. Each determinant is
real analytic on a connected
product of unitary groups and is nonzero
somewhere because the orbit spans the space.
The finitely many sets where these determinants are nonzero have
dense open intersection. Small perturbations keep zero in the
interior because the support function varies continuously and
uniformly over the unit sphere.
Now Carathéodory gives \(k'+1\) points enclosing zero and no \(k'\)
suffice.
\end{proof}

\paragraph{Cancellation of first derivatives.}
The remaining examples in \cref{app:rank,app:frames} use circuits
approaching the target. To get second-order error, the compiler
must cancel the first derivatives in all \(\ell\) tangent directions.
We force the compiler to use \(\ell\) auxiliary labels for
this cancellation. It can still choose how to mix a second group
of labels. To control the second-order error, that mixture must
use many rank-one projections to approximate the identity from
above.
For comparison, Liu~\cite[Prop.~5.1]{liu} appends compulsory weights
to a two-sided matrix example, and Bartel~\cite[Thm.~1.1]{bartel}
studies two-sided frame bounds. Here the channel test gives only
a one-sided bound, or a variance inequality for unitaries. We use a trace
norm separation to recover even the leading constant at small slack.

\section{Compiling a fixed list}\label{sec:compile}

Given a sampler and a certified error bound, choose the list length
by \eqref{eq:tail} or \cref{app:sample}. Draw the list once and
compile each distinct circuit. Keep repeated labels in
the list so that each circuit receives its empirical weight.
Draw a fresh private index uniformly on each use. Reusing an
index can change the joint channel.

Applying the methods of \cref{sec:rank} can require access to
the full library, its Choi matrices and a solver for the distance
optimization. The families in \cref{sec:fixed} have short
generators. Time and storage costs
depend on whether the device can generate choices during
execution~\cite{fruitwala} or share code across settings~\cite{dalvi}.

\paragraph{How many Pauli frames?}
Consider one step of randomized compiling~\cite{wallman,hashim}.
Work in the error frame, with identity as target. Suppose ideal changes
of frame let us conjugate a fixed noise channel on \(n\) qubits by any tensor product of
Paulis. The uniform mixture
(the Pauli twirl) is optimal. Its half-diamond error \(t_*\) equals
the entanglement infidelity of the original channel on the maximally
mixed input. Indeed, prepare a maximally entangled state and test
for its return. Conjugating the channel leaves the failure probability
unchanged, giving the same lower bound for every mixture. Twirling
diagonalizes the Choi matrix in the vectorized Pauli basis.
The total weight on nonidentity Paulis is this failure probability,
so convexity gives the matching upper bound. For nonzero process
fidelity, the distance identity also follows from the general
unitary \(1\)-design result of Graydon, Skanes-Norman and
Wallman~\cite[Theorems~1 and~3]{graydon}.

For example, multiply a certified upper bound on average gate
infidelity relative to identity by \(1+2^{-n}\) to obtain an
upper bound on \(t_*\)~\cite[Eq.~(3)]{nielsen}. Given \(t_*\le t\le1/64\),
\(0<a\le t\) and \(0<\eta<1\), draw
\[
 \left\lceil\frac{8t(1-t)+4a/3}{a^2}
             \log\frac{2\cdot4^n}{\eta}\right\rceil
\]
independent uniform frames. By \cref{thm:sample}, their empirical
law has error at most \(t_*+a\) with probability at least \(1-\eta\).
Each distinct frame needs only one circuit. The list can retain
coherent errors, so this guarantee does not suffice for applications
that require exact Pauli twirling~\cite{cai}.

\paragraph{A 16-qubit idle.}
Suppose the only error is a fixed residual interaction
\(U=\exp(-\mathrm i\theta\sum_{j=1}^{15}Z_jZ_{j+1})\)
with \(\theta=0.01\). At the \(26\,\mathrm{kHz}\) conditional
frequency shift reported for one qubit pair by Kandala et
al.~\cite{kandala}, this angle corresponds to about \(245\,\mathrm{ns}\).
We assume equal couplings along a path and allow Pauli changes
only before and after the idle. There are \(2^{15}\) distinct
patterns of edge signs. In this model,
\[
 t_*=1-\cos^{30}\theta\simeq0.001499,\qquad
 \cost_{\Id}(t_*)=32\,768 .
\]
At the optimum the signs must be fair and mutually independent.
Throughout \(1.00074t_*\le b\le1.05t_*\), pairwise independence
of fair signs suffices and \(\cost_{\Id}(b)=16\). Four fresh bits
select a Hadamard row. The mixture has error at most \(0.0015\)
and retains coherent errors.

Pair each pattern with its negative and give the partners equal
weight. Then every odd product of signs has mean zero. With this
pairing, the minimum is exactly \(32\) circuits throughout the
interval. Allowing unequal weights within each pair leaves the
minimum unchanged.

For \(t=t_*\), \(a=0.05t_*\) and \(\eta=0.05\), the general
bound gives \(55\,606\,398\) draws to control distances to all
unitaries. Sixteen independent uniform draws meet the identity
budget \(1.05t_*\) with probability below \(2.5\cdot10^{-11}\), even after
optimizing their weights. \Cref{app:twirl} proves the comparisons.

\paragraph{When can we reuse a sampled list?}
Naik et al.~\cite[Fig.~2]{naik} demonstrated coherent exchange between
a transmon and each of nine memory modes. Model the transmon as a
bus qubit in \(\ket0\) and allow at most one excitation in the memory.
Suppose the bus must couple to one mode during an idle.
An excitation in that mode transfers to the bus with probability
\(1\%\). Ideal routing selects the mode, and a final bus phase
selects the sign of the transfer amplitude.

Draw \(36\) circuits independently and uniformly from the \(18\)
choices. For each target below, how often can this list
preserve the memory within \(1.5\) times the best error in the full
library? We compare the observed frequencies with the best choice
of weights on the observed circuits.
\begin{center}
\begin{tabular}{@{}lcc@{}}
\toprule
Target output & Empirical frequencies & After reweighting\\
\midrule
Memory and clean bus & \(4.27\times10^{-7}\) & \(0.8884\)\\
Memory alone & \(0.3047\) & \(1-8.13\times10^{-8}\)\\
\bottomrule
\end{tabular}
\end{center}
With empirical weights, no mode may occur more than six times.
If we keep the bus, the plus and minus counts must also agree
within each mode. Any imbalance shifts an \(X\) outcome probability
beyond budget on a suitable input. With the bus retained,
reweighting succeeds exactly when at least six modes have both
signs. Six equally weighted pairs suffice. A compiler free to
schedule circuits can choose the pairs directly
(\hyperref[sec:bus]{p.~\pageref*{sec:bus}}).

\paragraph{Gaps in the worst-case bounds.}
One spare output dimension makes the partially transposed Choi
matrix of an isometry singular. Our deletion example uses many
spare dimensions. For the libraries in \cref{app:paired}, we do
not know how the count falls as the allowance increases from
zero to \(d^{-1/16}\). It also remains open how the bounds in
\cref{tab:rates} depend on the target rank when that rank grows.
\Cref{thm:rank} allows the optimum to vary.

\section*{AI methodology}
The authors directed the research and selected the question. OpenAI Codex developed mathematical arguments, drafted the manuscript and figures, and implemented checks. Codex and Anthropic Claude assisted with literature searches, analysis of controlled rotations and revision. Independent model sessions checked proof steps and suggested the comparison in Theorem \cref{thm:discard}.

\clearpage
\section*{Guide to the proofs}
\Cref{app:sample} gives the sampling bounds and \cref{app:sign}
the commuting lower bound. Four steps drive the remaining lower
bounds.
\begin{itemize}
\item \textbf{Appendix C.} For a list of at most \(Nm_a/32\) labels,
either \(N/16\) deletion indices carry at least half the mass
or the \hyperref[step:phase]{phase test} gains more than \(3a\)
on over half the mass. \Cref{thm:discard} (p.~\pageref{thm:discard})
combines the two families while preserving superpositions.
\item \textbf{Appendix D.} Keep the mean in the interior of the hull.
Then \hyperref[step:span]{perturb the labels} so that no
lower-dimensional simplex of these labels contains the mean.
\item \textbf{Appendix E.} \hyperref[step:limits]{Send the perturbation
size \(s\) to zero first} to force all \(\ell\) auxiliary labels. Only
then let the mass on the main labels tend to zero.
\item \textbf{Appendix F.} For each set omitting at least a fixed
fraction of the \(p\) projections, the \hyperref[step:net]{small-ball
bound after covering} is at most \(e^{-3p}\), enough to sum over
\(2^p\) sets.
\end{itemize}
\Cref{app:selection} proves the matching sparsification bound.
\Cref{app:twirl} treats Pauli frames. \Cref{app:flag} proves the
flag bound and ends with the \hyperref[sec:bus]{nine-mode calculation}.

\begin{center}
\small
\begin{tabular}{@{}llp{0.55\linewidth}@{}}
\toprule
Proof & Local notation & Meaning\\
\midrule
\ref{app:sample}, p.~\pageref{app:sample} & \(s,a,\eta\) & Draws, additive tolerance, failure probability\\[3pt]
\ref{app:sign}, p.~\pageref{app:sign} & \(M,B,z\) & Labels, buckets, bias scale \(\eps\sqrt t\)\\[3pt]
\ref{app:extra}, p.~\pageref{app:extra} & \(N,M,m_a\) & Indices, signs per index, scale for active signs\\[3pt]
\ref{app:paired}, p.~\pageref{app:paired} & \(A,S,g\) & Mean matrix, testing isometry, fixed overlap\\[3pt]
\ref{app:rank}, p.~\pageref{app:rank} & \(D,b,\ell\) & Choi size, nullity, fixed-rank manifold dimension\\[3pt]
\ref{app:frames}, p.~\pageref{app:frames} & \(n,p\) & Dimension, number of projections \(n^2\)\\[3pt]
\ref{app:selection}, p.~\pageref{app:selection} & \(m,k\) & Matrix size, constraints including normalization\\[3pt]
\ref{app:twirl}, p.~\pageref{app:twirl} & \(s,z,B\) & Edge signs, test eigenvalues, error budget\\[3pt]
\ref{app:flag}, p.~\pageref{app:flag} & \(S,m,g\) & Protected inputs, their count, squared response cap\\
\bottomrule
\end{tabular}
\end{center}
\appendix
\crefalias{section}{appendix}
\section{Sampling near a target of fixed rank}\label{app:sample}

\subsection*{Bounding all tests by one matrix}
\begin{proof}[Proof of \cref{lem:tests}]
Fix a pure input on the system and a reference. To maximize
the difference in acceptance probabilities, project onto the
positive eigenspace of the ideal output minus the implemented
output. The ideal output has rank at most \(k\), so the projector
does too. Write the input vector and any unit vector in the
projector's range as matrices \(P,F\) of Frobenius norm one,
with reference index last. For \(\Phi_p\), the corresponding rank-one
effect has payoff \(\bra{X}J_p\ket{X}\), with \(X=FP^*\), since
\(\tr(F^*K_jP)=\tr(X^*K_j)\). By the Schmidt decomposition
\cite[Prop.~8]{vidal},
\[
 \|(\Proj{X})^\Gamma\|_*=\|X\|_*^2
       \le \|F\|_{\HS}^2\|P\|_{\HS}^2=1 .
\]
Apply the partial transpose to both matrices in the trace pairing.
The payoff of this effect then changes by at most
\(\|(J_p-J_q)^\Gamma\|\) when we replace \(p\) by \(q\).
Sum over an orthonormal basis of the test subspace. An optimal test
for one law is feasible for the other, so exchanging the laws
bounds the absolute difference. Pure inputs suffice because we
can enlarge the reference to purify any input.

To prove the contraction bound, we adapt the swap argument of
Fullwood~\cite[proof of Prop.~2.8(vi)]{fullwood}.
Let \(\mathcal X,\mathcal Y\) denote the input and output spaces.
For two lists of maps \(K_j,L_j:\mathcal X\to\mathcal Y\) define
\[
 R(K)=\sum_j K_j^*K_j,\qquad
 S(K,L)=\Big(\sum_j\ket{K_j}\bra{L_j}\Big)^\Gamma
       =\Big(\sum_j K_j\otimes L_j^*\Big)\mathsf F ,
\]
where \(\mathsf F:\mathcal Y\otimes\mathcal X\to
\mathcal X\otimes\mathcal Y\) swaps the factors. Thus \(S(K,L)\)
acts on \(\mathcal Y\otimes\mathcal X\). After the swap, apply
the block column with entries \(K_j\otimes I\), then the block row
with entries \(I\otimes L_j^*\). Bounding the squared norm of the row
by \(\|R(L)\|\) gives
\begin{equation}\label{eq:swap}
 S(K,L)^*S(K,L)\pre \|R(L)\|(I\otimes R(K)).
\end{equation}
For every \(Z\suc0\), this gives \(\|Z^\Gamma\|\le\|\Trout Z\|\).
To see this, factor \(Z\) into vectorized columns and take \(K=L\)
in \eqref{eq:swap}. Then \(R(K)=(\Trout Z)^\top\).

Finally, the semidefinite program for channel
distance~\cite[Sec.~4]{watrous} gives
\begin{equation}\label{eq:cert}
 \delta_V(p)\le t\quad\Longleftrightarrow\quad
 J(V)-J_p=Z-W,\qquad Z,W\suc0,\qquad
 \Trout Z=\Trout W\pre t I
\end{equation}
for some \(Z,W\). Indeed the primal maximizes
\(\tr[(J(V)-J_p)E]\) over \(0\pre E\pre I\otimes\rho\) with
\(\rho\) a density matrix. The choice \(\rho=I/d\),
\(E=I/(2d)\) is strictly feasible. The dual minimizes the scalar
bound on \(\Trout Z\) subject to \(Z\suc0\) and
\(Z\suc J(V)-J_p\). Apply the partial transpose in
\eqref{eq:cert}. Each positive term has partially transposed
norm at most \(t\) by the preceding bound. The triangle inequality
gives the last assertion.
\end{proof}

\subsection*{Unequal matrix variances}
The logarithm in the denominator of \eqref{eq:fixed} comes from
a moment bound that treats the two matrix variances separately.

\begin{lemma}\label{lem:asymmetric}
Let \(A_j\) be complex matrices of common size \(l\times m\) with
\(\sum_j A_j^*A_j\pre tI\), \(\sum_j A_jA_j^*\pre I\), \(0<t<1\).
For independent fair signs \(\sigma_j\),
\[
 \E\left\|\sum_j\sigma_j A_j\right\|
 \le \sqrt{\pi e/2}\sqrt{1+2\log(2m)/\log(1/t)} .
\]
\end{lemma}
\begin{proof}
First take independent standard real Gaussians \(g_j\) and put
\(X=\sum_j g_j A_j,\ V=XX^*,\ T_p=\E\tr V^p\).
Then \(T_1\le mt\). For \(p\ge2\), apply Gaussian integration
by parts~\cite[Sec.~6]{troppmoment} to
\(\sum_j\E g_j\tr(A_jX^*V^{p-1})=T_p\). Differentiating the
first \(X^*\) contributes at most \(T_{p-1}\) by the row variance
bound. Differentiating each of the remaining factors inserts
\(XA_j^*+A_jX^*\) between \(V^\ell\) and
\(V^{p-2-\ell}\) for \(0\le\ell\le p-2\).

Pad \(X,A_j\) with zero rows or columns to make them square.
Take a singular value decomposition \(X=U\operatorname{diag}(\sqrt{v_b})W^*\)
and write \((A_j)_{cb}\) for entry \(c,b\) of \(U^*A_jW\). Thus
\(c\) indexes the left singular vectors and \(b\) the right ones.
At fixed \(X\), the \(XA_j^*\) insertion gives
\[
 D_\ell=\sum_{j,c,b}|(A_j)_{cb}|^2 v_b^{\ell+1} v_c^{p-2-\ell}
 \le t^{(\ell+1)/(p-1)}\tr V^{p-1}.
\]
Hölder's inequality interpolates between the sums with the entire
power \(p-1\) on the column index and on the row index. The two
variance bounds give \(t\tr V^{p-1}\) and \(\tr V^{p-1}\), respectively.
The other insertion gives a sum of terms
\((A_j)_{cb}(A_j)_{bc}v_b^{\ell+1/2}v_c^{p-3/2-\ell}\).
By Cauchy--Schwarz, the absolute value of this sum is at most
\(\sqrt{D_\ell D_{p-2-\ell}}\), where we exchange the two indices
in the second sum of squares. Bound the geometric mean by the
arithmetic mean and sum over the insertions. Since \(t^x\) decreases
on \([0,1]\), the right-endpoint Riemann sum underestimates the
integral. We obtain
\[
 T_p\le\left(1+2\sum_{j=1}^{p-1}t^{j/(p-1)}\right)T_{p-1}
 \le\left(1+\frac{2(p-1)}{\log(1/t)}\right)T_{p-1}.
\]
Iterate the recurrence with \(p=\lceil\log(2m)\rceil\) and use
\(\E\|X\|\le T_p^{1/(2p)}\).
For \(m=1\), we need only \(T_1\). In all cases
\((mt)^{1/(2p)}\le\sqrt e\) and \(p-1\le\log(2m)\).
To pass from Gaussians to signs, condition on the Gaussian signs
and apply Jensen's inequality to the norm. Dividing by the mean
absolute value of a standard Gaussian gives the factor \(\sqrt{\pi/2}\).
\end{proof}

\paragraph{Comparison with other Gaussian bounds.}
Before conditioning, the proof gives the Gaussian version of
\cref{lem:asymmetric} with \(\sqrt e\) in place of
\(\sqrt{\pi e/2}\). Keeping the two variance bounds separate matters
even for a single row. For \(A_i=e_i^*/\sqrt p\), \(1\le i\le p\),
the estimate stays bounded as \(p\) grows since \(m=p\) and \(t=1/p\).
For the Hermitian dilation of this row, the first term in Tropp's
second-order bound~\cite[Cor.~3.6]{troppmoment} grows as
\((\log p)^{1/4}\) because the variance parameter is one.
Bandeira, Boedihardjo and van Handel~\cite[Cor.~2.2]{bbvh} also
use the covariance of the entries. A refinement by Bandeira et
al.~\cite[Thm.~1.5]{fock} gives \(2\sigma+6\kappa\sqrt{\log D}\)
for the Gaussian sum of the Hermitian dilations
\(H_i=\left(\begin{smallmatrix}0&A_i\\A_i^*&0\end{smallmatrix}\right)\)
of size \(D=l+m\), where
\[
 \sigma^2=\Big\|\sum_i H_i^2\Big\|,\qquad
 \kappa^2=\lambda_{\max}\big([H_jH_i]_{i,j}\big).
\]
The dilation preserves the norm. On such dilations, either our
Gaussian estimate or this refinement can give the tighter bound.

For \(p\ge2\), let \(P\) project onto the symmetric tensors in
\(\C^p\otimes\C^p\) and set
\(A_i^*x=\sqrt{2/(p+1)}\,P(e_i\otimes x)\), \(1\le i\le p\),
with codomain \(\operatorname{ran}P\).
We obtain \(\sum A_i^*A_i=2I/(p+1)\) by summing the coordinate
projections between two copies of \(P\). Since
\(A_j A_i^*=(\delta_{ij}I+e_i e_j^*)/(p+1)\), we have
\(\sum A_iA_i^*=I\). The block matrix \([A_j A_i^*]_{i,j}\)
fixes the vector with blocks \(e_i\), so \(\kappa\ge1\).
Here \(m=p(p+1)/2\) and \(t=2/(p+1)\). Our estimate stays
bounded while the term with \(\kappa\) grows.

Conversely, take the direct sum of \(b=\lceil e^p\rceil\) independent
copies of the Gaussian row with coefficients \(e_i^*/\sqrt p\).
Now \(m=bp\), \(t=1/p\) and \(\sigma=1\). Products across copies
vanish. Within each copy, the two blocks of \([H_jH_i]_{i,j}\)
are the identity and the tensor swap, each divided by \(p\).
Thus \(\kappa=1/\sqrt p\). The estimate in~\cite{fock} stays
bounded while ours grows as \(\sqrt{p/\log p}\).

\paragraph{Projecting onto the reference.}
Fix coordinates on the \(r\)-dimensional complex span of the reference
Kraus matrices. Among bases \(V_h\) in the operator norm unit ball,
choose one that maximizes the absolute determinant. Its dual functionals
\(f_h\) have norm one. Replacing a column by any vector in the
ball multiplies the determinant by the value of the corresponding
functional on that vector. Maximality bounds this value by one in
modulus, with equality on the original column. By Hahn--Banach,
extend the functionals with norm one and write \(PK=\sum_h f_h(K)V_h\).
For a Kraus list \(K=(K_j)\), apply \(P\) to each operator to obtain
\(U=PK,\ B=(I-P)K\). Then
\[
 \sum_j|f_h(K_j)|^2\le\|R(K)\|,\quad
 \|R(U)\|^{1/2}\le r\|R(K)\|^{1/2},\quad
 \|R(B)\|^{1/2}\le (1+r)\|R(K)\|^{1/2}.
\]
For the first inequality, Cauchy--Schwarz gives
\(\|\sum_j u_jK_j\|\le\|R(K)\|^{1/2}\) for every unit coefficient
vector \(u\). Apply a dual functional and take the supremum over
these vectors. The other two bounds follow from the triangle
inequality for vertically stacked operators.

For the list \(K_i\) of label \(i\), denote the two parts by
\(U_i,B_i\) and set \(c=1+r\). We claim that \(\E R(B_i)\pre c^2tI\).
To see this, apply \eqref{eq:cert} in vectorized coordinates.
Since \(I-P\) vanishes on the range of the reference Choi matrix,
\[
 (I-P)J_p(I-P)^*\pre (I-P)W(I-P)^* .
\]
Trace out the output and transpose. The left side becomes
\(\E R(B_i)\). On the right, apply the last bound for stacked
operators to a factorization of \(W\).
The argument does not require \(P\) to be orthogonal.

\paragraph{Concentration.}
Write \(Y_i=S(U_i,U_i)+S(B_i,K_i)+S(B_i,U_i)^*\).
The first term is a linear combination of \(r^2\) fixed matrices
\(S(V_h,V_l)\), each of norm at most one by \eqref{eq:swap}.
The coefficients
\(\sum_j f_h(K_{ij})\overline{f_l(K_{ij})}\) have magnitude at most
one. Estimate each coefficient by its sample mean. Summing their
standard deviations bounds the expected norm error for the first
term by \(r^2/\sqrt s\).
For the two remaining terms, take \(L_i=K_i\) or \(L_i=U_i\)
and put \(F_i=S(B_i,L_i)/c^2\).
By \eqref{eq:swap}, we have \(\|F_i\|\le1\) and
\(\E F_i^*F_i\pre tI\).

With \(m=d\,d_{\rm out}\), pair each of the \(s\) draws of \(F\)
with an independent copy and denote their differences by \(G_j\).
Then \(\|G_j\|\le2\) and \(\E G_j^*G_j\pre2tI\).
The matrix Chernoff bound~\cite[Cor.~5.2]{tropp} gives
\(\sum G_j^*G_j\pre9stI\) except with probability at most
\(m e^{-st}\). For \(G_j^*G_j/4\pre I\), take \(R=1\), a mean bound
of \(st/2\) and a threshold of \(9st/4\). The exponential decay
rate is \((9/4)\log(9/2)-7/4>1\).
Independent sign changes preserve this event, and
\(\sum G_jG_j^*\pre4sI\) always holds. Jensen's inequality and
exchangeability within each pair give the first inequality below.
For the second, apply \cref{lem:asymmetric} to \(G_j/(3\sqrt s)\)
on the event above and use the norm bound otherwise.
The sample mean \(\bar F\) therefore satisfies
\[
 \E\|\bar F-\E F_i\|
 \le s^{-1}\E\Big\|\sum_j\sigma_jG_j\Big\|
 \le 3\sqrt{\frac{\pi e}{2s}}\sqrt{1+\frac{2\log(2m)}{\log(1/t)}}
        +2m e^{-st}.
\]
Changing one draw changes the norm error of the sample mean of \(Y_i\)
by at most \(2/s\). By the bounded differences inequality, the error
is at most its expectation plus \(\sqrt{2\log(1/\eta)/s}\)
with probability at least \(1-\eta\). We bound the expectation by
adding the two residual estimates to the estimate for the reference
term and using \(6\sqrt{\pi e/2}<13\).

\paragraph{Choosing the sample size.}
Given a reference of rank at most \(r\) within distance \(t\) of the
mixture, take \(L=\log(1/t)\) and double \(s\) from one until
\begin{equation}\label{eq:choose}
 r\left(\frac{r^2+13(r+1)^2\sqrt{1+2\log(2m)/L}
                  +\sqrt{2\log(1/\eta)}}{\sqrt{s}}
         +4(r+1)^2m e^{-st}\right)\le a .
\end{equation}
The left side bounds the change in distance for all queries of
rank at most \(r\) by \cref{lem:tests}. To obtain the closed form
in \eqref{eq:fixed}, put
\(K=r(r+1)^2\) and \(H=1+\log(2m)/(2L)+\log(1/\eta)\).
Since \(1+2\log(2m)/L\le4H\), the coefficient of \(1/\sqrt s\),
including the outer factor \(r\), is at most
\((1+26+\sqrt2/4)K\sqrt H\le27.5K\sqrt H\).
For \(s\ge784K^2H/a^2\), this term contributes at most \(55a/56\).
Also \(t/a^2\ge1/a\ge\max\{L,\log(1/a)\}\), so
\[
 st\ge784K^2\big(\tfrac12\log(2m)+\log(1/a)\big)\ge\log(224Km/a).
\]
The exponential term therefore contributes at most \(a/56\).

Even without a nearby reference, the variance is at most one and
the centered matrices have norm at most two. The two-sided matrix
Bernstein inequality therefore gives the sufficient sample size
\[
 s\ge(2+4a/(3r))\,r^2\log(2m/\eta)/a^2 .
\]
One may use the smallest applicable bound, including
\eqref{eq:tail} for unitary queries.

\paragraph{Explicit factors in \cref{tab:rates}.}
Put \(U=n/(\eps^2 t)\), \(F=n/(\eps^2 t^2 L)\).
In the range of \cref{thm:budget}, the middle column gives lower
bounds on the support required for specific libraries, even with
optimized weights. Rounding up the last column gives a sample size
that suffices with probability at least \(3/4\). These factors
need not be close to optimal.
\[
\begin{array}{lcc}
 \text{Target} & \text{Support exceeds} & \text{Sufficient draws}\\\hline
 \text{Unitary} & 2^{-16} U & 14 U\\
 \text{Append a clean qubit} & 2^{-21}(\log 2) F & 10\,240 F\\
 \text{Reset one qubit} & 2^{-21}(\log 2) F & 207\,360 F\\
 \text{Square, rank }r\ge2 & 2^{-21}(\log 2) F & 640 r^2(r+1)^4 F
\end{array}
\]
To check the upper bounds, note that \(n\log 2\ge16L\) gives \(n\ge96\).
For \(\eta=1/4\), the factor in \eqref{eq:tail} is at most
\((8+4/3)(2+3/96)\log 2<14\) after extracting \(U\).
In the last three rows, \(m\le2d^2\), so
\(HL/n\le(1+1/96+(1+\log 4)/16)\log 2<0.81\).
Apply \eqref{eq:fixed} with ranks \(1,2,r\), respectively.
For the first lower bound, \cref{app:sign} rules out support sizes up
to \(\lfloor B/(2^{12}\eps^2t)\rfloor\) with \(B>n/16\).
The remaining examples in \cref{app:extra} require more than
\(k/(2^{17}\eps^2 t^2)\) entries, with
\(k\ge n\log 2/(16L)\).

\subsection*{Four entries can preserve an exponential family of tests}\label{sec:pauli}
Consider \(n\ge3\) qubits and a library indexed by the \(d^2-1\)
nonidentity Pauli strings \(P\), ignoring phases. Its entries are
\((1-t)\Id+t\ad_P\), with \(\ad_P(\rho)=P\rho P^*\).
Let \(p\) be uniform. On a maximally entangled input, different
Paulis produce orthogonal vectors. Thus every law has error \(t\)
to identity, and omitting all but \(s\) labels costs at least
\(t(1-s/(d^2-1))\) in distance to \(\Phi_p\).

Now take the four Paulis on the first qubit tensored with one
fixed nonidentity Pauli on the others. Their uniform Pauli channel
depolarizes the first qubit and acts unitarily on the rest. Its
partially transposed Choi matrix has norm \(1/2\) by the tensor product.
For the uniform nonidentity Pauli channel the matrix is
\((dI-\mathsf F)/(d^2-1)\), of norm \(1/(d-1)\).
For either channel, the argument in the proof of \cref{lem:tests} bounds the
probability of a rank-one outcome on any joint pure input
by the corresponding norm. Since both probabilities are
nonnegative, they differ by at most \(1/2\). After restoring the
identity component and optimizing over tests, we find that the
four entries preserve the distance to every unitary within \(t/2\).
Approximating \(\Phi_p\) itself to this tolerance requires at least
\(d^2/2\) entries.

Short lists of unitaries can bring every unassisted input close
to the maximally mixed state~\cite{hlsw,ambainis,dickinson,aubrun}.
Here a maximally entangled input reveals which Pauli acted.
A nonidentity outcome identifies the label. The identity outcome
is common to all labels.

\section{A reversible family of commuting gates}\label{app:sign}

The circuit evaluates one entry of a fixed sign array. To test a
short list, we change the distribution on rows. Only the test
needs this distribution. We first show how a single extra bit
lets us bias many signs at once.

\paragraph{Biasing a group of signs.}
Let \(\sigma\) be a vector of unbiased four-wise independent signs.
Multiply every coordinate by the same extra sign with conditional
mean \(\lambda(\sigma)\in[-1,1]\). The resulting vector has mean
\(\E[\lambda(\sigma)\sigma]\). The attainable means form a compact
convex set. Its support function
in direction \(y\) is \(\E|y\cdot\sigma|\), attained by taking
\(\lambda\) to be the sign of \(Y=y\cdot\sigma\).
Four-wise independence gives
\[
 \E Y^2=\|y\|_2^2,\qquad
 \E Y^4=3\|y\|_2^4-2\sum_i y_i^4 .
\]
For \(y\ne0\), H\"older's inequality applied to
\(|Y|^{2/3}|Y|^{4/3}\) yields
\[
 \E|Y|\ge\frac{(\E Y^2)^{3/2}}{(\E Y^4)^{1/2}}
 \ge\frac{\|y\|_2}{\sqrt3}.
\]
By separation, the attainable set contains the entire ball of
radius \(1/\sqrt3\). We will assign one extra sign to each group
and keep its vector of biases in that ball.

\paragraph{Fixed array.}
Set
\[
 L=\lfloor n/7\rfloor,\quad M=2^L,\quad
 B=2^{\lfloor\log_2(n/8)\rfloor},\quad
 s=\lfloor B/(2^{12}z^2)\rfloor .
\]
For sufficiently large \(n\), \(1\le s\le M/16\) throughout the
stated range since \(z^2\ge(\eps t)^2\ge2^{-n/8}\).
Identify the labels with a binary field of size \(M\) in a fixed bit
basis. Read the first \(L\) address bits as a displacement \(g\),
replacing zero with one. Match \(i\) with \(i+g\) and take the
smaller bit string \(x\) as the first endpoint. Give this endpoint
the sign \(\sigma_x w_{h(x)}\) and its partner the opposite sign.
The remaining address bits determine these signs as follows.
\begin{itemize}
 \item The bucket index \(h(x)\) consists of the first \(\log_2 B\)
 bits of \(b x\) for a field element \(b\) in the address.
 \item To determine \(\sigma_x\), evaluate a polynomial of degree
 at most three at \(x\) and read one fixed bit of its value.
 The address supplies the four field coefficients.
 \item The register \(w\) holds \(B\) independent sign choices.
\end{itemize}
Including the bit \(\tau\), the circuit uses \(1+6L+B\le n\) input
bits. Varying the unused bits repeats the same row. Complementing
\(w\) reverses all signs. For a given column, computing the sign
at one address takes a comparison, a constant number of field
operations and a binary multiplexer. Polynomial multiplication and
reduction modulo a fixed irreducible polynomial cost \(O(L^2)\)
Boolean operations. Retain the intermediate results and conjugate
the \(\theta\) rotation on the final bit by a flip controlled on
the computed sign. Then reverse the computation to restore the
work bits.

\paragraph{Choosing the distribution on rows.}
To realize \(\gamma\) in \eqref{eq:signbias}, we may choose a
different law on the same addresses for each set of \(s\) labels.
Draw \(g\) uniformly from the nonzero elements.
Independently draw \(b\) and the four
polynomial coefficients uniformly from the field. Choose the
bucket signs \(w\) last, conditional on all six field elements.
For each displacement, it suffices to give the first endpoints
mean signs \(f_x=(M-1)(\gamma_x-\gamma_{x+g})/M\).
The second endpoint has the opposite mean. Thus, after averaging
over its partner, label \(i\) has mean
\(M^{-1}\sum_{j\ne i}(\gamma_i-\gamma_j)=\gamma_i\) because
\(\sum_j\gamma_j=0\). At most \(s\) edges have nonzero means, and
\[
 \|f\|_\infty\le (16/15)3z\le2/5,\qquad \sum_x f_x^2\le11sz^2.
\]
Fix \(g\) and call the first endpoints keys. The hash function \(h\)
partitions them into buckets. We discard a bucket when the
sum of \(f_y^2\) over its keys exceeds \(1/4\). Let \(p_x\)
be the probability over \(b\) alone that the bucket of \(x\)
survives. For \(y\ne x\), the field element \(b(x-y)\) is
uniform, so the two keys collide with probability \(1/B\).
By Markov's inequality,
\[
 1-p_x\le
 \frac{\sum_{y\ne x}f_y^2/B}{1/4-f_x^2}
 \le\frac{11/4096}{1/4-4/25}<1/8.
\]
To compensate for discarded trials, we prescribe mean \(f_x/p_x\)
for each key when its bucket survives. In each
surviving bucket, the vector of these means has Euclidean norm
at most \((8/7)(1/2)=4/7<1/\sqrt3\).

For fixed \(g,b\), the polynomial is still uniform. By cubic
interpolation, its values at any four distinct keys are independent
and uniform. Taking one bit of each value preserves independence.
The ball argument gives a function \(\lambda_h\) of the polynomial
signs in each surviving bucket \(h\) such that
\(\E[\sigma_x\lambda_h]=f_x/p_x\) for every key in that bucket.
Set \(w_h=1\) with conditional probability \((1+\lambda_h)/2\)
and use a fair bit for each discarded bucket. Draw these bits
independently given the polynomial. All buckets can use the same
polynomial because we prescribe the mean of each product separately.
Thus, for fixed \(g,b\), averaging over the coefficients and bucket
bits gives
\[
 \E[\sigma_x w_{h(x)}\mid g,b]
 =\mathbf1_{\{h(x)\text{ retained}\}} f_x/p_x .
\]
Averaging over \(b\) cancels \(p_x\), giving the required \(f_x\).

\subsection*{Testing the average operator}\label{sec:mean-test}
Return to the commuting gates of \cref{sec:signs}, with
\(c=\cos\theta\), \(\sin^2\theta=t/2\) and \(c\sin\alpha=t/\sqrt2\).
The sufficient mixing condition \(2\|I-A\|\le(1+\eps)t\)
for a mean of unitaries \(A\)~\cite{chen} fails here for
\(\eps\le1/2\), even with all labels and arbitrary phases.
Indeed, the two diagonal entries on opposite rows at fixed \(\tau\)
average to \(ve^{\mathrm i\tau\alpha}\) for a common \(|v|\le c\).
Averaging the squared distances for both \(\tau\)'s gives
\[
 \|I-A\|^2\ge\sin^2\alpha+|\cos\alpha-v|^2
 \ge (1-c\cos\alpha)^2+t^2/2>9t^2/16,
\]
since \(\cos\alpha>c\) and \(c\cos\alpha<1-t/4\).
The uniform mixture attains the required accuracy even though the mixing
condition fails.

\subsection*{Comparison with classical games}
If each gate can use an arbitrary table, a binary matrix game gives
the same order of support at a fixed tolerance.
For a binary loss matrix \(A\) and a nonempty column set \(J\), write
\[
 v_J=\min_{q\in\Delta_J}\max_i(Aq)_i
     =\max_x\min_{j\in J}(A^\top x)_j ,
\]
where \(x\) is a law on rows. Choose \(0<\lambda\le1\) and
\(\cos\theta=1-\lambda\). For each column, take both diagonal gates
\[
 U_{j,\sigma}\ket{i,\tau}
 =e^{\mathrm i\sigma\tau\theta A_{ij}}\ket{i,\tau},
 \qquad \sigma,\tau\in\{-1,1\}.
\]
Among mixtures of gates from \(J\), the optimal error against the identity is
\(f(v_J)\), where \(f(u)=1-(1-\lambda u)^2\).

For the lower bound, take a maximizing \(x\) and give each basis
state \(\ket{i,\tau}\) amplitude \(\sqrt{x_i/2}\). In column \(j\),
either output has overlap \(1-\lambda(A^\top x)_j\) with the input.
The probability of failing to return to the input is therefore
at least \(f(v_J)\) for every label, even if some signs are absent.

For the upper bound, take a minimizing \(q\) and split each
column's mass equally between the two signs. The mean gate \(M\)
is diagonal with entries
\(1-\lambda(Aq)_i\in[1-\lambda v_J,1]\). For any pure input
\(\psi\) with a reference, the output dominates \(\Proj{M\psi}\),
where the mean gate acts as the identity on the reference.
A rank-one test suffices since the ideal output is pure.
For a unit test vector \(\phi\),
put \(b_z=\overline{\phi_z}\psi_z\) in the joint basis. The test
payoff is at most
\[
 |\ip{\phi}{\psi}|^2-|\ip{\phi}{M\psi}|^2
 =\sum_{z,w}b_z\overline{b_w}(1-M_zM_w)
 \le f(v_J)\Big(\sum_z|b_z|\Big)^2\le f(v_J).
\]
Let \(k\) be the minimum number of columns needed to achieve a
game value at most \(u\in[0,1]\). To achieve error at most \(f(u)\),
at least \(k\) gates are necessary and \(2k\) suffice.

To apply this comparison, put \(m=d/2\). For \(\eps\le1/10\),
use an \(m\times m\) matrix with independent Bernoulli entries
of mean \(t\). Chernoff bounds for uniform play on both sides
show that the value \(v\) of the full game satisfies
\(|v-t|\le\eps t/4\) with high probability since \(mt\eps^2\ge m d^{-1/8}\).
For \(k=\lfloor\log(m)/(1000\eps^2t)\rfloor\),
apply the bound of Klein and Young~\cite[p.~1163, Lem.~7(ii)]{klein}
with parameter \(1/4\). With probability at most \(m^{-2k}\),
a fixed \(k\)-column game has value at most \((1+3\eps)t\).
The size condition \(k\le m^{1/4}\) holds for large \(n\).
A union bound over at most \(m^k\) column sets gives a matrix for
which every such game has value above \((1+3\eps)t>(1+2\eps)v\).

For \(\eps>1/10\), use \(L=\lfloor1/(8t)\rfloor\) groups
of \(H=8\lfloor n/16\rfloor\) columns. In each group, include
the indicator row of every \(H/8\)-subset as a test. We can pad
the matrix to \(m\) rows with zeros since \(L2^H\le m\). Uniform
play over columns and uniform play over tests give \(v=1/(8L)\).
For any law achieving value at most \(3v\), a single test covers
all active columns in a group with at most \(H/8\) such columns.
Together these groups carry at most \(3vL=3/8\) of the mass.
Each remaining group has mass at most \(24v\) because eight tests
partition the group. Covering the remaining mass therefore requires
\(\Omega(LH)=\Omega(n/(\eps^2 t))\) columns.

In both cases, take \(\lambda=(1-\sqrt{1-t})/v\le1\), so that
\(f(v)=t\). Since
\[
 f((1+2\eps)v)-(1+\eps)f(v)
 =\eps\lambda v[2-(3+4\eps)\lambda v]>0,
\]
the lower bounds on the number of columns also hold for gates.
Splitting the optimal law equally between signs gives
\(2\|I-M\|=2\lambda v=2t/(1+\sqrt{1-t})\).
At \(\eps=1/2\), this law passes the sufficient mixing test that
fails on the explicit family in \cref{sec:commuting}.

\section{The isometry and reset examples}\label{app:extra}

Two tests establish the support bound for a single library across
the stated range of allowances. The first forces a law to spread
its mass over many deletion indices \(i\). The second uses the
phase differences in \cref{fig:deletions} to detect too few active
signs \(j\) at those indices. The law determines the test.
The circuit for each \((i,j)\) stays fixed.

Take the total output dimension \(D_0\) to be even, with \(D_0=2d\)
to append a flag or \(D_0=d\) to reset one. The memory dimension
is \(D_0/2\). We consider \(a_0=d^{-1/16}\le a=\eps t\le t\).
Put
\[
 \begin{gathered}
 k=\left\lfloor\frac{\log D_0}{8\log(1/t)}\right\rfloor,\quad
 N=16\left\lceil\frac{k}{4t}\right\rceil,\quad p=k/N,\\
 \gamma=\gamma(a)=32a/\sqrt t,\qquad
 m_a=\max\{2,2^{\lfloor\log_2(1/(8\gamma^2))\rfloor}\},\qquad M=m_{a_0}.
 \end{gathered}
\]
Since \(D_0\ge d\ge t^{-16}\), the argument of the first floor
is at least two. Hence \(k\ge2\) and
\(k\ge\log d/(16\log(1/t))\). Rounding \(N\) gives
\(4k/t\le N<4k/t+16\le5k/t\), so \(t/5\le p\le t/4\).
Rounding down to a power of two loses less than a factor of two.
Thus \(1/(16\gamma^2)<m_a\le M\le a_0^{-2}\). For \(a=a_0\),
we round down \(t d^{1/8}/8192\) before imposing the minimum of two.
If \(m_a\ge4\), then \(m_a\gamma^2\le1/8\). Only the test depends
on \(m_a\). For each \(i\), the library offers \(M\) choices of \(j\).
Label \((i,j)\) applies the sign \(z_j\) on a deletion.

\paragraph{A common register.}
The circuit has room for one sign vector \(z\). Giving each \(i\)
an independent vector would make the register too large. We instead
assign each \(i\) a function of the same address. The input phases
evaluate all these functions in one test.

On \(M\) coordinates, form a multiset of \(R=(M-1)M^4\) sign
vectors \(z\). Use every nonzero displacement and every choice of
cubic coefficients as in \cref{app:sign}, with all bucket signs
fixed at \(+1\). Each vector sums to zero and \(\E_z z=0\).

The shared register lets us prescribe different correlations with
the signs for different deletion indices. For every
\(b\perp\mathbf1\) with \(\|b\|_2\le1/\sqrt6\), there is a function
\(\rho\) taking values in \([-1,1]\) such that
\[
                  \E_z[\rho(z)z]=b .
\]
Only the function depends on \(b\). To prove the claim, consider
the compact convex set of attainable vectors in \(\mathbf1^\perp\). Its
support function at \(y\perp\mathbf1\) is \(\E_z|y\cdot z|\),
since we may choose \(\rho(z)\) to be the sign of \(y\cdot z\).
It suffices to bound this expectation below by \(\|y\|_2/\sqrt6\),
the support function of the desired ball.

Fix \(y\perp\mathbf1\). For the matching with displacement \(g\),
we have \(y\cdot z=\sum_{(u,v)}(y_u-y_v)\sigma_u\), with each pair
oriented from its first endpoint \(u\). Put
\(T_g=\sum_{\{u,v\}\text{ paired}}(y_u-y_v)^2\). The signs on
the first endpoints are four-wise independent, so the estimate in
\cref{app:sign} gives \(\E[|y\cdot z|\mid g]\ge\sqrt{T_g/3}\).
Each coordinate has a uniformly random partner among the other
\(M-1\) coordinates. Using \(\sum_u y_u=0\) gives
\[
 \E_g T_g=\frac{1}{M-1}\sum_{u<v}(y_u-y_v)^2
         =\frac{M}{M-1}\|y\|_2^2 .
\]
To bound the expected square root from below, use \(T_g\le2\|y\|_2^2\).
For \(y\ne0\), this gives \(\sqrt{T_g}\ge T_g/(\sqrt2\|y\|_2)\).
Consequently
\[
 \E_z|y\cdot z|\ge
 \frac{\E_g T_g}{\sqrt6\,\|y\|_2}
 =\frac{M}{M-1}\frac{\|y\|_2}{\sqrt6}.
\]
The same uniform law on addresses therefore works for every index.
Given vectors \(b_i\) in this ball, choose a function \(\rho_i\)
for each one. All the averages \(\E_z[z_j\rho_i(z)]\) then use
the same multiset.

Index the two subset levels by \((S,z,\delta)\), counting \(z\) with
multiplicity and taking \(\delta=\pm1\). Both levels fit in memory since
\[
 2R\left[\binom Nk+\binom N{k-1}\right]
 \le4R(eN/k)^k\le4a_0^{-10}t^{-2k}\le4D_0^{7/8}\le D_0/2
\]
for large \(D_0\), using \(eN/k\le5e/t\le t^{-2}\).
We call the remaining memory states spectators.

\paragraph{The circuits.}
Write \(\lambda=1-p,\ h=1-\lambda^2,\ u=\sqrt{t(t-h)}/\lambda\).
Then \(t/5\le h\le t/2\) and \(0<u\le t\).
Take the orthonormal flag basis \(v=(c,u),\,w=(-u,c)\),
where \(c=\sqrt{1-u^2}\).
On the top level, let \(P_i\) project onto sets containing \(i\).
Let \(B_i\) delete \(i\) from those sets and vanish elsewhere.
Both operators preserve the address when nonzero. Let \(D_j\)
multiply each address by \(z_j\).
Define \(V_{ij}=v\otimes S_{ij}+w\otimes T_{ij}\) using the table
below. Fix balanced signs \(s_j\) and a diagonal sign matrix
\(Z_{\rm sp}\) on the spectators. Since their number is even,
choose equally many diagonal entries of each sign.
\[
\begin{array}{c|cc}
 \text{input}& S_{ij}& T_{ij}\\\hline
 k & I-P_i & B_i D_j\\
 k-1 & \lambda I+\mathrm i\sqrt h D_j &0\\
 \text{spectators}&\lambda I+\mathrm i\sqrt h\,s_j Z_{\rm sp}&0
\end{array}
\]
The lower two rows apply phases of modulus one. The two operators
in the first row have complementary initial projections. Thus each
label defines an isometry.
Each circuit has polynomial size in \(n\) with the specified phases.
Indeed, \(\log N,\log M,k=O(n)\). Rank a subset in lexicographic
order by counting completions of each prefix. A difference of
binomial coefficients counts the completions for an interval of
possible next elements. We can therefore recover the subset from
its rank by binary search at each position. Each coefficient uses
at most \(k\) factors and has polynomial bit length. Encode
\(z\) by its displacement and four field coefficients, evaluate
one sign by field arithmetic and use one bit of \(j\) for \(s_j\).
Perform two operations before rotating the flag. First apply the
phases for the lower level and the spectators to states with
flag zero. Then perform signed
exchanges of the disjoint pairs
\(\ket{0,S,z,\delta},\ket{1,S\setminus\{i\},z,\delta}\) for
\(i\in S,\ |S|=k\). We can compute the permutation and its inverse
efficiently, so we can clear all work registers reversibly.

\paragraph{Calibration.}
By sign balance and \(\sum_i P_i=kI\) on the top level,
the uniform average of the isometries is
\(\lambda v\otimes I\). For every pure input with a reference,
the output of the mixture dominates the outer product of the mean
output vector. As in \cref{sec:commuting}, the error against the ideal
\(\ket0\otimes I\) is at most the top eigenvalue of
\[
 H=\Proj{0}-\lambda^2\Proj{v}
  =\begin{pmatrix}h-u^2&-cu\\-cu&u^2\end{pmatrix}_{v,w}.
\]
The trace is \(h\) and the determinant is \(-t(t-h)\), so the
eigenvalues are \(t\) and \(h-t\). For every pure input, the
difference between the ideal output and the outer product of the
mean has this same two-dimensional block and vanishes outside it.
The flag projector for eigenvalue \(t\) is
\((H+(t-h)I)/(2t-h)\). Choose a unit vector \(\phi=\alpha v-\beta w\)
in its range with both parameters positive. The diagonal entries give
\(\alpha^2=(t-u^2)/(2t-h)\ge1/2\) and
\(\beta^2=(t-h+u^2)/(2t-h)\ge1/4\), using \(h\ge2t^2\).
For a unit memory input \(x\), testing \(\phi\otimes x\) gives the payoff
\begin{equation}\label{eq:pay}
 t+\lambda^2\alpha^2-
 \left|\alpha\ip{x}{S_{ij}x}-\beta\ip{x}{T_{ij}x}\right|^2.
\end{equation}
Projecting onto \(\phi\) combines the two memory amplitudes before
we square the modulus. The cross term can therefore contribute
linearly in the deletion overlap. With uniform amplitudes over
the lower level and its addresses, the two inner products are
\(\lambda,0\) since \(\E_z z_j=0\). Thus the same test attains
\(t\) against every label, proving optimality.

\paragraph{Two tests for a short list.}
Fix a law \(q\) on at most \(Nm_a/32\) pairs. We show that
its error exceeds \(t+1.3a\). This margin allows the circuit
perturbations in \cref{app:paired}. The first test detects
concentration on too few deletion indices. The second detects
too few active signs per index.

\paragraph{Spreading test.}
For \(A\subset[N]\) of size \(N/16\), fix an address and use uniform
amplitudes on the \(k\)-sets inside \(A\). The inner products
are \(1-16p\,\mathbf1_{i\in A}\) and zero. Indeed, a fraction
\(k/|A|=16p\) of these sets contain each \(i\in A\), and a
deletion takes the state to the lower level. With
\(Q=\sum_{i\in A,j}q_{ij}\) and \(\lambda=1-p\),
the mean payoff in \eqref{eq:pay} is
\[
 \begin{aligned}
 &t+\alpha^2\big[(1-p)^2-(1-Q)-Q(1-16p)^2\big]\\
 &\qquad=t+\alpha^2p\big[-2+p+(32-256p)Q\big].
 \end{aligned}
\]
If \(Q\ge1/2\), the increment is at least \((14-127p)p/2>1.3t\)
since \(p\le1/256\) and \(p\ge t/5\). The test applies regardless
of support size. Every law with error at most \(t+a\) must
therefore put less than half its mass on each such set.

\phantomsection\label{step:phase}\paragraph{Phase test.}
Suppose now that every set of \(N/16\) deletion indices carries
less than half the mass. The bound of \(Nm_a/32\) active pairs
rules out \(m_a=2\), since then all the mass would lie on at most
\(N/16\) indices. Thus \(m_a\ge4\).
Call \(i\) heavy if more than \(m_a/2\) of its labels are active.
There are at most \(N/16\) heavy indices, so together they carry
less than half the mass. We leave their signs unbiased and bias
the signs at all other indices at once.

For each such \(i\) with \(l_i\) active labels, set \(b_i\) equal
to \(\gamma\) on those labels and \(-\gamma l_i/(M-l_i)\) elsewhere.
Set the vector to zero at heavy indices. The negative bias on unused
labels offsets the positive bias on active labels. Since
\(l_i\le m_a/2\le M/2\), each nonzero vector has sum zero and
\[
 \|b_i\|_2^2=\gamma^2 l_iM/(M-l_i)
       \le2l_i\gamma^2\le m_a\gamma^2\le1/8 .
\]
Thus \(\|b_i\|_2<1/\sqrt6\). Use the common register to write
\(b_i=\E_z[\rho_i(z)z]\) and set
\(\theta_i(z)=\arccos\rho_i(z)\).

Write \(C_r=\binom Nr\). Use the unit memory vector
\[
 x_{S,z,\delta}=
 \frac{\exp(\mathrm i\delta\sum_{i\in S}\theta_i(z))}
      {\sqrt{4R C_{|S|}}},\qquad |S|\in\{k,k-1\},
\]
and set all spectator amplitudes to zero. Each level has
\(2R C_{|S|}\) coordinates and accounts for half the squared norm.
For \(i\in S\), the contribution to \(\ip{x}{T_{ij}x}\) from
\(S\to S\setminus\{i\}\) includes the sign and phase factor
\[
 z_j\exp\!\left(\mathrm i\delta
 \left[\sum_{u\in S}\theta_u(z)-
       \sum_{u\in S\setminus\{i\}}\theta_u(z)\right]\right)
 = z_j e^{\mathrm i\delta\theta_i(z)} .
\]
We sum these amplitudes before taking the squared modulus in
\eqref{eq:pay}. There are \(\binom{N-1}{k-1}\) edges for each
address and each value of \(\delta\). Averaging over the two
values replaces the exponential by its cosine, giving
\[
 \ip{x}{T_{ij}x}
 =\frac{\binom{N-1}{k-1}}{2\sqrt{C_k C_{k-1}}}
       \E_z[z_j\cos\theta_i(z)]
 =\chi b_{ij}.
\]
Dividing the edge count by each level size in turn gives the two
ratios in the squared prefactor
\(\chi^2=\tfrac14(k/N)((N-k+1)/N)\). The two contributions to
\(\ip{x}{S_{ij}x}\) are \((1-p)/2\) and \(\lambda/2\)
since \(\E_z z_j=0\). Their sum is \(\lambda\).
The bounds on the deletion probability give
\(\sqrt t/5\le\chi\le\sqrt t/4\). Here \(m_a\ge4\) gives
\(\gamma^2\le1/32\), so \(\chi\gamma\le\chi\le1/32\).
Equation \eqref{eq:pay} gives payoff \(t\) at heavy indices.
At each remaining active pair the payoff is
\[
 t+\chi\gamma(2\lambda\alpha\beta-\beta^2\chi\gamma)>t+3a
\]
since \(2\lambda\alpha\beta>0.70\) and \(\chi\gamma\ge32a/5\).
These pairs carry more than half the mass, so the mean increment
exceeds \(3a/2\). In either case, the error exceeds \(t+1.3a\).
A law within budget therefore needs more than
\(Nm_a/32>k/(2^{17}a^2)\) pairs.

\paragraph{A polynomial library for one allowance.}\hypertarget{one-allowance}{}
For the appended flag at \(t=1/n\) and \(a=t/2\), build the sign
register with \(M=m_a\) in place of \(m_{a_0}\).
The smaller register still fits, and sign balance gives the same
optimum \(t\). Both tests allow equality in \(m_a\le M\).
Here \(1/(8\gamma^2)=n/2048\), so \(M=\Theta(n)\) and
\(N=\Theta(n^2/\log n)\). Thus, from a library of \(NM\) circuits,
one needs more than \(NM/32\) to achieve error at most \(3/(2n)\).
The larger register lets a single library handle all allowances
down to \(a_0\).

\paragraph{Square channels.}
For \(D_0=d\), apply the same map to memory before the target
and before each isometry. Its Kraus operators are
\(\bra0\otimes I\) and \(\bra1\otimes U_j/\sqrt{r-1}\),
\(1\le j\le r-1\), where the \(U_j\) are distinct Pauli strings
with the identity first. Such strings exist for fixed \(r\ge2\)
and large \(d\). The Kraus operators are linearly independent and
remain so after composition with an isometry. The zero branch
provides a channel that is a right inverse of the map to memory.
Contractivity under composition with the map and with its right
inverse gives equality of distances for every law. At \(r=2\),
the map simply discards the flag.

\subsection*{Keeping or discarding the flag}

The opening table allows a different library in each row. To compare
the two entries in its last column, we can keep the circuits fixed
and change only which outputs the user receives.

\begin{theorem}[One library for both output choices]\label{thm:discard}
For all sufficiently large \(n\), there is a finite library of
isometries from \(n\) qubits to \(n\) qubits and a flag.
If we keep the flag, the target appends \(\ket0\). If we discard
it, the target is identity on the memory. The uniform law attains
the optimum \(t=1/n\) in both cases. At error budget \(3t/2\),
the minimum support is \(\Theta(n^3/\log n)\) with the flag and
\(\Theta(n^2)\) without it.
\end{theorem}

\begin{proof}
Split the memory into two orthogonal subspaces of equal dimension.
Use all pairs of labels from the deletion construction above and
the commuting family of \cref{sec:signs}. On the first subspace
apply the deletion isometry. On the second apply the commuting
gate and append \(\ket0\). Each circuit preserves the subspace index without
measuring it. Both constructions fit since
\(2^{n-1}\ge(2n)^{16}\) for large \(n\).

\emph{Matching the two means.}
An input can be a superposition across the two subspaces, so we
must control the relative phase. The first mean is
\(\lambda v\otimes I\), with \(v=(c,u)\),
\(h=1-\lambda^2\in[t/5,t/2]\) and \(\lambda u=\sqrt{t(t-h)}\).
Using these \(c,u\), change the commuting gates' angles to
\(\cos\theta=\lambda\) and \(\sin\alpha=u\) in the first quadrant.
The row signs balance, so the second mean is
\(\lambda\ket0\otimes e^{\mathrm i\alpha Z}\).

For any pure input with a reference let \(x\) be the ideal output
with the flag and \(y\) the average output \emph{vector}.
In either subspace \(\|y\|=\lambda\) and
\(\operatorname{Re}\ip{x}{y}=\lambda c\).
Orthogonality gives these same identities on every unit
superposition. Thus the component of \(y\) perpendicular to \(x\)
has length at most \(\lambda u\). The average output state
dominates \(\Proj{y}\), so the two-dimensional calculation in
\cref{sec:signs} bounds the error by \(F(h,\lambda u)=t\).
Discarding the flag can only decrease it.

\emph{Testing the second subspace.}
Use the row test of \cref{sec:signs}. If the active columns have
the same mean sign \(\gamma\), all their output vectors project
onto the same vector
\(e^{\mathrm i\alpha Z}(\lambda\psi+\mathrm i\sqrt h\,\gamma Z\psi)\)
in the test plane. The flag is always zero there. The best
projector in that plane gives a difference in acceptance probability
of
\[
 F\big(h(1-\gamma^2),\lambda u+\sqrt h\,\gamma c\big).
\]
Equal weights on opposite rows give \(\gamma=0\) for every column,
certifying the lower bound \(t\) for both optima.

Put \(z=\sqrt t/2\) and take the threshold
\(s=\Theta((n-1)/z^2)\) of \cref{app:sign} on \(n-1\) qubits.
If a law uses at most \(s\) pairs, extend its set of active
second components to size \(s\). Equation~\eqref{eq:signbias} gives
\(\gamma=3z\) on this set. With \(r=h/t\), the displayed
payoff is at least
\[
 \lambda u+\sqrt h\,\gamma c
 = t\big(\sqrt{1-r}+\tfrac32 c\sqrt r\big)>3t/2.
\]
Indeed \(u\le t\) gives \(c\ge0.99\). Replacing \(c\) by
\(0.99\) in parentheses gives a concave function of \(r\) whose values at
\(1/5\) and \(1/2\) both exceed \(3/2\). This forces quadratic
support even after discarding the flag.

With the flag, restricting the input to the first subspace
forces \(\Omega(n^3/\log n)\) first components by the deletion
bound. Neither marginal can have more labels than the joint law.
If discarding merges identical channels, choose one representative
pair per channel before taking marginals.
Apply \cref{thm:sample} to the uniform law in each case, with the
sample length for the corresponding target.
\end{proof}

\subsection*{Two separately controlled outputs}\hypertarget{split-outputs}{}
In fractional state transfer, one node sends part of a qubit
excitation to another~\cite[Eq.~(1)]{penas}. Suppose the compiler
can adjust the two outputs only separately after transfer. In the
library below, even arbitrary local rotations chosen for each label
leave the optimum at \(t\). The compiler still needs order
\(n/(t^2\log(1/t))\) original labels at budget \(2t\).
With a joint phase operation in the transfer basis, the count
drops to \(O(n/t)\) even at budget \(t\).

Carry an extra input qubit \(B\) through each of the original
circuits in this appendix and call the appended flag \(F\).
After each circuit, apply the same unitary \(U=WK\) to \(BF\).
First, \(K\) flips \(B\) when \(F=1\). Then \(W\) fixes
\(\ket{00},\ket{11}\) and acts on the ordered basis
\(\ket{10},\ket{01}\) by
\[
 W_{\rm one}=\begin{pmatrix}
  \sqrt{3/5}&-\sqrt{2/5}\\
  \sqrt{2/5}& \sqrt{3/5}
 \end{pmatrix}.
\]
In particular,
\[
 \begin{aligned}
 U\ket{00}&=\ket{00},& U\ket{01}&=\ket{11},\\
 U\ket{10}&=W\ket{10},& U\ket{11}&=W\ket{01}.
 \end{aligned}
\]
The first column of \(W_{\rm one}\) specifies the ideal transfer
of two fifths of the excitation probability. The ideal flag starts
in \(\ket0\), so \(K\) leaves the ideal operation unchanged.
For \(B\) initially in
\(\ket1\), \(K\) sends the joint state into the single-excitation
space for either flag value. Without \(K\), the component on
\(\ket{11}\) would stay outside this space.

We test both outputs and the \(n\)-qubit memory. The only free
corrections are final single-qubit unitaries on \(B\) and \(F\).
The corrections can depend on the label and share private randomness.
We count each original label once, regardless of how many corrections
it uses.

\paragraph{Local rotations.}
Without corrections, adjoining \(B\) and applying \(U\) preserve
every diamond distance, so the original upper bounds apply.
For the converse, sum the probabilities of all corrected versions
of each original label. Use the calibration, spreading and phase tests
with \(B\) initially in \(\ket1\), and rotate the test vector
\(\ket1\otimes\phi\) by \(U\). We show that no local rotations
can increase the probability that the implemented output passes
any of these tests.

Projecting the memory onto its input \(x\) commutes with both
rotations. Write \(l=\ip{x}{S_{ij}x}\) and \(b=\ip{x}{T_{ij}x}\).
For every active label, the tests give
\[
\begin{array}{c|cc}
 &l&b\\\hline
 \text{calibration}&\lambda&0\\
 \text{spreading}&1-16p\,\mathbf1_{i\in A}&0\\
 \text{phases}&\lambda&0\ \text{or}\ \chi\gamma
\end{array}
\]
In particular, \(l\ge15/16\) and \(0\le b\le1/32\). Put
\((C,S)^\top=W_{\rm one}(c,u)^\top\).
In the ordered basis of the single-excitation space, the unnormalized
projected output and the test vector have respective coordinates
\[
 (r,s)=(lC-bS,lS+bC),\qquad
 (f,g)=(\alpha C+\beta S,\alpha S-\beta C).
\]
Both pairs are nonnegative and in decreasing order. Indeed,
\(u/c\le1/60\) and \(4/5<\sqrt{2/3}<6/7\) give
\(4/5<S/C<9/10\). Now
\[
 (\beta/\alpha)^2=\frac{t-h+u^2}{t-u^2}
 \le\frac{1-(2-1/256)/5+1/64}{1-1/64}<16/25 .
\]
Thus \(f\ge g>0\). Likewise, \(b/l\le1/30<(C-S)/(C+S)\)
gives \(r\ge s\ge0\).

The two diagonal entries of a single-qubit unitary have equal
modulus \(D\), and the off-diagonal ones have equal modulus \(E\).
Write \(D',E'\) for the corresponding moduli of the other unitary.
Expand the overlap after both rotations. By the triangle inequality,
its absolute value is at most
\[
 (fr+gs)DD'+(fs+gr)EE'
 \le (fr+gs)(DD'+EE')\le fr+gs .
\]
Here \((f-g)(r-s)\ge0\) and \(D^2+E^2=D'^2+E'^2=1\).
The identity rotations attain the last expression. After squaring
the overlap and averaging over corrections, we retain every lower
bound on the ideal acceptance probability minus the implemented
one. Calibration still forces the optimum to be
\(t\), and the two support tests still require more than \(Nm_a/32\)
labels at budget \(t+a\).

For an equal split, \(1<S/C\le61/59\) and all four coordinates
remain nonnegative. The triangle inequality alone then proves
the same result for final diagonal phases. The order of \(r,s\)
can reverse, so the argument for general rotations requires the
unequal split.

\paragraph{A joint correction.}
Now allow the joint correction
\(U(I\otimes Z)U^*=W(I\otimes Z)W^*\). The equality holds because
\(K\) commutes with a phase flip on its control. Undo \(U\)
in the analysis. A fair choice between the correction and the
identity then dephases the original flag. Under the uniform law,
the output before dephasing dominates the outer product of the
mean vector \(\lambda v\otimes x\), even with a reference.
The dephased output therefore dominates \(\lambda^2c^2\) times
the ideal projector. The error is at most
\[
 t'=1-\lambda^2c^2=h+t(t-h)\le33t/64 .
\]
On the calibration input, testing against the ideal output attains
this bound for every label with either choice. Thus \(t'\) is
the optimum for the library consisting only of the original
circuits and their reflected copies.

Apply the block-diagonal case of \cref{sec:sample} before \(U\),
omitting the spectator \(B\). Since \(t'\ge h>t/4\),
\eqref{eq:tail} with tolerance \(t/4\) gives error at most
\(t'+t/4<t\) with probability at least \(3/4\) using
\(\lceil214\log(8d^2)/(3t)\rceil\) draws. Each draw requires
at most two circuits. We compare the two libraries at the same
absolute budget even though the joint correction changes the optimum.

\section{From a uniform optimizer to a maximal exact count}\label{app:paired}

We prove the claims in \cref{sec:fixed} in two steps. First, a
single test forces every optimal law to have the same mean matrix
\(A\). In each original library, this mean determines all the
probabilities. We then vary the labels while keeping the test
fixed. The new library still realizes \(A\), but representing
this mean now requires as many labels as the dimension bound permits.

Write \(D_0=d\) or \(2d\) for the output dimension and \(V\) for
the target isometry. We use the inner product
\(\ip{S}{U}_d=\tr(S^*U)/d\) and identify each matrix \(U\) with
the vector \(\widehat U=\ket{U}/\sqrt d\) it produces on the
normalized maximally entangled input.

\paragraph{A test that determines the mean.}
Let \(A\) be a weighted mean of isometries \(U_i\). For each pure input
with reference, subtract the outer product of the mean output
vector from the ideal output projector. Suppose the largest
eigenvalue of this difference is at most \(t\) for every such
input. Suppose also that for an isometry \(S\),
\begin{equation}\label{eq:rigid}
 (\Proj{\widehat V}-\Proj{\widehat A})\widehat S=t\widehat S,
 \qquad \ip{S}{U_i}_d=\ip{S}{A}_d=g\ne0\quad\text{for all }i .
\end{equation}
For any library in the same complex hyperplane
\(\mathcal H=\{U:\ip{S}{U}_d=g\}\), every law has error at least
\(t\) by the test at \(\widehat S\). A law attains \(t\) precisely
when its mean is \(A\). For sufficiency, the mixture output
dominates the outer product of the mean vector by positivity of
the covariance. Subtracting the mixture output from the rank-one
ideal output leaves at most one positive eigenvalue, which satisfies
the assumed upper bound. For necessity, equality makes \(\widehat S\) a top
eigenvector of this difference on the maximally entangled input.
Subtracting \eqref{eq:rigid} from the eigenvector equation
gives \(\bar g\sum_i q_i(\widehat U_i-\widehat A)=0\).
The overlap is nonzero, so the two means agree.

For the commuting gates, \(A=cR\) and \(V=I\). On the real plane
with orthonormal basis \(I,\mathrm i Z\), take a unit eigenvector
\(S=s_1 I+\mathrm i s_2 Z\) for the top eigenvalue in
\eqref{eq:rigid}. This matrix is unitary.
Since \(I,R\) are neither parallel nor orthogonal,
\(S^*A=gI+\mathrm i h Z\) for nonzero real \(g,h\).
The sign column \(X_i\), viewed as a diagonal matrix, is balanced
within each value of \(\tau\). Thus each
\(U_i=R\exp(\mathrm i\theta Z X_i)\) has the required overlap.
We computed the eigenvalue and proved the bound for all inputs in
\cref{sec:commuting}. Equality of means forces \(Xq=0\) for
the sign array. Take two vectors from \eqref{eq:signbias} whose
sets differ by exchanging two labels. Each vector is an average
of rows and hence orthogonal to \(q\). Subtracting the two
orthogonality equations shows that the exchanged labels have
equal probabilities.

For the appended qubit, take \(A=\lambda v\otimes I\) and
\(S=\phi\otimes I\) from \cref{app:extra}. The calibration there
gives the eigenvalue and the bound on every input. For each label,
the two blocks in the \(v,w\) basis have normalized traces
\(\lambda,0\). A fraction \(p\) of the sets on the top level
contain \(i\), the phases balance on the other levels, and the
deletion has trace zero. Thus \(g=\lambda\alpha>0\).
Equating the means in the first block gives
\(\sum_{i\in B,j}q_{ij}=k/N\) for every \(k\)-set \(B\).
Exchanging two indices shows that all first indices have the
same mass, so \(\sum_j q_{ij}=1/N\). Only deletion of \(i\)
connects \(B\) to \(B\setminus\{i\}\) for \(i\in B\). The
second block therefore gives \(\sum_j q_{ij}z_j=0\) for every
address vector \(z\). By the estimate for the common register,
these vectors span \(\mathbf1^\perp\). Thus the probabilities
within each first index are equal, and the law is uniform.

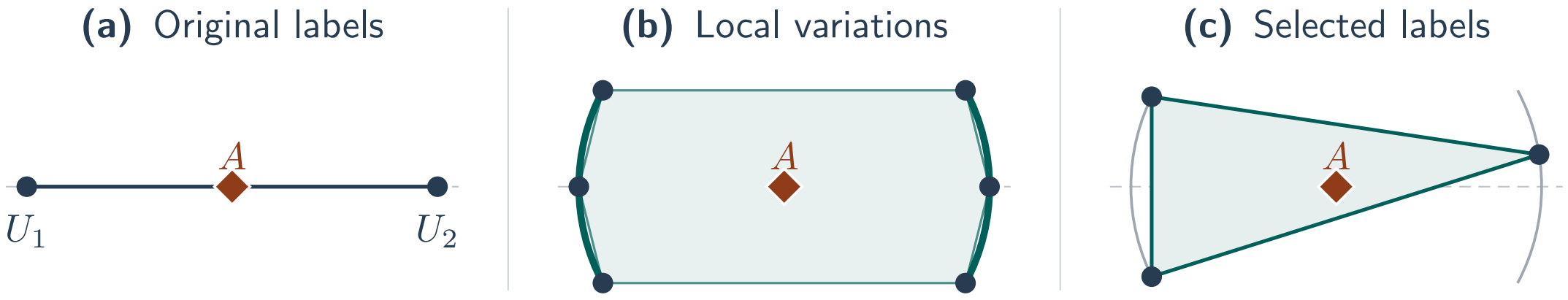
\begin{figure}[htbp]
\centering
\begin{tikzpicture}[proof diagram]
\foreach \x/\letter/\description in {0/a/Original labels,5/b/Local variations,10/c/Selected labels}{
  \begin{scope}[shift={(\x,0)}]
    \node[font=\small\sffamily] at (0,1.44) {\textbf{(\letter)}\enspace\description};
    \draw[slate!30,densely dashed] (-2.05,0) -- (2.05,0);
  \end{scope}
}
\foreach \x in {2.5,7.5}{\draw[slate!22] (\x,-.94) -- (\x,1.62);}
\draw[slate,line width=1pt] (-1.86,0) -- (1.86,0);
\node[plot point] at (-1.86,0) {};
\node[plot point] at (1.86,0) {};
\node[anchor=north] at (-1.86,-.12) {\(U_1\)};
\node[anchor=north] at (1.86,-.12) {\(U_2\)};
\begin{scope}[shift={(5,0)}]
  \path[fill=pine!9,draw=pine!70,line width=.6pt]
    (28:1.86) -- (152:1.86) -- (180:1.86) -- (208:1.86)
    -- (-28:1.86) -- (0:1.86) -- cycle;
  \foreach \a in {-28,152}{
    \draw[pine,line width=1.8pt,line cap=round] (\a:1.86) arc[start angle=\a,delta angle=56,radius=1.86];
  }
  \foreach \a in {-28,0,28,152,180,208}{\node[plot point] at (\a:1.86) {};}
\end{scope}
\begin{scope}[shift={(10,0)}]
  \foreach \a in {-28,152}{
    \draw[slate!45,line width=.7pt] (\a:1.86) arc[start angle=\a,delta angle=56,radius=1.86];
  }
  \path[draw=pine,line width=.95pt,fill=pine!10]
    (154:1.86) -- (206:1.86) -- (9:1.86) -- cycle;
  \foreach \a in {154,206,9}{\node[plot point] at (\a:1.86) {};}
\end{scope}
\foreach \x in {0,5,10}{
  \node[mean point] at (\x,0) {};
  \node[anchor=south,umber,inner sep=1pt] at (\x,.115) {\(A\)};
}
\end{tikzpicture}
\caption{Preserving the optimal mean while increasing the exact count.
In this two-dimensional illustration, two original labels average
to \(A\) (diamond). Each label can move along a short arc whose
affine span is the plane. A finite set of variants surrounds \(A\).
After a small perturbation we select a triangle containing \(A\)
in its interior. We need all three vertices to preserve the mean
exactly. Replacing each vertex by a nearby original label costs
little in error.}
\label{fig:mean}
\end{figure}

\paragraph{Enlarging the span.}
The replacements for each \(U_i\) must meet two requirements.
To preserve the lower bounds at positive allowance, they must stay
close to \(U_i\). To increase the count at the optimum, they must
affinely span \(\mathcal H\) even within that small neighborhood.
\Cref{fig:mean} illustrates how these requirements fit together.

\paragraph{How close the replacements must stay.}
Fix \(d,t\) and hence \(a_0=d^{-1/16}\) before choosing any
rotation angles. Keep each replacement in \(\mathcal H\) and
within \(a_0/8\) of its original label in operator norm. Since
there are finitely many originals, the uniform convergence proved
below lets us use a single positive width \(\nu\) for all the
angle boxes. The span argument works on every such box.

On each pure input with reference, the output of a replacement
is within \(a_0/8\) of the original output in trace distance.
Given any law on the new labels, assign each original the total
probability of its replacements. This aggregation cannot increase
the support size. By convexity and the triangle inequality, it
changes the error by at most \(a_0/8\).

For \(a_0\le a=\eps t\le t\), choose the set in the sign test
to contain the entire support. The test gives an increment of
at least \(3a(0.65-3/128)>1.8a\) for support sizes up to the
threshold in \cref{sec:commuting}. In the flag example, if any
\(N/16\) first indices carry at least half the mass, the
spreading test gives an increment greater than \(1.3t\).
Otherwise the phase test gives a mean increment greater than
\(3a/2\) up to the support threshold. In either example, a law
on the replacements with support at or below the corresponding
threshold therefore has error greater than \(t+1.3a-a_0/8>t+a\).
We use the original isometries of \cref{app:extra} here, before
the optional mixing of two output qubits.

\paragraph{How the replacements force the exact count.}
For each original label we construct a family of replacements.
We first derive the exact count from two properties, which we
prove below for both constructions.
\begin{enumerate}
\item Each family is real analytic on an open box of rotation
angles and its affine span is the entire hyperplane \(\mathcal H\).
\item The union carries a distribution of mean \(A\) giving
positive probability to each nonempty open patch of every family.
\end{enumerate}
We use the distribution in the second property to select a
finite library. After moving its points, we choose new probabilities.

\emph{First enclose \(A\) with room to spare.}
If \(A\) were outside the relative interior of the convex hull
of the union, separation in \(\mathcal H\) would give a nonconstant
affine functional bounded above on every family by its value at \(A\).
The functional attains this bound in expectation because the
distribution has the prescribed mean. A strict inequality at any
angle would persist on an open patch of positive probability.
Thus the functional must be constant on every family, contradicting
the first property.

Identify the real translation space \(\mathcal H-A\) with
\(\R^m\), where \(m=2D_0d-2\) since the overlap fixes one complex
coordinate. The hull contains all \(2m\) points \(A\pm r e_j\)
for some common \(r>0\). Choose a finite convex representation of
each point and retain all labels used. Their hull contains the
ball of radius \(r/\sqrt m\) about \(A\), since that ball lies in
the cross-polytope spanned by the \(2m\) points. Moving every
retained label by less than half this radius in these coordinates
keeps \(A\) in the interior. Indeed, in each unit direction the
maximum projection relative to \(A\) decreases by at most the
largest distance any label moves.

\phantomsection\label{step:span}\emph{Then exclude every short representation at once.}
Give each retained occurrence of a label its own angle box, even
when several occurrences come from the same original. For any
\(m\) occurrences, take the determinant of their \(m\) columns
after subtracting \(A\). To see that this real analytic function
is nonzero somewhere, choose the columns in order. Fewer than
\(m\) columns span a proper subspace. By the first property, the
next family supplies a column outside that subspace.

The product of the boxes is connected, so a real analytic function
that vanishes on a nonempty open subset vanishes throughout the
product. Thus the angles giving a nonzero determinant form an open
dense set. There are only finitely many determinants, so these sets
have dense intersection. Choose angles in the intersection that
move each label by less than half the radius above. Each label
stays in its family, preserving the earlier error margin.

By Carath\'eodory's theorem, at most \(m+1\) moved labels suffice
to represent \(A\) as a convex combination. A representation using
\(m\) or fewer labels would give a linear dependence after centering.
Padding with other columns as needed to reach \(m\) would then
give a zero determinant.
Hence we need exactly \(m+1=2D_0d-1\) labels. Retain the vertices
of this simplex with the probabilities representing \(A\).
Equation \eqref{eq:rigid} gives the optimum \(t\) and forces every
optimal law to use every vertex.

\paragraph{Rotations that generate the span.}
Use a fixed product \(U\) of one- and two-site Pauli rotations
\(e^{\mathrm i\vartheta P}\), with a separate angle for each factor.
Repeat the list of all such generators polynomially many times.
The resulting product can first implement any Pauli conjugation
and then conjugate any nonidentity Pauli to any other up to sign.
Indeed, for anticommuting \(P,Q\), conjugation by a rotation
through \(\pi/4\) takes \(Q\) to \(\mathrm i P Q\). To reduce
the weight, choose a generator that matches one occupied site and
anticommutes at another. To move a single factor, first increase
the weight to two and then cancel the factor on the original site.
Local rotations change the axis, and reversing the reductions
reaches any desired Pauli. Local angles of \(\pi/2\) give Pauli
conjugations. Set all unused angles to zero.

Suppose that, after removing their scalar parts, the Hermitian
real and imaginary parts of \(X\) are linearly independent over
the reals. As the angles vary, the matrices \(UXU^*\) then span
the affine space of complex matrices of trace \(\tr X\).
Let \(\mathcal P\) contain one Hermitian representative of each
Pauli string and write \(RPR^*=\xi_R(P)P\). In the Pauli expansion
of \(X\), conjugation multiplies the coefficient of \(Q\) by
\(\xi_R(Q)\). For \(P\ne Q\), the products
\(\xi_R(P)\xi_R(Q)\) sum to zero. To see the cancellation, pair
each \(R\) with its product by a Pauli that anticommutes with
\(PQ\). Thus
\[
 d^{-2}\sum_{R\in\mathcal P}\xi_R(P)RXR^*=\ip{P}{X}_d P .
\]
For \(P=I\) this gives the scalar part. For every other \(P\)
the weights sum to zero, so the right side is a direction of the
affine span. To obtain two real directions, arrange
the overlaps \(\ip{Q}{X}_d\) for nonidentity Paulis \(Q\) in a
matrix with one row for the real parts and one for the imaginary
parts. By the hypothesis on \(X\), the two rows are independent,
so some pair of columns has nonzero determinant. For any prescribed
nonidentity \(P\), rotate each of the two corresponding Pauli
terms to a multiple of \(P\). Their real span contains both \(P\)
and \(\mathrm iP\), giving all traceless directions.

The span remains the same on every small open box of angles.
Otherwise, an additional real affine functional would vanish on
\(UXU^*\) throughout the box. Its value is a finite trigonometric
polynomial in the angles. Fix all but one angle. The polynomial
vanishes on an interval, so it vanishes on the entire real line.
Repeating the argument for each variable shows that the functional
also vanishes at all the large angles used above, a contradiction.

\paragraph{Correcting the mean.}
Choose the angles independently and uniformly in \((-\nu,\nu)\)
for small \(\nu>0\). The endpoints have zero measure. We first
compute the attenuation caused by averaging and then adjust the
original circuits to compensate. In the span argument we vary the
angles while keeping \(\nu\) and the adjustments fixed.

We have \(\E U Z U^*=\rho Z\) for the Pauli \(Z\) in the
sign example. Start with the innermost rotation. If \(PZ=-ZP\), then
\[
 e^{\mathrm i\vartheta P}Z e^{-\mathrm i\vartheta P}
 =Z\cos(2\vartheta)+\mathrm iPZ\sin(2\vartheta).
\]
The sine averages to zero, leaving a scalar multiple of \(Z\)
for the next rotation. Each anticommuting factor contributes
\(\sin(2\nu)/(2\nu)\) to \(\rho\), and each commuting factor
contributes one. Take an independent product \(T\) of the same
form with an additional global phase rotation. Then
\(\E T=\rho'I\), where each factor contributes \(\sin\nu/\nu\).
Both factors \(\rho,\rho'\) tend to one from below.

\paragraph{Identity.}
Let \(c'=|g+\mathrm i h/\rho|<1\) for small enough \(\nu\)
and \(\theta'=\arccos c'\). Use the labels
\[
 S U X_i' U^*,\qquad X_i'=
 \frac{g I+\mathrm i(h/\rho)Z}{c'}\exp(\mathrm i\theta' Z X_i).
\]
By column balance, each \(X_i'\) has normalized trace \(g\).
By row balance, the uniform average over \(i\) is \(g I+\mathrm i(h/\rho)Z\).
Thus the mean after conjugation and multiplication by \(S\) is
\(A\). The diagonal entries of \(X_i'\) include the endpoints
of two distinct chords of the unit circle with midpoints
\(g\pm\mathrm i h/\rho\). The endpoints are noncollinear, so the
independence condition holds and the labels have the required
affine span. The labels approach the original gates uniformly as
\(\nu\to0\).

\paragraph{Appended qubit.}
Use the flag basis \(\phi,\psi=\beta v+\alpha w\), so
\(\lambda v=g\phi+z\psi\) with \(z=\lambda\beta>0\).
Choose \(\nu\) small enough that
\[
 \lambda'=\sqrt{g^2+(z/\rho')^2}<1,\qquad
 v'=(g\phi+(z/\rho')\psi)/\lambda',\qquad
 w'=(-(z/\rho')\phi+g\psi)/\lambda'.
\]
Use the circuits of \cref{app:extra} with \(v',w'\) and
\(\lambda',1-(\lambda')^2\) replacing \(v,w\) and \(\lambda,h\).
On the top level, replace the two blocks by
\(I-\zeta P_i,\sqrt{2\zeta-\zeta^2}\, B_i D_j\), where
\(\zeta=(1-\lambda')/p\in(0,1)\). Indeed, since \(z>0\) and
\(\rho'<1\), we have \(\lambda<\lambda'<1\) and \(1-\zeta>0\).
On each paired state,
\((1-\zeta)^2+(2\zeta-\zeta^2)=1\), so the new blocks still
define an isometry. On the top level, averaging the diagonal block
over \(i\) gives \((1-p\zeta)I=\lambda'I\). Averaging over \(j\)
cancels the deletion term and the imaginary parts of the phases on
the other levels. Thus the two block means in the \(v',w'\) basis
are \(\lambda'I,0\). For each label, the normalized block traces
give the same scalars because \(P_i\) covers a fraction \(p\) of
the top level, the phases balance, and deletion changes levels.

Express these adjusted isometries in the \(\phi,\psi\) basis as
blocks \(X,Y\). Replace these blocks by
\[
                  U X U^*,\qquad T U Y U^* .
\]
The normalized trace of \(X\) is \(g\), fixing the overlap.
Before the rotations the two means are \(gI,(z/\rho')I\).
Conjugation leaves both means unchanged. Averaging over the
independent \(T\) restores \(zI\) in the second block.

To see the two directions in the first block, write \(C,D\) for
the adjusted blocks in the \(v',w'\) basis. Then
\[
 X=(gC-(z/\rho')D)/\lambda',\qquad
 Y=((z/\rho')C+gD)/\lambda'.
\]
On the top level, \(D\) has zero diagonal and the diagonal of
\(C\) takes both real values \(1,1-\zeta\). On the smaller level,
\(D=0\) and the diagonal entries of \(C\) have imaginary parts
of both signs. Thus the traceless parts of \((X+X^*)/2\) and
\((X-X^*)/(2\mathrm i)\) are linearly independent over the reals.
This gives the required affine span in the first block.

In level order, \(Y\) is triangular with nonzero diagonal,
so right multiplication by \(Y\) is invertible. At \(U=I\),
take \(T\) to be any Pauli with phase \(\pm1,\pm\mathrm i\).
Differences between choices with opposite phases span all complex
matrices in the second block while leaving the first block zero.
Subtracting these directions lets us vary the first block
independently of the second. The trigonometric argument above
applies to both lists of angles together. Thus we obtain the full
affine span on every small box, even as the labels converge
uniformly to the original circuits when \(\nu\to0\).

For fixed \(d,t\), a telescoping sum bounds the distance of a
product of \(L\) rotations from the identity by \(L\nu\) in
operator norm.
As \(\nu\) decreases to zero, both attenuation factors tend to
one, \(\zeta\) tends to one, and \(v',w'\) tend to \(v,w\).
These limits give the uniform convergence used to choose the box
width. We need \(Y\) to be invertible only at positive width.

For each selected label, the modified exchanges rotate disjoint
pairs. To implement them, reversibly compute a pair index and an
endpoint bit, rotate the bit and undo the relabeling. The rotation
products, their inverses, the flag basis changes and the controlled
\(T\) all have polynomial size with arbitrary exact one- and
two-qubit gates. These counts allow hardwired angles of unrestricted
precision. This proves the lower bound in \cref{thm:paired}.

\section{Examples at each rank}\label{app:rank}

We complete the proof of the lower bounds in \cref{thm:rank}.
We first handle the endpoint cases and then reduce the remaining
counts to a problem about rank-one projections.

\paragraph{Full rank.}
Take a small full-dimensional simplex centered at the interior
channel \(I_D/d\). Exact recovery of its center requires all \(h+1\)
vertices.

For positive error, equip \(\ker T\) with the half-diamond norm.
Choose a unit functional in the dual space and a unit vector
\(v\) on which it takes value one. Center a small simplex of
\(h\) vertices at the same channel in the affine space parallel
to the kernel of the functional.
Move the target by \(tv\). The functional gives a lower bound
of \(t\) on the error of every mixture, and the center attains
this bound. For a fixed factor \(F\ge1\), take \(t>0\) small
enough to keep the target positive definite and \((F+1)t\) below
the distance from the center to the closest proper face. By the
triangle inequality, every mixture on a proper face exceeds the
allowed error.

\paragraph{Qubits.}
Compose each gate with the inverse of the target. In their proof of the
quadratic covering bound, Akibue, Kato and Tani~\cite[Sec.~4]{akt}
derive a variational formula in trace norm for the best mixture
at a fixed target. For a \emph{fixed} law on unitaries,
we derive the corresponding test
\begin{equation}\label{eq:min}
 \delta_{\Id}(q)\le t\quad\Longleftrightarrow\quad
 t\|X\|_*^2+\sum_i q_i|\tr(X^*U_i)|^2\ge1
 \quad\text{for all }\tr X=1 .
\end{equation}
Every \(X\) of trace norm one factors as \(FP^*\) with both
factors of Frobenius norm one. In the singular value decomposition,
assign the square root of each singular value to both factors.
The rank-one test thus bounds \(|\tr X|^2-\sum q_i|\tr(X^*U_i)|^2\) by
\(t\) on the trace norm unit sphere. Rescale to trace one, since
trace-zero directions already satisfy the inequality.

Suppose symmetry lets us minimize the left side of the inequality
on the same real affine space of dimension \(k\) for every law.
Then \(k+1\) labels suffice. One proof applies Helly's theorem
to the strict sublevel sets for individual labels and then uses
convex minimax.

For a direct proof, take \(t>0\) and choose a minimizer \(X_0\)
for the original law. Coercivity guarantees existence. Among laws
that preserve the mean gradient of the quadratic terms at \(X_0\)
in the \(k\) affine coordinates, maximize the mean value of those
terms there. An extreme optimum uses at most \(k+1\) labels.
The convex objective retains all its directional derivatives at
\(X_0\) in the affine space, so this point remains a minimizer.
At \(t=0\) one active label suffices.

For qubits, adjust the phase of each gate to put it in \(SU(2)\).
Its coefficients in \(I,\mathrm i\sigma_x,\mathrm i\sigma_y,\mathrm i\sigma_z\)
are real. Averaging \(X\) with \(\sigma_y\bar X\sigma_y\)
preserves trace one and cannot increase the objective. This
reduces the dimension to \(k=3\). See also the restricted gate search in
\cite[Sec.~4.1]{morisaki} and the Pauli example in \cite{sacchi}.

To see why four gates can be necessary, take
\(\cos\theta\, I+\mathrm i\sin\theta\, n_j\cdot\sigma\) with
unit vectors \(n_j\) at the vertices of a regular tetrahedron.
The uniform law has error \(\sin^2\theta\) by the mean bound
and the maximally entangled test of \cref{prop:orbit}. If a law
omits a vertex, then \(\|\sum q_j n_j\|_2\ge1/3\) by taking the
inner product with the missing vertex. In the entangled test,
the perpendicular column therefore has norm at least
\(\sin\theta\cos\theta/3\). The error dominates this norm since
a traceless Hermitian matrix has operator norm at most half its
trace norm. For any fixed finite factor, sufficiently small
\(\theta>0\) forces the use of all four gates.

To force seven noisy entries, take \(d=2,\ e=\ket I/\sqrt d,\ P=I-ee^*\).
Use a centered simplex of seven vectors \(w_i\) spanning \(e^\perp\)
over the reals. Put
\[
 C_i=w_ie^*+ew_i^*,\quad
 B_i=C_i-P(I\otimes TC_i)P/(d-2/d).
\]
Expanding \(P\) and using \(\tr TC_i=0\) gives \(TB_i=0\)
and \(B_ie=w_i\). For each \(B_i\), add a small positive multiple
of that matrix to \(J_0=(1-u)d ee^*+uI_D/d\), \(0<u<1\), using
the same multiplier throughout. The resulting channels have
positive definite Choi matrices. At the center the error is
\(t=u(1-1/d^2)\) by the entangled test and \eqref{eq:cert} with
\(Z=dt ee^*\). The same test gives at least \(t\) for every
mixture. The perpendicular column is nonzero unless
\(\sum q_i w_i=0\), so only the center attains the bound.
Hence all seven entries are necessary.

\paragraph{Controlled rotations.}\label{par:rotation-example}
The dimension argument after \eqref{eq:min} also applies to
controlled rotations. Suppose the target and each library entry
use \(N=2^q\) addresses, \(q\ge1\), each selecting a \(Y\) rotation
on each of \(w=1\) or \(2\) data qubits.
For \(N=64\) and \(w=2\), independently rounding the \(128\)
elementary angles in the usual decomposition~\cite{mottonen}
can produce \(2^{128}\) settings. Reweighting at most \(256\) of
them achieves the same error or better.

In general, \(d=N2^w\) settings suffice within the support of any
given law, including an optimal one. After undoing the target,
all gates are diagonal in the joint basis of addresses and \(Y\)
eigenvectors. Pinching \(X\) onto this diagonal preserves the trace
pairings in \eqref{eq:min} and contracts the trace norm. Reversing
all \(Y\) eigenvalues conjugates each diagonal entry of every gate.
Averaging the test with its conjugate reversal therefore cannot
increase the objective. Each of the \(d/2\) opposite pairs contributes
one complex coordinate. Trace one leaves \(d-1\) real parameters,
so the gradient argument gives the claimed count.

\subsection{Forcing tangent constraints}

Let \(P_i=\Proj{h_i}\) be a finite list of rank-one projections
onto unit vectors in the first \(M\) coordinates. Denote this
coordinate subspace by \(S\). Suppose some strictly positive
weights give the mixture \(I_S/M\). We call this distribution a
tight law.

We arrange for two groups of labels to contribute to the support
count. The main labels, indexed by the projections, must approximate
a tight law. Canceling the first derivative of the channel also
requires all \(\ell\) auxiliary labels.

Both constructions use the same simplex. Suppose the main
derivatives \(X_i\) lie in an \(\ell\)-dimensional real space
and satisfy \(f(X_i)=1\) for a linear functional \(f\).
In the parallel slice \(f=-1\), choose an \((\ell-1)\)-simplex
with vertices \(Y_j\) so that every \(-X_i\) lies in its relative
interior. Since the list is finite, we can dilate a simplex about
an interior point until this holds. Take the auxiliary derivatives
to be \(\alpha Y_j/(1-\alpha)\), with \(0<\alpha<1/2\).

\begin{figure}[htbp]
\centering
\begin{tikzpicture}[proof diagram,
  auxiliary/.style={rectangle,fill=slate,inner sep=0pt,minimum size=5.5pt},
  guide/.style={slate!32,densely dashed,line width=.5pt}]
\node at (-.45,2.19) {\textbf{(a)}\enspace Choosing the auxiliary vertices};
\node at (7.10,2.19) {\textbf{(b)}\enspace Balancing the two means};
\draw[slate!22] (3.32,-2.02) -- (3.32,2.40);
\foreach \y/\level in {1.37/1,0/0,-1.37/{-1}}{
  \draw[guide] (-2.55,\y) -- (2.55,\y);
  \node[anchor=east] at (-2.58,\y) {\(f=\level\)};
}
\draw[slate,line width=.9pt] (-2.38,-1.37) -- (2.38,-1.37);
\foreach \x/\i in {-1.05/1,1.33/2}{
  \draw[pine,line width=.85pt,-{Stealth[length=4.5pt]},shorten >=3pt]
     (\x,1.37) -- (-\x,-1.37);
  \node[plot point,fill=pine,label=above:\(X_{\i}\)] at (\x,1.37) {};
  \node[plot point,fill=white,draw=pine,line width=.9pt,label=below:\(-X_{\i}\)]
      at (-\x,-1.37) {};
}
\node[auxiliary,label=below:\(Y_1\)] at (-2.38,-1.37) {};
\node[auxiliary,label=below:\(Y_2\)] at (2.38,-1.37) {};
\node[mean point] at (0,0) {};
\node[anchor=west,umber,fill=white,inner sep=1pt] at (.16,0) {\(0\)};
\begin{scope}[shift={(7.72,-.48)}]
  \foreach \y/\level in {1.86/1,0/0,-.62/{-1/3}}{
    \draw[guide] (-2.36,\y) -- (2.36,\y);
    \node[anchor=east] at (-2.39,\y) {\(f=\level\)};
  }
  \path[fill=pine!9,draw=pine,line width=.65pt] (-.7933,-.62)
     -- (.57,1.86) -- (.7933,-.62) -- cycle;
  \draw[slate,line width=.9pt] (-.7933,-.62) -- (.7933,-.62);
  \draw[pine,line width=1.05pt] (.57,1.86) -- (-.19,-.62);
  \node[plot point,fill=pine,label=above:\(\bar X\)] at (.57,1.86) {};
  \node[auxiliary] at (-.7933,-.62) {};
  \node[auxiliary] at (.7933,-.62) {};
  \node[plot point,fill=white,draw=pine,line width=.9pt] at (-.19,-.62) {};
  \node[anchor=north east] at (-.91,-.69) {\(Y_1/3\)};
  \node[anchor=north west] at (.77,-.69) {\(Y_2/3\)};
  \node[anchor=north] at (-.21,-.69) {\(-\bar X/3\)};
  \node[mean point] at (0,0) {};
  \node[anchor=east,umber,fill=white,inner sep=1pt] at (-.64,0) {\(0\)};
\end{scope}
\end{tikzpicture}
\caption{Why every auxiliary label is necessary. In dimension
\(\ell=2\), the auxiliary simplex is a segment. Reflecting either main
derivative through the origin gives a point strictly inside the
segment. The same holds for the conditional mean \(\bar X\)
of the main derivatives. For \(\alpha=1/4\) the auxiliary
derivatives are \(Y_j/3\). A zero overall mean requires the
main labels to carry mass \(1/4\). The auxiliary labels must
then carry mass \(3/4\) with conditional mean \(-\bar X/3\).
Reaching this interior point requires both endpoints.}
\label{fig:balance}
\end{figure}
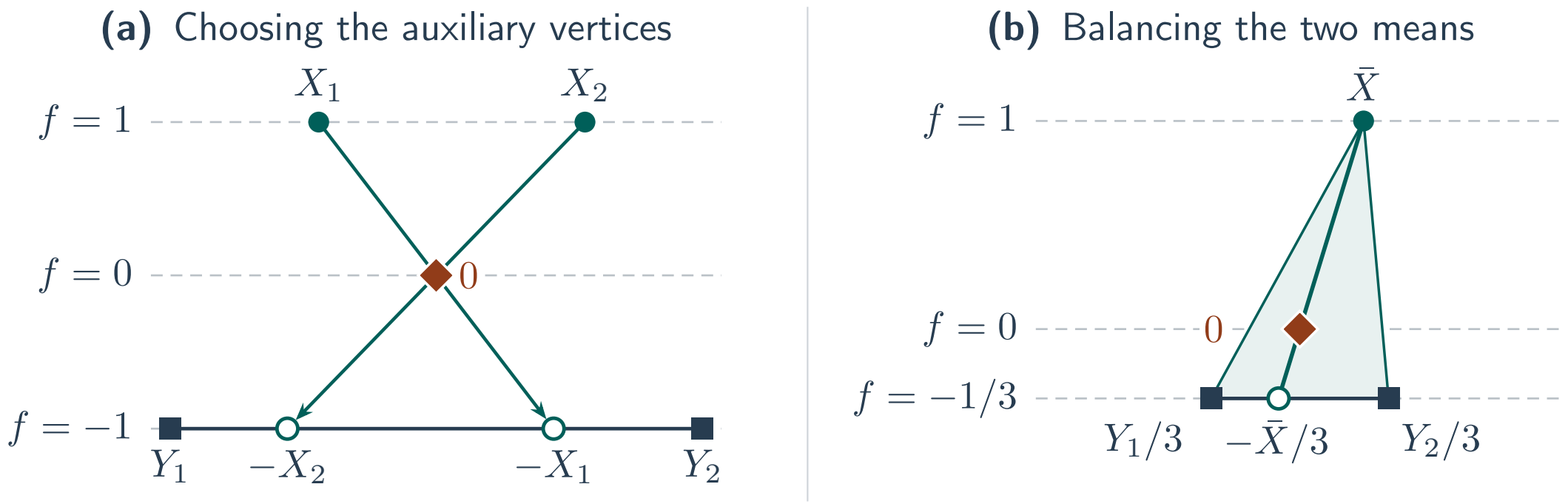

Let \(u\) be the total mass on the main labels. If the average
derivative vanishes, applying \(f\) gives
\[
       u-(1-u)\frac{\alpha}{1-\alpha}=0,
       \qquad\text{so}\qquad u=\alpha .
\]
Let \(w_i\) and \(v_j\) be the conditional laws on the two groups.
Dividing the cancellation equation by \(\alpha\) gives
\(\sum_j v_jY_j=-\bar X\), where \(\bar X=\sum_i w_iX_i\).
The right side lies in the relative interior of the simplex
(\cref{fig:balance}). Thus each main law determines a unique
auxiliary law, and every \(v_j\) is positive.

\paragraph{Channels of rank \(2\le r<D\).}
Recall \(D=d^2,\ b=D-r,\ m=\min(d,b)\). For any \(M\le m\)
we need a target with \(r\) independent Kraus operators \(A_j\)
such that
\[
 \bra z A_j x=0\quad(x\in S)\quad\text{for every }j,\qquad
 \bra z A_1=0,\qquad z=e_d .
\]
The first condition gives a test outcome of probability zero for
the target on all inputs in \(S\). The second lets us vary the
last row of \(A_1\) while preserving trace to first order.

If \(b\ge d\), then \(r\le D-d\), the dimension of the space
of matrices with zero last row. In this space, start with
\(\operatorname{diag}(1,\ldots,1,0)\) and \(\ket1\bra d\).
Their input Gram matrices sum to \(I\). Extend the pair to \(r\)
independent matrices \(L_j\) in the same space. Right multiplication
by \((\sum_j L_j^*L_j)^{-1/2}\) preserves independence and the zero
row and restores the sum of the Gram matrices to \(I\).

If \(b<d\), keep all matrix units except \(\ket z\bra j\)
for \(1\le j\le b\). This leaves exactly \(r\) units and excludes
output \(z\) on \(S\) since \(M\le b\). Column \(j\) has
\(c_j=d-\mathbf1_{j\le b}\) surviving units. Scale each by
\(1/\sqrt{c_j}\) so that the column contributes \(\Proj{j}\)
to the Gram sum. Take \(A_1\) from the first row.

Write \(A\) for the vertical stack of the Kraus operators.
For \(A^*B+B^*A=0\), use the curve of stacks
\begin{equation}\label{eq:stack}
 (A+sB)(I+s^2B^*B)^{-1/2}.
\end{equation}
The curve preserves trace and retains the target rank for small
\(s\). The Choi derivatives of these curves fill the space of
Hermitian matrices whose kernel block and partial trace both vanish.

To see this, let \(G\) have the vectorized Kraus operators as
columns and let \(Y\) denote their variation. The Choi derivative
is \(GY^*+YG^*\). Before imposing trace preservation, the kernel
of this linear map consists of \(G\Omega\) for skew-Hermitian
\(\Omega\). Indeed, suppose \(GY^*+YG^*=0\). Let \(P^\perp\)
project onto \((\operatorname{ran}G)^\perp\). Multiplying on the
left by this projection gives \(P^\perp YG^*=0\). Since \(G^*\)
is surjective, \(Y=G\Omega\). Substituting and applying a left
inverse of \(G\) gives \(\Omega^*+\Omega=0\). Thus the image of
the derivative map has real dimension \(2Dr-r^2\) and fills the
space of Hermitian matrices with zero kernel block. The partial
trace of the derivative is \((A^*B+B^*A)^\top\). By the right
inverse in \cref{sec:rank}, the partial trace is surjective on
this space, so requiring it to vanish leaves \(\ell\) dimensions.

For main label \(i\), choose a variation \(B_i\) whose only
nonzero block is the first, \(K_i=e^{\mathrm i\theta_i}\ket z\bra{h_i}\).
Then \(A^*B_i=0,\ B_i^*B_i=P_i\).
The two phase quadratures of the Choi derivative are independent
cross terms between \(\ket{A_1}\) and a nonzero vector perpendicular
to the target range. Choose a real functional whose restriction
to each of these finitely many planes is nonzero. By continuity
we can choose the phases so that the functional takes the same
small positive value on every main derivative. Rescale the
functional to make this value one. For each vertex of the auxiliary
simplex, choose a stack that maps to the vertex and use the
scaled stack in \eqref{eq:stack}.

Complete a tight main law with its auxiliary law. Under the
conditional main law, the coefficient of \(s^2\) is the average of
\[
 K_i\rho K_i^*-V((P_i\rho+\rho P_i)/2).
\]
This average has half-diamond norm at most \(1/M\). Even with a
reference, the trace bound controls the positive term and trace
norm contraction controls the other. For a fixed simplex, the
auxiliary second-order coefficients are \(O(\alpha^2)\) by
homogeneity. For the lower bound, take inputs in \(S\) and test
for output \(z\). For each main label, only the first block
contributes to this outcome, with effect \(s^2P_i/(1+s^2)\). Thus
\[
 t_*\le s^2(\alpha/M+O(\alpha^2))+O_\alpha(s^3),\qquad
 \delta_V(q)\ge\frac{s^2}{1+s^2}
               \Big\|\sum_{i\ {\rm main}}q_iP_i\Big\| .
\]
\phantomsection\label{step:limits}\paragraph{Taking the limits in order.}
First let \(s\) tend to zero at fixed \(\alpha\). The average
first derivative must then vanish while the auxiliary derivatives
are still nonzero. Only then do we decrease \(\alpha\) to remove
their contribution at second order.

Suppose that along a sequence \(s\downarrow0\) we can find laws
\(q\) with error at most \((1+\eps)t_*\) and at most \(K\) active
labels. Pass to a convergent subsequence in the probability simplex.
The limit still has at most \(K\) active labels, since such laws
form a finite union of closed faces.

The error is \(O_\alpha(s^2)\). Dividing the channel difference
by \(s\) leaves the weighted sum of the derivatives plus an
\(O_\alpha(s)\) remainder, uniform over laws on this finite list.
Since the quotient tends to zero, the average derivative vanishes
in the limit. By the simplex argument, the limiting law must use
all \(\ell\) auxiliary labels and put mass \(\alpha\) on the main
labels. The optimum therefore cannot be zero for arbitrarily
small \(s\), since the output test would force zero main mass.

\paragraph{Passing to the conditional law.}
Let \(w\) be the limiting law conditioned on the main labels.
It uses at most \(K-\ell\) labels. Dividing the lower bound from
the output test and the upper bound on \((1+\eps)t_*\) by
\(s^2\) and taking the same limit gives
\[
 \alpha\Big\|\sum_i w_iP_i\Big\|
 \le(1+\eps)\big(\alpha/M+O(\alpha^2)\big).
\]
The \(O_\alpha(s^3)\) term disappears for each fixed \(\alpha\),
so its constant need not be uniform in \(\alpha\). Suppose the
support bound \(K\) holds along such sequences for arbitrarily
small \(\alpha\). Divide by \(\alpha\) and pass to a further
subsequence as \(\alpha\downarrow0\). Since the total main mass
tends to zero, we take the limit of the conditional laws \(w\).
The set of laws supported on at most \(K-\ell\) labels is again
closed. The limiting main law must therefore satisfy
\begin{equation}\label{eq:oneside}
 M\sum_i w_iP_i\pre (1+\eps) I_S.
\end{equation}
Any lower bound on the number of main labels in this inequality
adds to the \(\ell\) auxiliary labels forced in the first limit.

For \(M=m\), take the \(m^2\) outer products of the coordinate
vectors and the vectors \(e_i+e_j,e_i+\mathrm i e_j\) for
\(i<j\). The off-diagonal entries show that the outer products
are independent. Apply the inverse square root of their sum to
each vector, then normalize the resulting vectors. These steps
preserve independence and give a tight law with positive weights
proportional to the squared lengths just before normalization.
At zero slack, taking traces forces equality in \eqref{eq:oneside},
so all \(m^2\) labels are essential. The union of proper faces
is compact, so the same count holds for sufficiently small slack
depending only on \(m\).

\paragraph{Unitary libraries.}
Here \(M\le d-1\). Use \(e^{\mathrm i sH}\) with main generators
\(H=P_i\). For the traceless parts \(P_i-I/d\), define a linear
functional by taking \(-d\) times a fixed diagonal entry outside
\(S\). The functional takes value one on each traceless part.
Construct the simplex as above in the space of traceless Hermitian
matrices, which has dimension \(\ell=d^2-1\).
For the auxiliary vertices \(Y_j\), use generators
\(\alpha(Y_j-I/d)/(1-\alpha)\). The identity shift makes the
mean generator of the completed law exactly zero. Every generator
is nonscalar. Since the identity channel is extreme, the optimal
error is positive for small \(s>0\).

For a completed tight law put \(U=e^{\mathrm i sH}\).
Since the generator has mean zero, we have
\[
 \|\E(U-I)\|\le s^2\|\E H^2\|/2,\qquad
 \E (U-I)^*(U-I)\pre s^2\E H^2.
\]
For the first bound, integrate the second derivative,
\(-s^2\E[H e^{\mathrm i v sH}H]\), against \(1-v\) on \([0,1]\)
and use Cauchy--Schwarz on pairs of unit vectors. The second
bound follows by scalar functional calculus. Expanding \(U\rho U^*-\rho\) into
two linear terms and a positive quadratic term gives
\(t_*\le s^2\|\E H^2\|\le s^2(\alpha/M+O(\alpha^2))\).

Fix \(\alpha\) and consider laws within a factor \(1+\eps\)
of the optimum. As \(s\downarrow0\), the first-order commutator
vanishes in the limit, so every limiting law has a scalar mean
generator. The simplex argument again forces all auxiliary labels
and main mass \(\alpha\). Purify an arbitrary density matrix
\(\rho\) and project the output onto the orthogonal complement
of that purification.
The error is at least the mean of
\[
 1-|\tr(\rho e^{\mathrm i sH})|^2
 =s^2\big(\tr(\rho H^2)-(\tr(\rho H))^2\big)+O(s^3).
\]
Drop the nonnegative auxiliary variances, divide by \(s^2\alpha\)
and take the two limits in the same order as before. The
conditional main law must satisfy
\begin{equation}\label{eq:variance}
 M\sum_i w_i\big(\tr(\rho P_i)-(\tr(\rho P_i))^2\big)\le1+\eps
 \qquad\text{for every density matrix }\rho .
\end{equation}
The same limiting law works for every \(\rho\) because the estimate
holds along a single subsequence for all input states.

\section{A lower bound for mixtures of projections}\label{app:frames}

Equation \eqref{eq:oneside} gives only an upper bound on the
mixture. The unitary inequality \eqref{eq:variance} is weaker
still. We construct frames for which discarding even a small
fraction of the projections makes the normalized identity hard
to approximate in trace norm.

\begin{lemma}\label{lem:frame}
For each fixed \(0<\beta<1\) and all sufficiently large \(n\),
there are \(p=n^2\) rank-one projections on \(\C^n\) admitting a
tight law such that every mixture \(A\) on at most \((1-\beta)p\)
of them satisfies \(\|A-I/n\|_*\ge c_\beta/\sqrt n\) for some
\(c_\beta>0\) independent of \(n\).
\end{lemma}
\begin{proof}
We first construct unnormalized outer products. For each possible
set of retained outer products, we project onto a space orthogonal
to their span. This removes the dependence on the weights while
leaving many random coordinates in the sum of the omitted terms.
We bound the probability that this projected sum lies near a fixed
point, then cover the projected trace norm ball to handle all
points at once.

\paragraph{Removing the retained coefficients.}
Generate \(p\) independent standard complex Gaussian vectors
\(g_j\) of covariance \(I\), and put \(G_j=g_jg_j^*\).
Fix a retained set \(J\) with \(k=p-|J|\ge\beta p\) and
condition on the retained columns. The real vector space of
Hermitian matrices has dimension \(p=n^2\). Thus the orthogonal
complement of the span of the retained outer products has dimension
at least \(k\). Let \(\Pi\) project onto a subspace of this
complement of dimension \(l\), the largest even integer at most
\(\beta p/2\). Choose the subspace using only the retained columns,
for example by Gram--Schmidt in a fixed basis.
For every choice of real coefficients \(u_j\) we have
\[
 Z=\frac1{\sqrt k}\Pi\sum_{j\notin J} G_j
  =\frac1{\sqrt k}\Pi\left(\sum_{j=1}^p G_j-\sum_{j\in J}u_jG_j\right).
\]
If some choice of coefficients approximates the full sum with
trace norm error at most \(cp\sqrt n\), then \(Z\) lies in the
projection of the trace norm ball of radius \(R=cp\sqrt{n/k}\).

\paragraph{Probability of a small ball.}
The omitted columns remain independent Gaussians. For \(H\) in
the range of the projection, \(\tr(H\Pi G_j)=g_j^*Hg_j\).
In an eigenbasis of \(H\), the squared moduli of each omitted
column's coordinates are independent exponentials of mean one.
Their characteristic functions give
\[
 \big|\E e^{\mathrm i\tr(HZ)}\big|=
 \prod_{j=1}^n(1+\lambda_j(H)^2/k)^{-k/2}
 \le (1+\|H\|_{\HS}^2/k)^{-k/2}.
\]
The expectation is conditional on the retained columns. The
inequality follows by dropping the higher-order terms in the
expansion of \(\prod_j(1+\lambda_j^2/k)\). Integrating the right
side over the \(l\)-dimensional space in polar coordinates gives
\[
 (\pi k)^{l/2}\frac{\Gamma((k-l)/2)}{\Gamma(k/2)}
   =(\pi k)^{l/2}\prod_{h=1}^{l/2}(k/2-h)^{-1}
   \le (4\pi)^{l/2},
\]
since \(l\le k/2\). Fourier inversion bounds the conditional
density by \(C^l\), where \(C\) denotes an absolute constant that
may increase below. Multiplying by the volume of a Frobenius ball
of radius \(a\sqrt l\) bounds the probability of any such ball by
\((Ca)^l\).

\paragraph{Covering the projected trace norm ball.}
Volume packing gives a \(1/4\)-net of complex unit vectors with
at most \(9^{2n}\) points. For each net vector, take both the
rank-one projection onto it and the negative of that projection.
Their convex hull contains the Hermitian trace norm ball of
radius one half.
Indeed, for Hermitian \(H\), take a unit eigenvector \(x\)
with \(|x^*Hx|=\|H\|\) and a net point \(y\) within \(1/4\).
Then \(|x^*Hx-y^*Hy|\le2\|H\|\|x-y\|_2\le\|H\|/2\).
Thus the support function of the hull dominates that of the ball.

Every point of the trace norm ball of radius \(R\) is therefore
the expectation of a random signed projection from this set
scaled by \(2R\). Each draw has Frobenius norm \(2R\), so the
average of \(q\) independent draws has expected squared Frobenius
error at most \(4R^2/q\). For \(q=\lceil4R^2/v^2\rceil\), some
average lies within \(v\) of the given point. There are at most
\((2\cdot9^{2n})^q\le\exp(Cnq)\) such averages. Applying \(\Pi\)
to this cover preserves the radius bound.

\phantomsection\label{step:net}\paragraph{Combining the estimates.}
Take \(v=a\sqrt l\). By a union bound over the centers, the
conditional probability that some coefficients on the retained
set attain the stated accuracy is at most
\[
 \exp\left(Cn\left\lceil\frac{4R^2}{a^2 l}\right\rceil\right)(Ca)^l
\]
for each fixed \(J\). Since \(l\ge\beta p/3\) for large \(n\),
we can first choose \(a>0\) depending on \(\beta\) so that the
last factor is at most \(e^{-4p}\). Now \(k\ge\beta p\) gives
\[
 Cn\left\lceil\frac{4R^2}{a^2 l}\right\rceil
 \le Cn+\frac{12Cc^2}{a^2\beta^2}\,p .
\]
Choose \(c>0\) small enough to bound this exponent by \(p\) for
large \(n\). The resulting probability bound \(e^{-3p}\) holds
for every realization of the retained columns. After removing
the conditioning and summing over at most \(2^p\) retained sets,
we obtain a probability that tends to zero.

\paragraph{Normalizing the frame.}
The matrix \(B=p^{-1}\sum_j g_jg_j^*\) is invertible almost
surely, and \(\|B\|\le4\) with high probability. At each net
point, its quadratic form exceeds two with probability at most
\((2/e)^p\) by the exponential moment at \(1/2\). A union bound
over the net suffices because the maximum on the net controls the
norm within a factor of two. Fix a realization with this norm
bound and the approximation lower bound just proved.

Set \(u_j=B^{-1/2}g_j\) and use the projections onto these vectors.
The weights \(\|u_j\|_2^2/(np)\) give \(I/n\) since
\(\sum_j u_ju_j^*=pI\). For a mixture \(A\) on a retained set
\(J\), the matrix \(npB^{1/2}AB^{1/2}\) is a linear combination
of the retained \(G_j\). The same transformation takes \(I/n\)
to \(\sum_j G_j\). If \(\|A-I/n\|_*\le c/(4\sqrt n)\), the
transformed error is at most \(np\|B\|c/(4\sqrt n)\le cp\sqrt n\),
contradicting the lower bound for the unnormalized outer products.
\end{proof}

\paragraph{Transferring the bound.}
Use \(m_0=m\) for \(r\ge2\) and \(m_0=d-1\) for unitaries.
Place a copy of the frame on each of \(g\) disjoint blocks of
dimension \(n>2\), with \(M=gn\le m_0\). Equal block masses
give a tight law. Let \(p_i\) be the mass of block \(i\) under
the conditional main law. For each occupied block, let \(A_i\)
be the mean projection conditional on that block.
Test \eqref{eq:oneside} or \eqref{eq:variance} with any density
matrix in that block satisfying \(\|\rho\|\le2/n\). For unitaries,
the variance of each rank-one projection is at least
\((1-2/n)\tr(\rho P)\). Thus
\[
 gp_i\,n\tr(\rho A_i)\le1+\eta,\qquad
 \eta=\begin{cases}
 \eps & r\ge2,\\
 (1+\eps)/(1-2/n)-1 & r=1.
 \end{cases}
\]
With \(T_i=\operatorname{sign}(A_i-I/n)\), the matrix
\(\rho=[I+(T_i-\tr(T_i)I/n)/2]/n\) is admissible. Hence
\[
 gp_i\big(1+\tfrac12\|A_i-I/n\|_*\big)\le1+\eta .
\]
For an empty block the left side is zero. The deficits of \(gp_i\)
from \(1+\eta\) sum to \(g\eta\), so at least half the blocks
have \(gp_i\ge1-2\eta\). On these blocks, the trace norm gap is
at most \(12\eta\) when \(\eta\le1/4\).

For \(m\to\infty,\ \eps\to0\), choose
\(n=\min(m_0,\lfloor c'/\eps^2\rfloor)\) and
\(g=\lfloor m_0/n\rfloor\). For a sufficiently small absolute
constant \(c'>0\), we eventually have \(12\eta\sqrt n<c_{1/2}\).
\Cref{lem:frame} forces each block meeting the gap bound to use
more than half its projections. Together these blocks require
at least \(gn^2/4=\Omega(\min(m^2,m/\eps^2))\) main labels.
When \(\eps\sqrt m\to0\), use a single block of size \(m_0\).
Then \(\eta\sqrt{m_0}\to0\), so for every fixed \(\beta>0\)
we need more than \((1-\beta)m_0^2\) main labels.
Here \(m_0/m\to1\). For bounded \(m\) as \(d\to\infty\),
use the independent projections constructed after \eqref{eq:oneside}.

Finally, take the coordinate projections in \(m_0\) dimensions.
Trace and rank force at least \(m/(1+\eps)\) main terms in
\eqref{eq:oneside}. For unitaries with \(s\ge2\) occupied
coordinates, the uniform state on those coordinates gives mean
variance \((1-1/s)/s\). For \(s=1\), put equal mass on the
occupied coordinate and a spare one, giving variance \(1/4\).
Equation \eqref{eq:variance} then forces \(s\ge m_0/8\).
These estimates cover bounded \(m\) and allowances bounded away
from zero. Any sequence ruling out a uniform positive constant in
the lower bound would have a subsequence with \(m\to\infty,\ \eps\to0\),
which the frame argument already covers. Together with
\cref{prop:orbit}, this proves \cref{thm:rank}.

\section{Sparsification with exact linear constraints}\label{app:selection}

We prove the matrix estimate used in \cref{sec:rank}.
Friedland~\cite[Thm.~3.1, Eq.~(3.3)]{friedland} obtains a bound of
the same order for real symmetric matrices, with the rank of the
mean in place of the matrix size. Representing a complex Hermitian
matrix on the underlying real space doubles its size and preserves
positive order. We work directly over \(\C\) with real weights.
Starting from the full mixture, we remove terms by changing the
weights along directions that preserve all the linear constraints.
To control the matrix error, we use the two inverse-trace barriers
of Batson, Spielman and Srivastava~\cite{bss}.

\begin{lemma}\label{lem:selection}
Let \(p\) be a law on a finite set. At each index \(i\) take an
\(m\times m\) Hermitian matrix \(M_i\suc0\). Write \(M=\sum_i p_i M_i\).
Let
\(y_i\in\R^k\) have first coordinate one. For \(0<\eps\le1\)
there is a law \(q\) on at most \(k+\lceil512m/\eps^2\rceil\)
indices of \(\supp p\) such that
\[
 \sum_i q_i y_i=\sum_i p_i y_i,\qquad
 (1-\eps)M\pre\sum_i q_iM_i\pre(1+\eps)M .
\]
\end{lemma}

\begin{proof}
Discard indices of zero weight. Positivity gives
\(\ker M=\bigcap_i\ker M_i\). If \(M=0\), apply Carathéodory's
theorem in the hyperplane where the first coordinate equals one.
This gives at most \(k\) indices. Otherwise restrict to the range
of \(M\) and conjugate each summand by \(M^{-1/2}\) on that range.
It suffices to prove the result with mean \(I\) in dimension at
most \(m\).

Starting at \(w=p\), we repeatedly update the weights and drop
indices whose weights vanish. Each update preserves the \(k\)
equations exactly. We keep the eigenvalues of the matrix error
between two barriers, moving the barriers apart slightly before
each deletion. With \(A_i=w_i M_i\) and \(X=\sum_i A_i-I\),
we maintain the invariant
\[
 -uI\prec X\prec uI,\qquad
 \Phi(u,X)=\sum_{\sigma=\pm1}\tr (uI-\sigma X)^{-1}
 \le \tau,\qquad \tau=4m/\eps .
\]
It holds initially with \(u=\eps/2\).

\paragraph{Moving the barriers.}
Write \(n\) for the current support size and
\(L=\lceil512m/\eps^2\rceil\). While \(n>k+L\), put
\[
 a=n-k-1\ge L,\qquad \Delta=32\tau/a^2 .
\]
Each deletion decreases \(n\) by at least one, so the total
increase in \(u\) is at most
\(32\tau\sum_{a\ge L}a^{-2}\le64\tau/L\le\eps/2\).
In particular, \(\sum_i A_i\pre2I\) throughout. Put
\[
 R_\sigma=((u+\Delta)I-\sigma X)^{-1},\qquad
 G=R_++R_-,\qquad H=R_+^2+R_-^2 .
\]
Since \(1/x-1/(x+\Delta)\ge\Delta/(x+\Delta)^2\) for \(x>0\),
\[
 \tr G+\Delta\tr H\le\Phi(u,X)\le\tau .
\]

\paragraph{Choosing a deletion.}
Updating \(w_i\mapsto w_i(1+z_i)\) adds \(B(z)=\sum_i z_iA_i\)
to \(X\). We require the update to preserve the \(k\) equations
and cancel the first derivative of the shifted potential. In symbols,
\[
 \sum_i z_i w_i y_i=0,\qquad
 \tr((R_+^2-R_-^2)B(z))=0 .
\]
We seek such a \(z\) with \(\|z\|_\infty=1\) and
\[
 E(B(z))\le\Delta/2,\qquad
 E(B)=\tr(WBGB),\qquad W=\frac{G}{\tr G}+\frac{H}{\tr H}.
\]
The two terms in \(W\) control the distance to the barriers
and the increase in the potential, respectively.

Set \(b_i=\tr(GA_i)+\tau/n>0\), so that \(\sum_i b_i\le3\tau\).
Substitute \(z_i=x_i/\sqrt{b_i}\) in the equations and let \(P\)
be the real orthogonal projection onto the solution space in \(x\).
Cyclicity of the trace makes the extra equation real, so the \(k+1\)
equations give \(\operatorname{rank}P\ge n-k-1=a\).
For each column, put
\(z^{(j)}_i=P_{ij}/\sqrt{b_i}\), \(B_j=B(z^{(j)})\) and
\(c_j=\|z^{(j)}\|_\infty\). Cauchy--Schwarz gives
\[
 a^2\le(\tr P)^2\le\Big(\sum_i b_i\Big)
 \sum_j P_{jj}^2/b_j\le3\tau\sum_j c_j^2 .
\]
We also have
\[
 \sum_j B_j G B_j\pre\sum_i A_i G A_i/b_i
 \pre\sum_i A_i\pre2I .
\]
To see the first inequality, test it against a vector \(v\).
The projection \(P\) contracts the list \(G^{1/2}A_i v/\sqrt{b_i}\)
in the Euclidean norm. The second inequality follows from
\(A_i^{1/2}G A_i^{1/2}\pre\tr(GA_i)I\).
Thus \(\sum_j E(B_j)\le2\tr W=4\). Comparing the two sums shows
that some column with \(c_j>0\) satisfies
\(E(B_j)/c_j^2\le12\tau/a^2\le\Delta/2\).
Take \(z=\pm z^{(j)}/c_j\), choosing the sign to make one coordinate
equal to \(-1\). All weights stay nonnegative and at least one vanishes.

\paragraph{Checking the invariant.}
Write \(B=B(z)\) and \(K_\sigma=R_\sigma^{1/2}B R_\sigma^{1/2}\).
Since \(\tr(UBVB)\ge0\) for \(U,V\suc0\), expansion gives
\[
 \tr K_\sigma^2\le\tr(GBGB)\le\tau E(B)
 \le\tau\Delta/2\le1/4 ,
\]
where \(a\ge128\tau/\eps\). Thus \(\|K_\sigma\|\le1/2\),
so the eigenvalues stay strictly between the shifted barriers.
Apply \((1-x)^{-1}\le1+x+2x^2\) on \([-1/2,1/2]\) to
\(\sigma K_\sigma\). Conjugating by \(R_\sigma^{1/2}\)
and summing the traces gives
\begin{align*}
 \Phi(u+\Delta,X+B)
 &\le\tr G+\tr((R_+^2-R_-^2)B)
        +2\sum_{\sigma=\pm1}\tr(R_\sigma^2 B R_\sigma B)\\
 &\le\tr G+2\tr(HBGB)
 \le\tr G+2(\tr H)E(B)\le\tau .
\end{align*}
The linear term vanishes by construction, so the invariant
holds at the next step. At termination \(u\le\eps\).
Undoing the conjugation gives the claimed bounds.
\end{proof}

\section{Pauli frames for a 16-qubit idle}\label{app:twirl}

In angular units the alternating sum of the four energy levels is \(2\pi f\)
\cite[Eq.~(2)]{kandala}. The \(ZZ\) coefficient is therefore \(2\pi f/4\),
so the idle lasts \(2\theta/(\pi f)\). Write \(P_j=Z_jZ_{j+1}\) and
\(U_s=e^{-\mathrm i H_s}\) with \(H_s=\theta\sum_j s_jP_j\).
Site signs \(b_j\) give edge signs \(s_j=b_jb_{j+1}\).
Conversely, to realize a given edge pattern, choose \(b_1=\pm1\),
set \(b_{j+1}=s_jb_j\) and apply \(X\) at sites with negative signs.
Uniform frames give uniform edge patterns. The same recursion
realizes every list of edge eigenvalues on computational basis states.

\paragraph{Why the optimum requires every sign pattern.}
Expand the product
\(U_s=\prod_j(\cos\theta\,I-\mathrm i s_j\sin\theta\,P_j)\).
The products \(P_A=\prod_{j\in A}P_j\) are distinct since every
nonempty product has a \(Z\) at its leftmost site. The identity
coefficient is \(\cos^{15}\theta\), giving the stated \(t_*\).
For a law \(q\), let \(\rho_q\) be the output on the normalized
maximally entangled state \(\Omega\). The Rayleigh quotient of
\(\Proj{\Omega}-\rho_q\) at \(\Omega\) is \(t_*\). At the optimum,
the positive eigenvalues of this difference sum to at most \(t_*\),
so \(\Omega\) is an eigenvector. Consider the orthonormal vectors
\((P_A\otimes I)\Omega\). Each matrix element of \(\rho_q\) between
\(\Omega\) and the vector for a nonempty \(A\) is a nonzero constant
times \(\E_q\prod_{j\in A}s_j\). The eigenvector condition forces
all these moments to vanish. Walsh inversion then forces the uniform
law. The same entries must vanish for any Pauli channel, ruling
out exact twirling by a shorter list.

\paragraph{Why sixteen suffice and fifteen fail.}
Index the edges by the nonzero four-bit strings \(v_j\).
For uniform \(x\in\{0,1\}^4\), set \(s_j=(-1)^{x\cdot v_j}\).
Hadamard signs also occur in selective recoupling~\cite{leung}.
Here each row specifies an entire idle. The column means and
pairwise correlations vanish, giving \(\E H_s=0\) and
\(\E H_s^2=15\theta^2 I\). Thus \(\|\E(U_s-I)\|\le15\theta^2/2\)
by simultaneous diagonalization and
\(|e^{-\mathrm i y}-1+\mathrm i y|\le y^2/2\).
For any input with a reference, expand the output difference in
\(U_s-I\). After averaging, the two linear terms together have
trace norm at most \(15\theta^2\). The positive quadratic term
has trace at most
\(15\theta^2\) since \((U_s-I)^*(U_s-I)\pre H_s^2\).
Thus the error is at most \(15\theta^2=0.0015\).
The ratio \(15\theta^2/t_*\simeq1.00073352\) is below \(1.00074\).
The last inequality follows from
\(\cos\theta\le1-\theta^2/2+\theta^4/24\).
For the converse, take the largest budget \(B=1.05t_*\).

Suppose \(q(z)+q(-z)\ge1/15\). Use the equal superposition
of two basis states with edge eigenvalues \(z,-z\). The probability
of detecting the orthogonal difference state is
\(\E_q\sin^2(\theta s\cdot z)\). For either pattern \(z\) or \(-z\),
the squared sine equals \(\sin^2(15\theta)\). Every dot product
is odd and \(15\theta<\pi/2\), so the squared sine is smallest
for a dot product of magnitude one. The error is therefore
at least \((\sin^2(15\theta)+14\sin^2\theta)/15>0.001582>B\).
Thus the law must assign positive mass to at least sixteen opposite pairs.

\paragraph{Opposite pairs.}
Requiring both members of each occupied pair forces \(32\)
entries even with unequal partner weights. To attain this count,
add the negative of each Hadamard row and weight all rows equally.
This preserves both moments. No original row is the negative of
another, since the product on columns \(u,v,u+v\) is always \(+1\)
for distinct nonzero binary vectors \(u,v\).

\paragraph{Sixteen independent draws with optimized weights.}
If a law \(q\) on the list meets the budget, the superposition
test for any \(z\) gives trace distance
\(\big|1-\E_q e^{-2\mathrm i\theta s\cdot z}\big|/2\le B\).
Fix \(z_j=1\) and average inside the modulus over the other
fourteen independent fair signs. With \(c=\cos(2\theta)\),
the triangle inequality gives
\[
 \big|1-c^{15}+\mathrm i\sin(2\theta)c^{14}\E_q s_j\big|\le2B,
 \qquad |\E_q s_j|<0.049 .
\]
To obtain the second bound, subtract the squared real part
\((1-c^{15})^2\) from \(4B^2\) before bounding the squared
imaginary part. Each sign on edge \(j\) must therefore have mass
above \(0.475\). Each draw carries less than \(1/15\), since its
entire opposite pair has mass below that threshold. Seven draws
can supply at most \(7/15\), so each column must contain exactly
eight positive signs. The fifteen columns are independent under
uniform sampling. The probability that any choice of weights
succeeds is thus at most
\(\big[\binom{16}{8}/2^{16}\big]^{15}<2.5\cdot10^{-11}\).

\section{From a flag measurement to joint accuracy}\label{app:flag}

We prove \cref{thm:response}. For the upper bound, we first
isolate the flag coherence. Among the terms in our decomposition,
only this matrix may require more draws to estimate its mean than
in the unitary case. We split it into a part acting only on the
protected inputs and a remainder whose variance we bound using the
flag measurement. We then apply the moment estimate of
\cref{app:sample} to each part.

\subsection*{Isolating the flag coherence}

Put \(d=2^n\) and write the Kraus operators for label \(i\) as
\(\ket0\otimes A_{ij}+\ket1\otimes T_{ij}\).
Write \(A_i,T_i\) for the two lists and stack each list vertically
when multiplying matrices.
Then \(A_i^*A_i+T_i^*T_i=I\) and
\[
 C_i=A_i^*T_i=\Phi_i^*(\ket0\bra1\otimes I),\qquad
 \|C_i\|\le1,\quad \E C_i^*C_i\pre\E T_i^*T_i\pre tI .
\]
The last inequality follows by testing for flag one on each input.
Let \(U_{ij}=(\tr A_{ij}/d)I\), \(B_i=A_i-U_i\). Then
\(\|U_i\|\le1,\ \|B_i\|\le2,\ \E B_i^*B_i\pre4tI\).
To see the second-moment bound, apply the projection argument in
\cref{app:sample} with rank one. The norm-one functional takes
the normalized trace of the flag-zero component. The residual
stack has components \(B_i,T_i\), so dropping \(T_i^*T_i\)
preserves the bound.

Apply \(S(K,L)\) from \eqref{eq:swap} to the two memory factors,
treating single maps as one-entry lists. The block of \(Y_i\)
in the flag-one row and flag-zero column satisfies
\[
 S(T_i,A_i)=S(C_i,I)+S(T_i,B_i)-S(B_i^*T_i,I).
\]
Indeed, \(S(T_i,U_i)=S(U_i^*T_i,I)\) because the entries of \(U_i\)
are scalar multiples of \(I\). The last two terms in the displayed
decomposition each have norm at most two. Multiplying each term by
its adjoint in either order and taking expectations gives a matrix bounded by
\(4tI\). For \(S(T_i,B_i)\), apply \eqref{eq:swap} to the term
and its adjoint. For \(B_i^*T_i\), multiplication by its adjoint
on the right gives a matrix bounded by \(B_i^*B_i\). Multiplication
on the left gives a matrix bounded by \(4T_i^*T_i\).
Tensoring with the identity and multiplying by the swap preserve
the bounds.

Both diagonal blocks are Hermitian contractions. The mean of
\(S(A_i,A_i)\) lies within \(2t\) of the swap by \cref{lem:tests}.
The variance of this block is therefore at most \(4tI\), as in
\eqref{eq:tail}. For \(S(T_i,T_i)\),
even the uncentered second moment is at most \(tI\) by \eqref{eq:swap}.

With \(s\ge Cnt/a^2\) independent draws, matrix Bernstein bounds
the deviation of each of these four sample means by \(a/8\), with
total failure probability at most \(1/8\). Centering can only reduce
the second moments. The centered norms are at most four and
\(a\le t\). For a non-Hermitian term \(Z\), apply the inequality to
\(\left(\begin{smallmatrix}0&Z\\Z^*&0\end{smallmatrix}\right)\),
which has norm \(\|Z\|\) and dimension \(2d^2\).
Thus a pair of adjoint off-diagonal blocks contributes only the
norm of one block. This leaves \(a/2\) for the deviation
of the sample mean of \(S(C_i,I)\). That deviation has the same
norm as the deviation of the sample mean of \(C_i\).

\subsection*{Separating the protected inputs}

Let \(E_S\) denote the average over conjugations by \(W\).
In the Pauli expansion, this average retains precisely the strings
supported inside \(S\). Set \(L_i=E_S(C_i)\) and \(R_i=C_i-L_i\).
We have \(L_i^*L_i\pre E_S(C_i^*C_i)\) by positivity of the
variance over \(W\). Hence
\[
 \E L_i^*L_i\pre tI,\qquad
 \E R_i^*R_i\pre2\E(C_i^*C_i+L_i^*L_i)\pre4tI .
\]
The effect for outcome \(+1\) is
\(M_i=\Phi_i^*((I+X)/2\otimes I)=(I+C_i+C_i^*)/2\).
Maximizing the absolute expectation of a Hermitian matrix over
input states gives \(D_{i,W}=\|M_i-W^*M_iW\|\).
Jensen's inequality then gives
\[
 \E_i\|R_i+R_i^*\|^2=4\E_i\|M_i-E_S(M_i)\|^2
 \le4\E_{i,W}D_{i,W}^2\le4g .
\]
To bound the product in the opposite order, write
\(R_i^*=(R_i+R_i^*)-R_i\). Then
\[
 \E R_iR_i^*\pre2\E (R_i+R_i^*)^2+2\E R_i^*R_i
 \pre8(g+t)I .
\]
Thus a fixed \(X\) measurement suffices to bound both products
even though it need not determine \(C_i\). Both \(L_i\) with its
identity factors removed and \(R_i/2\) are contractions.

\subsection*{Using both variance bounds}

Consider a random contraction \(Z\) of size \(2^q\) with
\(\E Z^*Z\pre tI,\ \E ZZ^*\pre bI\), \(q\le n,\ 0\le b\le1\).
For \(b\le2t\), the preceding Bernstein argument gives accuracy
\(a/8\) with failure probability at most \(1/16\) using
\(O(nt/a^2)\) draws. Otherwise, let \(D_j\) be the differences
between \(s\) independent draws and their independent copies.
The corresponding second moments are bounded by \(2tI,2bI\),
respectively, and \(\|D_j\|\le2\). Applying the Chernoff calculation
in \cref{app:sample} to both products gives
\[
 \sum_jD_j^*D_j\pre9stI,\qquad
 \sum_jD_jD_j^*\pre9sbI
\]
except with probability at most \(2\cdot2^q e^{-st}\).
Swapping the two draws in any pair preserves these inequalities.
We symmetrize over these swaps and apply
\cref{lem:asymmetric} to \(D_j/(3\sqrt{sb})\) with ratio \(t/b\).
This bounds the expected deviation by
\[
 \E\|\bar Z-\E Z\|\le
 C\sqrt{\frac b s\left(1+\frac{q+1}{\log(b/t)}\right)}
 +4\cdot2^q e^{-st}.
\]
For \(L_i\), use \((q,b)=(m,1)\). Then
\(1+(m+1)/L=O(nt+m/L)\).
For \(R_i/2\) take \(q=n\) and \(b=\min(1,4\max(t,g))\).
Here \(b>2t\) and \(\log(b/t)\le\log n\), so
\(b(1+(n+1)/\log(b/t))=O(nF_t(b))\).
Since \(\max(t,g)\le b\le4\max(t,g)\), the denominator in
\(F_t\) gives \(F_t(b)\le4F_t(\max(t,g))\le4(t+F_t(g))\).
At the sample size in \eqref{eq:response}, \(st\ge C_c n\)
and \(a\ge n^{-c}\). Increasing \(C_c\) therefore makes each
expected deviation at most \(a/128\). By Markov's inequality
or the Bernstein bound, each deviation exceeds \(a/8\) with
probability at most \(1/16\). After we undo the rescaling, the
two deviations contribute at most \(3a/8\) on the success event.
We use the same draws throughout. A union bound and \cref{lem:tests}
give the asserted joint accuracy.

\subsection*{Libraries attaining the three terms}

Append an untouched flag to the unitary example that gives the
lower bound in \cref{thm:budget}. The resulting library requires
order \(nt/a^2\) entries with \(G_S=0\).
For \(2^m\ge a^{-16}\) and sufficiently large \(m\), use the
isometry example from the same theorem on the \(m\) protected
inputs and tensor with the identity elsewhere. The idle wires
preserve the diamond distance and \(G_S=0\), giving a lower bound
of order \(m/(La^2)\). Otherwise \(m=O_c(\log n)\) and
\(ntL\ge\log n\), so the first term controls the second.

To obtain the third term for any \(S\), set \(G=g/4\).
We can assume \(G>64t\) since otherwise \(F_t(g)\le256t\).
We adapt the construction in \cref{app:extra} so that every circuit
gives flag one with probability at most \(G\) on every input.
Positivity then bounds the change in outcome probability by
\(2\sqrt G\), as required. Set \(D_0=2d\) and
\[
 R_0=G/t,\quad r=G/8,\quad w_0=2r-r^2,\quad
 k=\left\lfloor\frac{\log D_0}{8\log R_0}\right\rfloor,\quad
 N=16\left\lceil\frac{rk}{4t}\right\rceil,\quad p_0=k/N .
\]
For large \(n\), \(k\ge2,\ rk/t\ge16\), so
\(4rk/t\le N\le5rk/t\), \(t/5\le rp_0\le t/4\)
and \(p_0\le1/32\). Keep \(a_0=d^{-1/16}\),
\(\gamma=32a/\sqrt t\), \(m_a,M\) and the balanced addresses
as in \cref{app:extra}. Both levels fit in the memory because
\(eN/k\le5eR_0/8\le R_0^2\) and
\(4a_0^{-10}(eN/k)^k\le4D_0^{7/8}\le D_0/2\).

Replace the top row \((I-P_i,B_iD_j)\) by
\((I-rP_i,\sqrt{w_0} B_iD_j)\). Recompute the remaining rows
and the common rotation using
\(\lambda=1-rp_0,\ h=1-\lambda^2,\ u=\sqrt{t(t-h)}/\lambda\).
On the top level, the two operators have Gram matrices that sum
to the identity. Deletion still maps to the lower level with the
orthogonal flag, so the entries are isometries. The uniform mean
remains \(\lambda v\otimes I\) by sign balance and averaging over
\(P_i\). The flag-one component has norm at most
\(u+\sqrt{w_0}\le t+\sqrt G/2\le\sqrt G\).
The calibration test on the lower level in \eqref{eq:pay} gives
an optimum of exactly \(t\).

In the spreading test, \(A\) can contain a \(k\)-set since
\(p_0\le1/32\). Replace \(16p\) by \(16rp_0\) in the overlap
and \(p\) by \(rp_0\) in the payoff. These substitutions preserve
the margin. In the two-level test, the overlap for \(S_{ij}\)
remains \(\lambda\), and the deletion overlap now has the factor
\[
 \chi=\tfrac12\sqrt{w_0 p_0(1-p_0+1/N)},\qquad
 \sqrt t/5\le\chi\le\sqrt{t/8}.
\]
The bounds follow from \(r\le w_0\le2r\). When \(m_a\ge4\),
\(\gamma^2\le1/32\) gives \(\chi\gamma<1/16\). For each active
pair at a light index, the payoff still increases by
\(\chi\gamma(2\lambda\alpha\beta-\beta^2\chi\gamma)>3a\)
since \(2\lambda\alpha\beta>0.70\). For \(m_a=2\), the spreading
test alone suffices. Thus any law meeting the budget needs more
than \(Nm_a/32\) entries. Using \(m_a>1/(16\gamma^2)\) and
\(k\ge\log D_0/(16\log R_0)\) gives a lower bound of
\(\Omega(nG/(a^2\log R_0))=\Omega(nF_t(g)/a^2)\).
Taking the largest of the three lower bounds proves sharpness.

\paragraph{Bounding the probability of flag one.}
Suppose that for every circuit and every input, measuring the
flag in the computational basis gives one with probability at
most \(h\). For \(0\le h\le1\) and the parameters of
\cref{thm:response}, the shortest list needed at error
\(t+a\) in the worst case over such libraries with \(t_*=t\) has length
\[
 \Theta_c\!\left(\frac{n}{a^2}\bigl(t+F_t(h)\bigr)\right).
\]
At the opening budgets \(t=1/n\) and \(a=1/(2n)\), a cap of
\(1/n\) keeps the count quadratic. A cap of \(1/\sqrt n\)
allows order \(n^{5/2}/\log n\), and any fixed positive cap
allows order \(n^3/\log n\).

The positivity bound of \cref{sec:response} puts both outcome probabilities
in the definition of \(D_{i,W}\) within \(\sqrt h\) of \(1/2\).
Take \(S=\varnothing\) and \(g=\min(1,4h)\) in \eqref{eq:response}.
Since \(h\le g\le4h\), we have \(F_t(g)\le4F_t(h)\).
For the lower bound, the unitary example with an untouched flag
already forces order \(nt/a^2\), which suffices for \(h\le256t\).
For \(h>256t\), the construction in \cref{app:flag} with \(g=h\)
forces order \(nF_t(h)/a^2\) and caps the probability of flag
one at \(h/4\) for each circuit on every input.
Taking the larger bound gives the stated order.

\subsection*{A short list with a large response}\label{sec:shortflag}

Let \(n\) be a large power of two. Form a binary matrix with
\(\log_2 n\) rows whose columns list all binary vectors once.
To partition the computational basis into \(n\) sectors, apply
the matrix to each bit string over \(\mathbb F_2\) and group
strings with the same image. Write \(P_j\) for the sector
projections. Set
\[
 r=n(1-\sqrt{1-1/n}),\quad u=\sqrt{2r-r^2},\qquad
 V_{j,\pm}=\ket0\otimes(I-rP_j)\ \pm\ \ket1\otimes uP_j .
\]
The uniform mean of these \(2n\) isometries is
\(\lambda V\) with \(\lambda=\sqrt{1-1/n}\). On any pure input
with a reference, the output of the uniform mixture dominates
\(\lambda^2\) times the ideal state by positivity of the covariance.
Thus the mixture has error at most \(1/n\). For the reverse bound,
take a unit input \(x\) with equal weight in all sectors. Each
output vector \(y_{j,\pm}=V_{j,\pm}x\) has overlap \(\lambda\)
with \(v=Vx\), so projection onto \(v\) certifies the lower bound
for every law.

All \(2n\) labels are necessary at the optimum. Let \(\sigma\)
be the output of an optimal law on \(x\). The positive part of
\(\Proj{v}-\sigma\) has trace at most \(1/n\), and the expectation
of this difference at \(v\) already equals \(1/n\). Hence
\(\sigma v=\lambda^2 v\), so the weighted mean of the
\(y_{j,\pm}\) equals \(\lambda v\). In each sector, the projections
onto flag zero and flag one force, respectively,
\(p_{j,+}+p_{j,-}=1/n\) and \(p_{j,+}-p_{j,-}=0\).

If \(|S|<n/2\), the columns outside the protected set span the
address space, since a proper subspace has size at most \(n/2\).
The bit flips in \(W\) therefore shift the sector uniformly.
With probability \(1-1/n\) the shift is nonzero. For an input in
sector \(j\), a nonzero shift changes the probability of the
positive \(X\) outcome by \((1-r)u\) in absolute value.
Thus \(G_S(p)\ge(1-1/n)(1-r)^2u^2\) for every law.
The lower bound tends to \(3/16\) despite the short list.

Now dephase the flag in each entry. Both signs give the same
channel, the equal mixture of the original pair. Dephasing
preserves every flag-one probability \(u^2\tr(P_j\rho)\) and
the uniform channel. We can recover a law on the original pairs
by splitting each weight equally. Hence the optimum remains
\(1/n\), and attaining it requires exactly \(n\) dephased entries.
Both early and late guessing probabilities are now \(1/2\).
This comparison counts dephasing as part of each new channel.
Implementing it by mixing the original pair still costs both labels.

\subsection*{Reusing a list for a nine-mode memory}\label{sec:bus}

Write \(\ket v\) for the vacuum and \(\ket i\) for one excitation
in mode \(i\). The ideal isometry \(V\) prepends a clean bus qubit.
Circuit \((i,\pm)\) agrees with \(V\) except on the selected mode,
where it acts by
\[
 \ket i\longmapsto (1-r)\ket{0,i}\ \pm\ u\ket{1,v},\qquad
 0<u\le1/10,\quad r=1-\sqrt{1-u^2}.
\]
The same \(u\) applies to all circuits. The probabilities in
\cref{sec:compile} hold throughout this range.
For a law \(p\), put \(w_i=p_{i,+}+p_{i,-}\), \(z_i=p_{i,+}-p_{i,-}\)
and \(b_m=1-(1-r/m)^2\). Whether we keep or discard the bus,
the uniform superposition on a set \(J\) of \(m\) modes gives
error at least \(b_m\sum_{i\in J}w_i\). For \(i\in J\), the
amplitude along the ideal output is \(1-r/m\). The vacuum
component remains orthogonal to that output even after we
discard the bus.

When \(z=0\), the circuit matrices have mean
\(K=V(I-r\sum_i w_i\Proj{i})\). Set \(\lambda=1-r\max_i w_i\).
Since the spectrum of \(V^*K\) lies in \([\lambda,1]\),
\(\|V-\lambda K\|\le1-\lambda^2\).
For any pure input \(x\) with a reference, the output of the
mixture dominates \(\Proj{Kx}\) by positivity of the covariance.
For a unit test vector \(f\), Cauchy--Schwarz gives
\[
 |\ip f{Vx}|^2\le(\lambda|\ip f{Kx}|+1-\lambda^2)^2
 \le|\ip f{Kx}|^2+1-\lambda^2 .
\]
Rank-one tests suffice by the proof of \cref{lem:tests}. Thus the
error is at most \(1-\lambda^2\). Discarding the bus removes the
sign dependence, so the same upper bound then holds for any \(z\).
Equal weights on all nine modes with balanced signs attain the
lower bound \(t_*=b_9\). For \(B=3b_9/2\), we have
\(B-b_6=r^2/108\), so six equally weighted modes suffice
with balanced signs.

With the bus retained, the effect for outcome \(+1\) of the \(X\)
measurement differs from \(I/2\) by \(u(\ket v\bra z+\ket z\bra v)/2\),
where \(\ket z=\sum_i z_i\ket i\). For \(z\ne0\), the equal
superposition of \(\ket v\) and \(\ket z/\|z\|_2\) shifts the
outcome probability by \(u\|z\|_2/2\). To meet the budget, this
shift must be at most \(B\). We use \(r<1/180\),
\(r/u=\sqrt{r/(2-r)}<1/18\) and \(B\le r/3\).

\paragraph{Empirical frequencies.}
For either output, seven occurrences of mode \(i\) already give
error at least \(7u^2/36>B\) on \(\ket i\). With the bus retained,
\(36z\) is an integer vector with even coordinate sum. Its norm
must be at most \(72B/u<4/3<\sqrt2\), so \(z=0\). Conversely,
at most six occurrences per mode ensure \(\max_i w_i\le1/6\).
This suffices with balanced signs if we retain the bus and
regardless of the signs if we discard it.

For any common law of the independent draws, the probability
of success with the bus retained is at most
\(\binom{36}{18}2^{-36}<0.133\). Indeed, exactly eighteen signs
must be positive, an event most likely for fair signs.

\paragraph{Reweighting.}
With the bus retained, modes missing a sign carry total mass at
most \(\|z\|_1\le3\|z\|_2\le6B/u<1/9\).
If at most five modes have both signs, include them in a set of
five modes. The projection test on this set gives error at least
\((8/9)b_5>B\). Thus six complete pairs are necessary and sufficient.
If we discard the bus, we need only six distinct modes. Five fail
since \(b_5>B\), and six suffice with equal weights.

\paragraph{Counting the lists.}
Under independent uniform sampling, apply \(36!\,18^{-36}[x^{36}]\)
to each expression below to obtain the corresponding success
probability. For empirical frequencies,
the expressions with and without the bus are, respectively,
\[
 \left(\sum_{j=0}^3\frac{x^{2j}}{(j!)^2}\right)^9,\qquad
 \left(\sum_{j=0}^6\frac{(2x)^j}{j!}\right)^9 .
\]
For reweighting, use \(\sum_{h=6}^9\binom9h G^h(e^{2x}-G)^{9-h}\).
With the bus retained, \(G=(e^x-1)^2\) counts a complete pair.
With the bus discarded, \(G=e^{2x}-1\) counts a mode seen at least
once. Each factor counts occurrences of the two signs at one mode.
The factorial interleaves these occurrences across the list.

\end{document}